\PassOptionsToPackage{table,dvipsnames}{xcolor}
\PassOptionsToPackage{capitalise,noabbrev}{cleveref}
\documentclass[cleveref]{l4dc2027}
\makeatletter
\renewcommand\ps@jmlrtps{%
  \let\@mkboth\@gobbletwo
  \def\@oddhead{\scriptsize Preprint\hfill}%
  \let\@evenhead\@oddhead
  \def\@oddfoot{\hfill\small\rmfamily\thepage\hfill}%
  \let\@evenfoot\@oddfoot
}
\makeatother
\usepackage{times}

\usepackage[utf8]{inputenc}
\usepackage[T1]{fontenc}
\usepackage{amsfonts,amsmath,amssymb,mathtools}
\usepackage{bbm}
\usepackage{graphicx}
\usepackage{placeins}
\usepackage{adjustbox}
\usepackage{booktabs}
\usepackage{multirow}

\usepackage{enumitem}
\usepackage{pdflscape}
\usepackage{titletoc}
\usepackage[activate={true,nocompatibility},final,tracking=true,kerning=true,spacing=true,factor=1100,stretch=20,shrink=30]{microtype}
\usepackage{fontawesome5}

\hypersetup{colorlinks,linktoc=all,citecolor=MidnightBlue,linkcolor=MidnightBlue,urlcolor=MidnightBlue}

\setitemize{
    noitemsep,
    topsep=0pt,
    parsep=0pt,
    partopsep=0pt,
    leftmargin=*
}

\setlist[enumerate]{
    topsep=4pt plus 1pt minus 1pt,
    itemsep=2pt plus 1pt minus 1pt,
    parsep=0pt,
    partopsep=0pt
}

\newtheorem{thm}{Theorem}

\newtheorem{assumption}{Assumption}
\crefname{assumption}{Assumption}{Assumptions}

\usepackage{thmtools}
\crefname{thm}{Theorem}{Theorems}
\Crefname{thm}{Theorem}{Theorems}

\newcommand{\norm}[1]{\left\lVert #1 \right\rVert}
\newcommand{\R}{\mathbbm{R}}

\newcommand{\nimap}[2]{g_{#1}\!\left(#2\right)}

\newcommand{\shiftop}[1]{\mathbf{G}\!\left(#1\right)}

\newcommand{\resvec}[1]{\mathbf{r}\!\left(#1\right)}
\newcommand{\lognorm}[1]{\mu\!\left(#1\right)}
\newcommand{\inin}[2]{\mathopen{[}#1,#2\mathclose{]}}
\newcommand{\outout}[2]{\mathopen{(}#1,#2\mathclose{)}}
\newcommand{\stepannotation}[2]{\overset{#1}{#2}}
\newcommand{\jacobistepleq}[1]{\stepannotation{#1}{\le}}

\crefname{appendix}{Appendix}{Appendices}
\Crefname{appendix}{Appendix}{Appendices}

\crefname{lemma}{Lemma}{Lemmas}
\Crefname{lemma}{Lemma}{Lemmas}
\crefname{proposition}{Proposition}{Propositions}
\Crefname{proposition}{Proposition}{Propositions}
\crefname{remark}{Remark}{Remarks}
\Crefname{remark}{Remark}{Remarks}
\crefname{definition}{Definition}{Definitions}
\Crefname{definition}{Definition}{Definitions}
\crefname{corollary}{Corollary}{Corollaries}
\Crefname{corollary}{Corollary}{Corollaries}

\newcommand{\CaseWord}{\textls[0]{\textsc{Case}}}
\newcommand{\CaseOneName}{\texorpdfstring{\CaseWord~1}{Case 1}}
\newcommand{\CaseTwoName}{\texorpdfstring{\CaseWord~2}{Case 2}}
\newcommand{\CaseOne}{\CaseWord~\hyperref[case:stable]{1}}

\newcommand{\best}[1]{\textbf{#1}}
\newcommand{\nf}{\textcolor{gray}{nf}}
\title{Towards a Modern Theory of Time Parallelization for Nonlinear ODEs}

\author{%
 \begin{minipage}{\textwidth}
 \centering
 \Name{Zhouyang Lu}\textsuperscript{1}\qquad
 \Name{Arvind R.~Venkatakrishnan}\textsuperscript{2}\qquad
 \Name{Emmie Fitz-Gibbon}\textsuperscript{1}\\[3pt] 
 \Name{Xavier Gonzalez}\textsuperscript{3}\qquad 
 \Name{Yu Kawano}\textsuperscript{4}\qquad
 \Name{Ian R.~Manchester}\textsuperscript{5}\qquad
 \Name{Eduardo D.~Sontag}\textsuperscript{6}\\[3pt]
 \Name{Jean-Jacques Slotine}\textsuperscript{7}\qquad 
 \Name{Francesco Bullo}\textsuperscript{2}\qquad
 \Name{Leo Kozachkov}\textsuperscript{1}\\[7pt]
 {\addr
 \textsuperscript{1}Brown University\qquad
 \textsuperscript{2}University of California, Santa Barbara\\
 \textsuperscript{3}Unconventional AI\qquad
 \textsuperscript{4}Hiroshima University\qquad
 \textsuperscript{5}The University of Sydney\\
 \textsuperscript{6}Northeastern University\qquad
 \textsuperscript{7}MIT}\\[3pt]
 {\normalfont\small
 \href{mailto:zhouyang_lu@brown.edu}{\nolinkurl{zhouyang_lu@brown.edu}}\qquad
 \href{mailto:leokoz8@brown.edu}{\nolinkurl{leokoz8@brown.edu}}}
 \end{minipage}%
}

\hypersetup{
  pdftitle={Towards a Modern Theory of Time Parallelization for Nonlinear ODEs},
  pdfauthor={Zhouyang Lu, Arvind R. Venkatakrishnan, Emmie Fitz-Gibbon, Xavier Gonzalez, Yu Kawano, Ian R. Manchester, Eduardo D. Sontag, Jean-Jacques Slotine, Francesco Bullo, Leo Kozachkov},
}

\begin{document}

\maketitle

\begin{abstract}
Nonlinear ordinary differential equations (ODEs) are fundamental to science and engineering, but standard numerical solvers are inherently sequential and therefore poorly suited to parallel hardware such as GPUs. Parallel-in-time (PiT) methods offer a promising approach to overcome this limitation, but a firm theoretical understanding of when they can be efficiently applied to nonlinear ODEs is lacking. This work provides such a theory, by connecting intrinsic properties of the ODE, such as stability, to the conditioning of the associated parallel-in-time optimization problem, as measured by a Polyak--\L ojasiewicz constant. We use our theory to provide several practical strategies for improving the conditioning of the PiT problem, and we validate our theory and these strategies on several real-world examples, including contraction-constrained imitation learning for robot motion, where we achieve a ${\sim}35 \times$ speedup in total training time. We provide code to reproduce our experiments and formal Lean proofs of our two main bounds here:\par
\centerline{\faGithub\ \href{https://github.com/dynamic-intelligence-lab/modern_parallel_ode}{\texttt{github.com/dynamic-intelligence-lab/modern\_parallel\_ode}}}

\end{abstract}

\begin{keywords}%
  parallel-in-time integration, nonlinear ODEs, contraction analysis, Polyak--\L ojasiewicz inequality, GPU acceleration%
\end{keywords}

\section{Introduction and Background}
Parallel hardware is becoming cheaper, more accessible, and increasingly powerful \citep{epoch2026aicomputingcapacityadditionsdoubling}. This improvement has helped drive the dramatic progress of artificial intelligence, whose neural network architectures rely heavily on matrix multiplications that graphics processing units (GPUs) execute efficiently. However, many important computational tasks cannot be naively parallelized in the same way matrix multiplication can, by virtue of being ``inherently sequential'' (i.e., causal). A prominent example is the numerical integration of nonlinear ordinary differential equations (ODEs). Traditional time-stepping methods for ODEs, such as Euler's method or Runge--Kutta, proceed one step at a time, limiting their ability to exploit massively parallel hardware.

However, recent work on parallel-in-time (PiT) methods has shown that certain nonlinear dynamical systems\footnote{Sometimes referred to as nonlinear state-space models (SSMs).} can be parallelized across time efficiently on GPUs. These techniques reformulate numerical integration as a gigantic optimization problem, which can then be solved in parallel. Prominent approaches include DEER \citep{lim2024parallelizing, danieli2023deeppcr}, which uses Newton's method as the solver, and ELK \citep{gonzalez2024towards}, which uses Levenberg--Marquardt.
Moreover, \citet{gonzalez2025predictability} show that a key factor in whether or not a system can be parallelized in time is its underlying \textit{stability}.
Although this discrete-time result applies to discretized ODEs, we seek a theory of parallelization that applies to the continuous-time dynamics themselves, before discretization. This is important because discretization introduces a tradeoff between numerical accuracy and parallel efficiency, and different discretizations can yield different stability properties. In particular, the choice of discretization scheme and step size can affect whether a system is stable or unstable, and thus whether it can be efficiently parallelized. \Cref{app:related_work} discusses related work in detail.

In this work, we develop a continuous-time theory that directly connects the stability of nonlinear ODEs to the conditioning of the optimization problems used to solve them in parallel. These problems are generally nonconvex, but we show that they satisfy a Polyak--\L ojasiewicz (PL) inequality, a cornerstone of modern nonconvex optimization theory \citep{karimi2016linear}. The PL constant measures the conditioning of these optimization problems and, in turn, the difficulty of solving them using parallel-in-time approaches. We also develop a common framework for updating candidate trajectories, which recovers Picard, Jacobi, and Newton-type methods as special cases. This framework gives convergence guarantees for Jacobi under contraction and suggests how to stabilize parallel updates when the current trajectory guess is unstable. One such update, LASER (\cref{subsec:linearized_updates}), is a damped, adaptive Newton-style method whose damping is set at every iteration from the finite-time Lyapunov exponent of the current guess.
Finally, we demonstrate substantial speedups in applications such as robotic imitation learning, where parallelization accelerates the entire training pipeline by ${\sim}35\times$. On a bistable Lorenz system solved from an unstable initial guess, the undamped Newton update diverges, whereas LASER converges without tuning and is the fastest solver at every time horizon tested.

\begin{figure}[!htb]
    \centering
    \includegraphics[width=\textwidth]{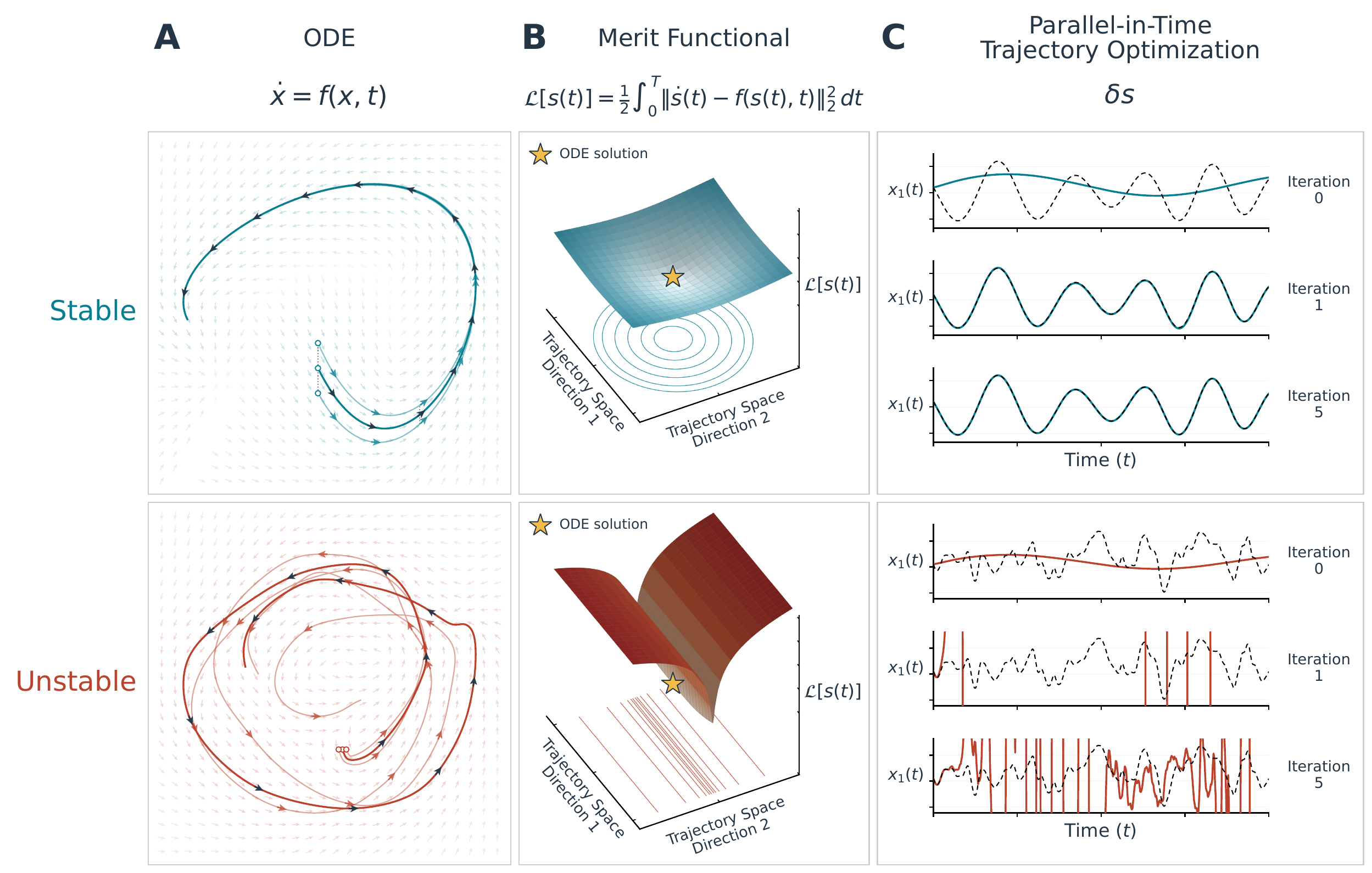}
    \caption{
    Stable ODEs induce well-conditioned optimization problems that can be solved in parallel, yielding substantial evaluation speedups on modern hardware. Unstable ODEs induce ill-conditioned problems that are difficult to solve efficiently. \textbf{A}: state-space trajectories over time. Top row shows incremental stability (i.e., contraction); bottom row shows incremental instability (i.e., chaos).  \textbf{B}: contours of the merit functional on a two-dimensional slice spanned by the smallest and largest singular vectors at the solution, showing ill-conditioning of the unstable case. \textbf{C}: ODE evaluation via Gauss--Newton iterations.
    }
    \label{fig:main_idea}
    \vspace{-0.5em}
\end{figure}

\paragraph{Initial value problems.}
We are interested in solving the initial value problem (IVP)
\begin{equation}\label{eq:nonlinear_IVP}
\dot{x}=f(x,t), \qquad
x(0)=x_0 \in \mathbb{R}^D, \qquad
t \in [0,T],
\end{equation}
with final time $T>0$. In most cases, \eqref{eq:nonlinear_IVP} cannot be solved analytically and must instead be numerically integrated. Numerical integration methods typically start at the initial state $x_0$ and advance the solution a short interval at a time.

A different approach is to reformulate \eqref{eq:nonlinear_IVP} as an optimization problem, and then seek parallelism while iteratively solving that problem.  Informally, we may \textit{guess} a candidate trajectory $s(t)$ satisfying $s(0)=x_0$, measure how much it violates the ODE at each time by its \emph{residual} $r(t)\coloneq\dot s(t)-f(s(t),t)$, and evaluate the quality of this guess using the merit functional
\begin{equation}\label{eq:L2_merit_functional}
\mathcal L[s(t)]
\, = \,
\frac12\int_0^T \|r(t)\|_2^2 \, dt
\, = \,
\frac12\int_0^T \|\dot s(t)-f(s(t),t)\|_2^2 \, dt.
\end{equation}
Throughout, we will assume that $f$ and the initial trajectory guess are sufficiently ``nice'' so that $\mathcal{L}$ exists and is finite. Notice that if $\mathcal L[s(t)]=0$, then $s(t)$ satisfies the IVP \eqref{eq:nonlinear_IVP} exactly. Consequently, under standard existence and uniqueness assumptions on the IVP, the global minimizer $s^*(t)$ coincides with the solution of the IVP. For discrete-time IVPs, this strategy has recently been shown to produce significant speedups on GPUs \citep{lim2024parallelizing, gonzalez2025predictability, pmcmc, danieli2025pararnn}, because each optimization step can be parallelized across time (\cref{subsec:linearized_updates}). Our aim in this paper is to extend the theory behind this approach to continuous-time systems. Note that because the IVP is assumed to be nonlinear, the merit functional \eqref{eq:L2_merit_functional} is nonconvex in $s(t)$. However, as we will see, it satisfies a Polyak--\L ojasiewicz inequality,\footnote{Sometimes referred to as gradient dominance \citep[e.g.,][]{fazel2018global}.} which will give us a means of assessing how ill-conditioned the merit functional is and therefore how ``easy'' it is to optimize.

\paragraph{Polyak--\L ojasiewicz inequalities.}
Briefly, a functional $\mathcal L$ is said to be $\mu$-PL if there exists some constant $\mu > 0$ such that, for every candidate trajectory $s(t)$,
\begin{equation}\label{eq:pl_functional}
\frac12 \| \nabla_{s(t)} \mathcal L \|^2 \, \geq \, \mu \big(\mathcal L - \mathcal L^\ast  \big) \qquad \text{where} \qquad \mathcal L^\ast \coloneq \inf_{s(t)} \mathcal L[s(t)].
\end{equation}
Intuitively, the PL condition ensures that the gradient vanishes if and only if the iterate is at a global minimizer. For gradient flows, the PL condition is exactly equivalent to imposing exponential convergence of the residual cost \citep{wensing2020beyond,kozachkov2023generalization}. Since the PL inequality may hold for a range of constants, we write \(\mu_\star\) for the optimal PL constant, i.e., the supremum over all \(\mu\ge 0\) for which the PL inequality holds. Holding everything else fixed, a larger \(\mu_\star\) corresponds to an easier optimization problem. For more details on the finite-dimensional PL inequality, we refer readers to \citet{karimi2016linear} or Section 3.1 of \citet{gonzalez2025predictability}.  We note that the merit functional \eqref{eq:L2_merit_functional} is by no means unique: one could also consider the $L^1$ norm of the residual instead of the $L^2$ norm, or one could consider a weighted $L^2$ norm. The PL lower bounds we will derive extend to other differentiable residual
penalties that themselves satisfy a PL inequality. We elaborate on these two points in \cref{app:choice_merit_function}.

\paragraph{Incremental stability.}
To estimate the PL constant \(\mu_\star\), we need the gradient of the merit functional \eqref{eq:L2_merit_functional}. This in turn requires understanding how small perturbations to a candidate trajectory $s(t)$ affect its violation of the ODE. This sensitivity is characterized by the variational dynamics associated with the IVP along a trajectory \(x(t)\)
\begin{equation}\label{eq:variational_dynamics}
\delta \dot{x} = J(x(t),t)\,\delta x,
\qquad
J(x(t),t) := \frac{\partial f}{\partial x}(x(t) ,t),
\end{equation}
which describe the evolution of infinitesimal perturbations and thereby characterize the stability of nearby trajectories. If we fix an initial time \(\tau\), and consider how a perturbation \(\delta x(\tau)\) evolves along a candidate trajectory \(s(t)\) to a later time \(t\), we find that this evolution is linear and is described by the state-transition matrix \(\Phi_s(t,\tau)\). The subscript $s$ denotes that the state-transition matrix is computed along a particular trajectory $s(t)$. A direct calculation\footnote{Fix \(\tau\) and define \(z(t):=\Phi_s(t,\tau)\delta x(\tau)\). Then \(\dot z(t)=J(s(t),t)z(t)\) and \(z(\tau)=\delta x(\tau)\). Since \(\delta x(t)\) satisfies the same linear IVP, uniqueness implies \(\delta x(t)=\Phi_s(t,\tau)\delta x(\tau)\).} shows that \(\Phi_s(t,\tau)\) satisfies the linear matrix differential equation
\vspace{-0.8em}
\begin{equation}\label{eq:state_transition_matrix}
\frac{d}{dt}\Phi_s(t,\tau)
=
J(s(t),t)\,\Phi_s(t,\tau),
\qquad
\Phi_s(\tau,\tau)=I.
\end{equation}
Thus, \(\Phi_s(t,\tau)\) encodes the cumulative effect of the Jacobian along the trajectory \(s(\cdot)\), and thereby determines the growth or decay of perturbations.

\section{Results}
\label{sec:methods}
As noted in the introduction, a larger PL constant \(\mu_\star\) corresponds to a better-conditioned optimization problem. Our goal is therefore twofold: (i) to establish positive conditions under which \(\mu_\star\) remains bounded away from zero, characterizing regimes where optimization is tractable; and (ii) to identify negative conditions under which \(\mu_\star\) necessarily approaches zero, revealing fundamental limitations on optimization efficiency.

\subsection{Stability and the PL Constant}
\label{subsec:pl_bounds}
We consider two major types of behavior for the variational dynamics \eqref{eq:variational_dynamics}, which we refer to as \CaseOneName{} and \CaseTwoName. In \CaseOneName, perturbations decay exponentially along every admissible trajectory, which is a strong form of incremental stability. This can be seen in \cref{fig:main_idea}, top row. In \CaseTwoName, perturbations grow exponentially along some admissible trajectory, which is a strong form of incremental instability, typical of chaotic systems. This can be seen in \cref{fig:main_idea}, bottom row.

\vspace{-0.4em}
\phantomsection\label{case:stable}%
\subsubsection*{Case 1: Incrementally Stable Systems}

In this case, suppose there exists an overshoot constant \(a \ge 1\) and a
contraction rate $c>0$ such that, for every admissible trajectory
\(s(\cdot)\) and all \(0\le\tau\le t\le T\), the state-transition matrix
\eqref{eq:state_transition_matrix} satisfies
\begin{equation}
\label{eq:stable_transition_bound}
\| \Phi_s(t,\tau) \| \le a e^{-c (t-\tau)}.
\end{equation}
This condition resembles the standard notion of contraction in nonlinear control theory \citep{lohmiller1998contraction,FB-CTDS}. The subtlety here is that the exponential decay estimate must hold uniformly along \textit{every candidate trajectory} $s(\cdot)$ encountered during optimization, including trajectories that do not satisfy the ODE. It is therefore a much stronger requirement than imposing the same stability condition only along solutions of the IVP. This uniformity is needed because the PL inequality is a global statement about the optimization landscape and therefore requires a bound on perturbation growth along all candidate trajectories. We return to this requirement in \cref{subsec:linearized_updates,sec:experiments}.

\begin{restatable}[Incremental stability implies a PL inequality]{thm}{stablepl}
\label{thm:stable_pl}
Under the decay estimate \eqref{eq:stable_transition_bound}, the merit functional
\eqref{eq:L2_merit_functional} satisfies the Polyak--\L ojasiewicz inequality
\eqref{eq:pl_functional} with $\mathcal L^\ast=0$, and its optimal PL
constant obeys
\begin{equation}
\label{eq:stable_pl_lower}
\sqrt{\mu_\star}
\, \;\ge\; \,\frac{c}{a} \cdot \frac{1}{1-e^{-cT}}
\, \;\ge\; \,
\frac{c}{a}
\;>\;0.
\end{equation}
\end{restatable}
\begin{proof}
The proof is given in \cref{app:proof_stable_pl}.
\end{proof}
The key consequence of \cref{thm:stable_pl} is that the PL constant remains bounded away from zero independently of the time horizon $T$. Thus, extending the trajectory does not weaken the PL guarantee below $c^2/a^2$. The bound also separates the roles of the two stability constants: faster contraction strengthens the guarantee, whereas larger transient amplification, represented by the overshoot $a$, weakens it.

\phantomsection\label{case:unstable}%
\subsubsection*{Case 2: Exponentially Unstable Systems}

We now consider the case of exponential growth along the solution. Here, an upper bound on perturbation
growth is not enough: we need a lower bound that guarantees that some
perturbations actually grow. Unlike the stable case, this condition only
needs to hold along the exact solution of the IVP. Let $x(\cdot)$ solve \eqref{eq:nonlinear_IVP}. Suppose there are constants
$a\ge 1$, $0<b\le 1$, and a growth rate $\lambda>0$ such that, for all
$0\le\tau\le t\le T$,
\begin{equation}
\label{eq:unstable_transition_bounds}
b e^{\lambda(t-\tau)}
\;\le\; \|\Phi_x(t,\tau)\|
\;\le\; a e^{\lambda(t-\tau)}.
\end{equation}

The lower bound is on the operator norm of $\Phi_x$, so it only requires
growth in some direction; other directions may contract. The upper bound
controls how unevenly this growth can occur over time. Together, the two
bounds allow us to identify a perturbation that grows throughout the
interval, which is the key ingredient in the proof. There is also an important difference in the scope of the two
cases. To lower bound the global PL constant, we needed control
along every candidate trajectory. To upper bound it, it is enough to
find trajectories near the solution for which the gradient is small
relative to the loss. This is why \eqref{eq:unstable_transition_bounds} only concerns
$x(\cdot)$, as opposed to all possible candidate trajectories $s(t)$.

\begin{restatable}[Instability implies a vanishing PL constant]{thm}{unstablepl}
\label{thm:unstable_pl}
Suppose \eqref{eq:unstable_transition_bounds} holds. Then, for $\lambda T\ge 2$, the optimal
PL constant of the merit functional \eqref{eq:L2_merit_functional} obeys
\begin{equation}
\label{eq:unstable_pl_upper}
\sqrt{\mu_\star}
\;\le\;
\frac{ e \lambda a^2}{b} e^{-\lambda T}.
\end{equation}
Note that, for fixed $a$, $b$, and $\lambda$, the PL constant
$\mu_\star$ goes to zero as $T\to\infty$.
\end{restatable}
\begin{proof}
The proof is given in \cref{app:proof_unstable_pl}.
\end{proof}
The interpretation of this result is that, if a system is exponentially unstable, then the PL constant can be made arbitrarily small by taking a long enough time horizon. From the optimization point of view, this means that the problem becomes exponentially ill-conditioned and therefore increasingly difficult to solve efficiently as the time horizon $T$ grows.

\subsection{Modifying the Optimization Step}
\label{subsec:linearized_updates}
So far we have focused on the merit functional and its PL constant, which roughly controls the difficulty of the optimization landscape. However, we have not discussed the actual optimization algorithm itself.  We now consider how the trajectory guess is updated at each iteration. The aim is to control how errors propagate through
the update while keeping the original IVP as its fixed-point condition.
This allows us to study updates without requiring them to minimize a
particular merit functional. A general approach is to consider the instantaneous loss $\ell(t) \coloneq \frac{1}{2} \| r(t) \|^2$ of the residual $r(t)=\dot s(t)-f(s(t),t)$ at some time $t$.
A small perturbation (formally, a variation) of the trajectory $s(t)$ will change the residual $r(t)$, and therefore change the instantaneous loss. Going forward, we will drop the explicit dependence on time $t$ whenever it is clear from context. The linearized change in the loss is
\begin{equation}\label{eq:instant_loss}
\delta \ell \, = \, r^\top \delta r \, = \, r^\top \big(\delta \dot{s} - J(s,t) \, \delta s \big).
\end{equation}
We can choose a perturbation $\delta s$ that reduces the instantaneous loss. A natural choice is
\[\delta \dot{s}  = J(s,t)\delta s - r(t), \quad \implies \quad \delta \ell = - r^\top r \, \le \, 0. \]
The actual update to $s(t)$ at optimization step $i$ is then given by
\begin{equation}\label{eq:deer}
   s^{(i+1)}(t) = s^{(i)}(t) + \delta s, \quad \text{where} \quad \delta \dot{s} = J(s^{(i)},t)\, \delta s - r^{(i)}(t).
\end{equation}
This turns out to correspond to a Newton correction, the continuous-time counterpart of DEER \citep{lim2024parallelizing}. Unlike \eqref{eq:nonlinear_IVP}, this ODE is \emph{linear} in $\delta s$, and this is the source of parallelism. On a grid of $N$ time steps it becomes a linear recurrence $\delta s_{n+1}=\Gamma_n\,\delta s_n+c_n$, whose coefficients depend only on the current guess and are computed for all $n$ at once. Because composing affine maps is associative, a parallel scan \citep{BlellochTR90} then solves the recurrence in $O(\log N)$ time (\cref{app:pscan_gentle}). Of course, this is not the only update that reduces the instantaneous loss. We can also consider a more general linearized update of the form
\[
\delta \dot{s} = A(s,\delta s,t)\delta s-B(s,\delta s,t)r(t), \, \, \implies \, \,
\delta \ell = r^\top\bigl(A(s,\delta s,t)-J(s,t)\bigr)\delta s
              -r^\top B(s,\delta s,t)r,
\]
where $A(s,\delta s,t)$ and $B(s,\delta s,t)$ are arbitrary matrices. Thus, as long as the symmetric part of $B(s,\delta s,t)$ is positive definite and $ \| A(s,\delta s,t)- J(s,t)\|$ is sufficiently small, the instantaneous loss will be reduced. When $A$ and $B$ do not depend on $\delta s$, the update is still a linear ODE in $\delta s$, and it parallelizes in the same way as the Newton update. Of course, different choices of instantaneous loss functions are possible, which lead to different linearized updates.

\paragraph{Damped Newton and LASER.}
One particularly simple choice is to pick $A(s,\delta s,t) = J(s,t) - \alpha I$ and $B = I$, which damps the Newton correction in case the system, or the current guess, is unstable:
\[\delta \dot{s}  = \big(\,  - \alpha I + J(s,t) \, \big)\,\delta s - r(t). \]
The transition matrix of this update is $e^{-\alpha(t-\tau)}\Phi_s(t,\tau)$. Note that this update cannot be achieved via an exponential weighting of the merit functional, because that also requires modifying the residual $r(t)$. Weighting the residual by $e^{-2\alpha t}$ gives a horizon-independent PL bound once $\alpha$ exceeds the growth rate (\cref{thm:discounted_ct_pl}), but it does not change the Newton correction (\cref{app:discount_coordinates}). With a constant $\alpha$, the discrete analogue scales the Jacobians that propagate corrections, as in scale-ELK \citep{gonzalez2024towards}. We instead set $\alpha$ adaptively at every optimization step, using the finite-time Lyapunov exponent of the current guess,
\begin{equation}\label{eq:laser_ct}
\lambda(s) = \frac{1}{T}\log\|\Phi_s(T,0)\|, \qquad \alpha = \max\{0,\ \lambda(s) + \epsilon\}, \qquad \epsilon > 0,
\postdisplaypenalty=-300
\end{equation}
so that the damped transition matrix over the whole horizon has norm at most $e^{-\epsilon T}$. We call our novel method LASER (\textbf{L}yapunov-\textbf{A}ware \textbf{S}cale \textbf{E}LK \textbf{R}egularization; \cref{app:laser_derivation}). To avoid a sequential bottleneck, we rely on a recently introduced PiT algorithm for computing the finite-time largest Lyapunov exponent \citep{heinsen2025generalized}.

\paragraph{Picard and Jacobi.}
We recover two familiar methods by taking $B=I$. Picking $A=0$,
with zero correction at $t=0$, gives standard Picard iteration.
Jacobi iteration needs an $A$ that also depends on the correction, $A(s,\delta s,t)=\int_0^1 J(s+\theta\delta s,t)\,d\theta$. The update is then no longer linear in $\delta s$, and it is parallelized across time intervals instead:
solving the correction independently on each interval,
with zero correction at its left endpoint, gives exact-flow Jacobi
iteration. Under \CaseOne, the latter converges geometrically.
Both derivations and the Jacobi convergence proof are given in
\cref{app:proof_nonlinear_jacobi}.
Jacobi also converges geometrically under contraction on average, even
when individual time steps are expansive
(\cref{app:contraction_on_average}).
\begin{remark}[Choosing the step size for a fixed iteration budget]
\label{rem:step_size_selection}
Let \(\phi(t;x_0)\) be the solution of \eqref{eq:nonlinear_IVP}.
On a uniform grid with step size \(h=T/K\), let \(\hat{s}\) be the piecewise-linear interpolant of the exact discrete solution.
Furthermore, let \(\hat{p}_M\) be the piecewise-linear interpolant after \(M\) parallel iterations.
Integrating
the pointwise triangle inequality gives
\begin{equation}\label{eq:error_decomposition}
E(M,h;T,x_0)
:= \int_0^T \|\hat{p}_M(t)-\phi(t;x_0)\|\,dt
\;\leq\; \underbrace{\|\hat{p}_M-\hat{s}\|_{L^1}}_{E_M^{\mathrm P}\text{ (parallelization)}}
   + \mkern18mu \underbrace{\|\hat{s}-\phi\|_{L^1}}_{\mathclap{E^{\mathrm S}\text{ (discretization)}}}.
\end{equation}
Refining the grid typically reduces \(E^{\mathrm S}\) but can increase
\(E_M^{\mathrm P}\). For example, with Jacobi, \(M\) sweeps recover the exact discrete
trajectory through time \(\min\{Mh,T\}\), so a smaller \(h\) can shorten
the interval of guaranteed agreement. \Cref{app:jacobi-bounds}
derives an upper bound on \(E_M^{\mathrm P}+E^{\mathrm S}\) for Jacobi and
shows how to choose \(h\) by minimizing this bound for fixed \(M\) (\cref{fig:step-size}).
\end{remark}
\section{Experiments}
\label{sec:experiments}

Our experiments demonstrate the speedup of PiT solvers, and test their reliability when the bound \eqref{eq:stable_transition_bound} is not guaranteed along every candidate trajectory. In \cref{subsec:learned_contracting_model}, we train a contracting model from demonstrations on long rollouts, where PiT solvers are  ${\sim}35\times$ faster than a sequential solver. In \cref{subsec:beyond_global_stability}, we solve a bistable Lorenz system from an unstable initial guess, where the undamped Newton update diverges. In both, the adaptively damped update LASER (\cref{subsec:linearized_updates} and \cref{app:laser_derivation}) is the most reliable solver.

\subsection{Stable Imitation Learning}
\label{subsec:learned_contracting_model}
\begin{figure}[!htb]
    \centering
\includegraphics[width=1\linewidth]{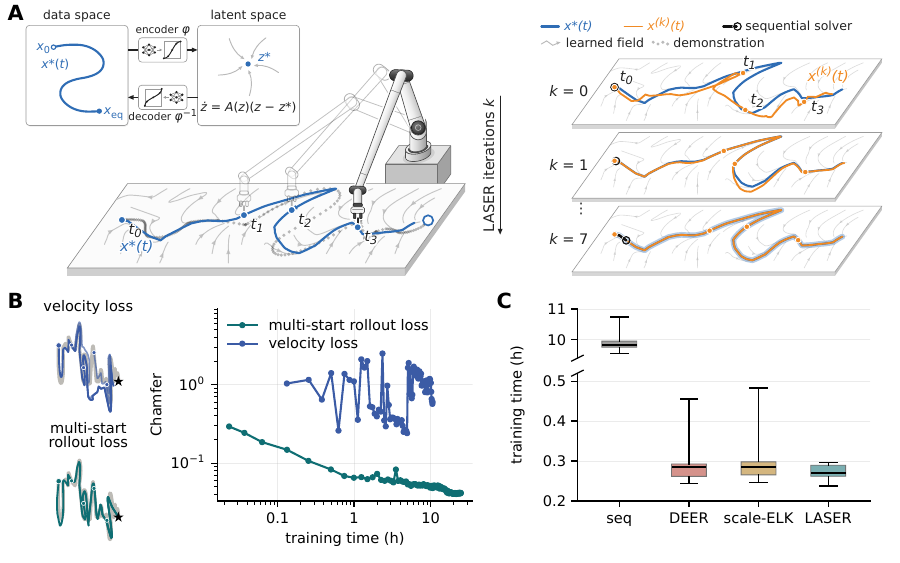}
    \vspace{-2.2em}
    \caption{Training ELCD on long rollouts.
    \textbf{A}: left, schematic of the ELCD model (inset) and a rollout $x^\star (t)$ of the learned field; right, a PiT solver finds the trajectory via fixed-point iterations.
    \textbf{B}: left, rollouts of the best seed for each loss ($\bullet$: starts; $\bigstar$: goal); right, Chamfer distance between rollouts and training demonstrations during training (one seed). With the same training time, the model trained with the multi-start rollout loss and a PiT solver reaches a lower Chamfer distance than the velocity-trained model.
    \textbf{C}: training time of different solvers over $10{,}000$ optimizer steps (10 seeds). The PiT solvers are ${\sim}35\times$ faster than the sequential solver. LASER has the lowest median wall-clock time and the smallest spread. Details in \cref{app:elcd_figure}.}
    \label{fig:elcd}
    \vspace{-0.5em}
\end{figure}

There has been much work in machine learning and robotics on enforcing stability of learned dynamical models \citep{khansari2011learning,ijspeert2013dynamical,kozachkov2020achieving,revay2020contracting,jafarpour2021robust,kozachkov2022rnns,jaffe2024learning,beik2024neural}. One major reason for this interest is that stable systems can be robust and safe in the presence of bounded disturbances. Many of the stability conditions for these models are stated in continuous time, making them an ideal target for applying our theory. In particular, \citet{jaffe2024learning} and \citet{beik2024neural} recently developed a continuous-time framework for learning contracting dynamics from demonstrations through latent dynamics of the form
\begin{equation}
  \dot{z} = A_\theta(z)\,(z - z^\star), \qquad A_\theta(z) + A_\theta(z)^\top \preceq -2\alpha I,
  \label{eq:elcd}
\end{equation}
composed with a learned diffeomorphism $z = \varphi(x)$ to the data space
(\cref{fig:elcd}A). Here $\theta$ contains the learnable parameters of a neural network.

\citet{jaffe2024learning} show that \eqref{eq:elcd} is contracting in a state-dependent metric, and hence incrementally stable; they call this model Extended Linearized Contracting Dynamics (ELCD).
This guarantee holds along the solutions of  \eqref{eq:elcd}, whereas our bound \eqref{eq:stable_transition_bound} must hold along every candidate trajectory, which ELCD does not guarantee (\cref{app:elcd_contraction}). ELCD is therefore a natural test case for the damped updates of \cref{subsec:linearized_updates}.

To demonstrate the utility of time parallelization in this setting, we first extend ELCD to include longer multi-start rollouts during training on chained LASA handwriting demonstrations (\cref{app:elcd_tasks,app:elcd_training}), whereas previously the model was only trained to predict the next time instant (velocity loss). We then show that this significantly improves performance (\cref{fig:elcd}B). Every optimizer step must now integrate the learned ODE over a long rollout, which is slow sequentially. A PiT solver recovers faster training times while retaining this improved performance. We test three different choices for the matrix $A(s,\delta s,t)$ in \cref{subsec:linearized_updates} (DEER, scale-ELK, and LASER), and detail these in \cref{app:elcd_solvers}. Overall, all three achieve a ${\sim}35\times$ speedup over the sequential solver in total training wall-clock time for the multi-start rollout loss, and LASER is the fastest and most consistent (\cref{fig:elcd}C): DEER and scale-ELK occasionally fail to converge and fall back to the sequential solver, whereas LASER never does (\cref{app:elcd_more}).

\subsection{Bistable Dynamics with an Unstable Initial Guess}
\label{subsec:beyond_global_stability}
\begin{figure}[!htb]
    \centering
    \includegraphics[width=\textwidth]{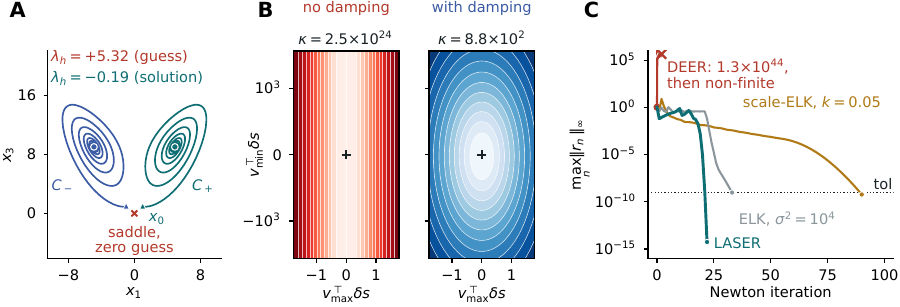}
    \caption{%
    Solving a bistable Lorenz system from an unstable initial guess
    ($N = 10^3$ time steps).
    \textbf{A}: the trajectory from $x_0$ settles at $C_+$ and its mirror
    image at $C_-$ ($x_1$--$x_3$ plane); the zero initial guess is the
    constant trajectory at the saddle. $\lambda_h$ is the finite-time
    Lyapunov exponent \eqref{eq:finite_time_exponent}.
    \textbf{B}: contours of the Gauss--Newton model of the merit functional
    around the initial guess ($+$), without and with the damping
    \eqref{eq:laser_rule} of LASER. The axes are the components of the step
    $\delta s$ along the right singular vectors $v_{\max}$ and $v_{\min}$ of
    the Jacobian of the residual with the largest and smallest singular
    value; $\kappa$ is the condition number of this Jacobian.
    \textbf{C}: residual against iteration (dotted line: tolerance
    $10^{-9}$). DEER returns a non-finite iterate at its second step.
    Scale-ELK and ELK reach the tolerance in $90$ and $33$ iterations, LASER
    in $22$ (its $10$ rejected trial steps are not drawn).}
    \label{fig:lorenz_bistable}
    \vspace{-0.5em}
\end{figure}

\looseness=-1
We show empirically that the ``global'' requirement of \eqref{eq:stable_transition_bound} can sometimes be relaxed to a ``local'' one when using damped PiT solvers such as LASER.
We use the Lorenz system with parameters $\rho = 10$, $\sigma = 10$, $\beta = 8/3$, which is
\emph{bistable and non-chaotic}: solutions settle at one of two stable equilibria $C_\pm$, and the origin is a saddle. We choose this system because, even though its solutions are not chaotic, a smooth curve through the vector field that is not a solution can still have a positive finite-time Lyapunov exponent \eqref{eq:laser_ct}, computed \textit{as if} the curve were a solution to the Lorenz ODE. Undamped Gauss--Newton, whose iterates are such curves, therefore struggles to parallelize bistable Lorenz efficiently (\cref{fig:lorenz_bistable}).

The zero initial guess, the constant trajectory at the saddle, has a finite-time Lyapunov exponent of $\lambda_h = +5.32$, against $-0.19$ along the solution (\cref{fig:lorenz_bistable}A). Undamped Gauss--Newton (DEER) therefore takes a first step of order $e^{\lambda_h T}$ and diverges, while the damped variants ELK, scale-ELK \citep{gonzalez2024towards}, and LASER converge (\cref{fig:lorenz_bistable}C). LASER, which adapts its damping at every iteration, makes the Gauss--Newton model at this guess well conditioned (\cref{fig:lorenz_bistable}B) and needs no tuning. Its iteration count does not grow with the horizon, and at $N \geq 10^4$ it needs the fewest iterations. It is also the fastest in wall-clock time at every horizon, about $4\times$ faster than the fastest PiT baseline, and over $9\times$ faster than the sequential solver at $N \geq 10^4$ (\cref{app:lorenz}).

\paragraph{Additional experiments.}
\Cref{subsec:gpu_scaling} reports single- and multi-GPU scaling for a
frozen contracting RNN, where Jacobi remains competitive without storing
Jacobians. \Cref{subsec:contracting_ssm} studies end-to-end training
of a globally contracting nonlinear SSM, including a contractivity ablation
and an accuracy--speed tradeoff. \Cref{subsec:robotic_control}
examines neural and adaptive controllers for a two-link robot, where
stabilizing feedback enables parallel simulation and training. The DEER variants used there are described in \cref{app:deer_exp}.
\vspace{-0.5em}
\section{Discussion}
We have shown that the stability of nonlinear ODEs is directly tied to our ability to parallelize them in time. This connection is not an artifact of a particular numerical discretization or optimizer, but rather an intrinsic property of the ODEs themselves. We establish this by connecting dynamical systems theory with modern optimization theory, showing that solutions to ODEs can be viewed as global minimizers of a merit functional that satisfies a Polyak--\L ojasiewicz (PL) condition. We then relate the stability of the ODE to the PL constant, showing that incrementally stable systems yield PL bounds that do not deteriorate as the time horizon grows, whereas incrementally unstable systems (including chaotic systems) correspond to PL constants that decay exponentially with the time horizon.

Our theory provides a blueprint for co-designing neural networks jointly with PiT algorithms to achieve faster training. Stability influences the number of iterations required for a parallel rollout, while the structure of the state Jacobian determines the cost of each iteration. For example, a recurrent model with small block-diagonal Jacobians admits inexpensive parallel Newton updates \citep{danieli2025pararnn}. On the other hand, global stability is a strong and sometimes restrictive constraint on neural network expressivity. Our experiments indicate that global incremental stability is sufficient but not necessary for efficient parallelization in time. This motivates future theoretical work that relaxes these global conditions to local ones, potentially enabling the design of learned dynamical systems that are both expressive and parallelizable in time. Another direction for future work is extending our analysis to hybrid systems \citep{lohmiller2000nonlinear}, which are not always differentiable. This will require careful approximations and new optimizers, as was done for non-differentiable MCMC updates in \citet{pmcmc}. Extending our convergence guarantees to account for discrete transitions remains an interesting open direction. Additionally, we will investigate whether contraction metrics and norms can inform the design of better optimizers for PiT algorithms, for example through novel preconditioners.

Building on our imitation learning experiments, model predictive control (MPC) with world models is a natural application for PiT methods, particularly when a learned world model is used to evaluate many candidate action sequences \citep{hansen2024tdmpc2}. Parallelizing each rollout across time could reduce the delay between observing the state and choosing an action. Our weighted merit functional (\cref{app:discounted_residuals}) is particularly relevant in this setting. Since the controller executes only the first action before replanning, it may be advantageous to resolve the early part of each rollout more accurately under a fixed compute budget. Further applications include energy-based models and diffusion models, both of which often exhibit stability properties favorable to the PiT perspective. For diffusion models, parallel sampling across denoising steps has already demonstrated practical speedups \citep{Shih2023,tang2024accelerating}. Studying perturbation growth along the probability flow ODE could help identify which portions of the denoising trajectory can be solved efficiently in parallel.

\pagebreak

\section*{Acknowledgment}
ZL, EFG, and LK thank the Carney Institute for Brain Science computing condo, as well as the Center for Computation and Visualization, Brown University. LK also thanks Scott Linderman (Stanford) for many helpful conversations about PiT methods. IM's contribution was supported in part by the Australian Research Council through grants DP240101820 and IH210100030. EDS research was supported in part by grant ONR N00014-21-1-2431. ARV and FB's contribution was supported in part by the ARO NeuralSync MURI grant W911NF-24-1-0228.

\section*{Generative AI Usage}
We used large language models (LLMs) and AI agents to assist with the research, coding, and writing of this paper.

\paragraph{Writing.} We used LLMs to simplify and streamline text that we had initially written ourselves, and to assist with parts of the literature review. We have reviewed the full text of this paper, verified its accuracy, and take full responsibility for all of its claims.

\paragraph{Research.} We used LLMs and AI agents extensively as coding assistants for writing and validating research code and for generating plots. We tested the code extensively, ran sanity checks on its outputs, and manually reviewed it to confirm its correctness. We take full responsibility for all code and results reported in this paper.

\bibliography{refs}

\clearpage
\appendix
\crefalias{section}{appendix}%
\crefalias{subsection}{appendix}%
\crefalias{subsubsection}{appendix}%
\section*{Appendix}
\startcontents[appendices]
\printcontents[appendices]{}{1}{}

\pagebreak

\section{Related Work}
\label{app:related_work}

Parallel-in-time methods have been studied for more than half a century,
beginning with the work of \citet{nievergelt1964parallel}. Although their implementations have changed
with the available hardware, the underlying motivation remains the same:
to compute different parts of a trajectory simultaneously, despite the
sequential dependence imposed by the dynamics. For broader accounts of
this literature, we refer readers to \citet{gander201550} and
\citet{ong2020applications}.

\paragraph{Classical parallel-in-time methods.}
Several major approaches have emerged from this early work. Multiple
shooting methods divide the time interval into smaller intervals and
iteratively enforce agreement between their solutions
\citep{Bellen1989,chartier1993parallele}. Waveform relaxation instead
iterates over entire trajectories of coupled subsystems
\citep{lelarrasmee1982waveform}. Multigrid methods introduce corrections
at different temporal resolutions \citep{hackbusch1984parabolic}.
A particularly influential method is Parareal
\citep{lions2001parareal}, which combines inexpensive sequential coarse
integration with more accurate integrations performed in parallel.
Its connections to multiple shooting and multigrid, together with
convergence results, were developed by \citet{GanderVandewalle2007}.
Other major developments include multigrid reduction in time
(MGRIT; \citealp{falgout2014parallel}) and the parallel full approximation
scheme in space and time (PFASST; \citealp{emmett2012toward}).
Finally, certain nonlinear ODEs admit an analytic transformation into linear ODEs, thus allowing for direct parallelization \citep{farsang2026riccati}.
These methods provide several ways of organizing parallel computation;
our work focuses on how the underlying dynamics affect the conditioning
of trajectory optimization and the convergence of particular iterations.

\paragraph{Parallel nonlinear equation solving.}
Recasting a sequential computation as a system of nonlinear equations
also has a long history. \citet{Bellen1989} developed parallel iterations
for nonlinear recurrences, including those obtained from numerical ODE
solvers. \citet{chartier1993parallele} studied related shooting methods
for dissipative ODEs, already identifying dissipation as an important
condition for effective parallel solution. More recently,
\citet{song2021} applied nonlinear Jacobi and Gauss--Seidel iterations
to accelerate feedforward computations in machine learning.
DEER \citep{lim2024parallelizing} and DeepPCR
\citep{danieli2023deeppcr} use Newton-type iterations, solving the
resulting linear systems using associative scans, also known as parallel cyclic
reduction. \citet{iacob2025parallel} similarly combine
Newton's method with parallel scans to solve discretized nonlinear ODEs.
Our analysis is motivated by these methods and by the need to understand
when their parallel iterations converge quickly enough to yield a
computational advantage.

\paragraph{Stability and optimization conditioning.}
The closest theoretical work is
\citet{gonzalez2025predictability}, who connect the stability of
discrete-time nonlinear systems to the conditioning of the optimization
problems used to evaluate them. Their results distinguish stable
systems from unstable systems whose conditioning deteriorates
exponentially with sequence length. We develop this connection directly
for continuous-time ODEs, before selecting a numerical discretization.
Our analysis uses the Polyak--\L ojasiewicz inequality
\citep{polyak1963gradient,karimi2016linear} to relate the conditioning of
the residual functional to the growth or decay of perturbations.
This separates properties of the continuous-time dynamics from those
introduced by the numerical scheme, and allows us to examine how
discretization error and incomplete parallel convergence jointly affect
solution accuracy.

\paragraph{Common frameworks for iterative solvers.}
\citet{gonzalez2026a} give a common description of Newton, quasi-Newton,
Picard, and Jacobi iterations for discrete sequential models using
linear dynamical systems. Different choices of the approximate
linearization lead to different algorithms and convergence properties.
Our trajectory-update formulation provides a continuous-time counterpart
to this perspective. It recovers Picard iteration, Newton-type
corrections, and exact-flow Jacobi updates, and connects their behavior
to the stability of the underlying ODE. In particular, our Jacobi
analysis gives geometric convergence under incremental stability and
makes explicit how the convergence rate depends on the length of each
time interval.

\paragraph{Stabilization and weighted errors.}
Instability can make parallel updates unreliable even when the desired
solution is stable, because the linearization is evaluated along the
current trajectory guess. \citet{gonzalez2024towards} address numerical
instability through regularized Newton-type methods \citep{NocedalWright, Sarkka-lm}, including ELK and
scale-ELK. Our LASER method builds on this direction by adapting the
damping to estimated perturbation growth along the current iterate.
A related approach is to change how errors at different times are
weighted. \citet{antonucci2026finite} study convergence and stopping
criteria for time-decomposition methods using weighted interface
defects. We instead analyze exponential weighting of the continuous-time
ODE residual and its effect on the PL bound in the corresponding
weighted norm. This distinguishes improving conditioning in a weighted
metric from recovering an unstable trajectory accurately in the
original coordinates. Another related approach is GTF-DEER \citep{gtfdeer}, which is a technique for learning chaotic dynamics by using teacher forcing to reduce the spectral norm of the dynamics Jacobians.

\paragraph{State-space models and learned stable dynamics.}
Modern state-space architectures such as S5
\citep{smith2022simplified} and Mamba \citep{gu2023mamba} exploit
recurrences that are linear in the hidden state, allowing direct
evaluation by parallel scans \citep[see also][]{martin2018parallelizing, kaul_lds}. Nonlinear state transitions generally
require additional iteration, making their stability relevant to
parallel efficiency. Separately, contraction theory
\citep{lohmiller1998contraction} has motivated learned dynamical models
with stability and robustness guarantees, including neural contractive
dynamical systems \citep{beik2024neural} and extended linearized
contracting dynamics \citep{jaffe2024learning}. Our work connects these
modeling choices to the computational cost of trajectory evaluation.
The imitation-learning experiments also examine the distinction between
stability along solutions and stability along the intermediate
trajectory guesses encountered by a parallel solver.

\section{Proofs of the Continuous-Time PL Bounds}
\label{app:proof_ct_pl}

\subsection{Proof of \cref{thm:stable_pl}}
\label{app:proof_stable_pl}

\stablepl*

\begin{proof}
The idea is to find a trajectory correction that reduces the residual at a
known rate. Stability will ensure that this correction is not too large.
The loss therefore cannot have a small gradient unless the residual is
also small.
Fix a candidate trajectory $s$ and write
\[
r_s(t)=\dot s(t)-f(s(t),t),
\qquad
A_s(t)=J(s(t),t).
\]
Recall that $\mathcal L[s]=\frac12\|r_s\|_{L^2}^2$, where
$\|r_s\|_{L^2}^2=\int_0^T\|r_s(t)\|_2^2\,dt$. The exact solution has zero
residual, so $\mathcal L^\ast=0$.

\paragraph{Step 1: Choose a correction that reduces the residual.}
Let $\eta$ solve the linear ODE
\[
\dot\eta(t)=A_s(t)\eta(t)+r_s(t),
\qquad \eta(0)=0.
\]
This is the linearized dynamics driven by the current residual. To see
why it is useful, consider the corrected trajectory $s-\varepsilon\eta$.
It has the same initial condition as $s$, and a first-order expansion gives
\[
r[s-\varepsilon\eta]
=r_s-\varepsilon(\dot\eta-A_s\eta)+o(\varepsilon)
=(1-\varepsilon)r_s+o(\varepsilon).
\]
Thus, subtracting a small multiple of $\eta$ removes that same fraction of
the residual, to first order.

\phantomsection\label{step:stable_pl_2}%
\paragraph{Step 2: Use stability to bound the size of the correction.}
The solution of the linear ODE is
\[
\eta(t)=\int_0^t\Phi_s(t,\tau)r_s(\tau)\,d\tau.
\]
The decay estimate \eqref{eq:stable_transition_bound} therefore gives
\[
\|\eta(t)\|_2
\le \int_0^t ae^{-c(t-\tau)}\|r_s(\tau)\|_2\,d\tau.
\]
Each residual value drives the correction at later times, but its effect
decays exponentially. The total weight of this decay is at most
\[
B_T:=\int_0^T ae^{-cu}\,du=\frac{a(1-e^{-cT})}{c}.
\]
We can turn this observation into an $L^2$ bound using Cauchy--Schwarz:
\[
\begin{aligned}
\|\eta(t)\|_2^2
&\le
\left(\int_0^t ae^{-c(t-\tau)}\,d\tau\right)
\left(\int_0^t ae^{-c(t-\tau)}\|r_s(\tau)\|_2^2\,d\tau\right)\\
&\le B_T\int_0^t ae^{-c(t-\tau)}\|r_s(\tau)\|_2^2\,d\tau.
\end{aligned}
\]
Integrating over $t$ and switching the order of integration then gives
\[
\|\eta\|_{L^2}^2
\le B_T\int_0^T\|r_s(\tau)\|_2^2
          \left(\int_\tau^T ae^{-c(t-\tau)}\,dt\right)d\tau
\le B_T^2\|r_s\|_{L^2}^2.
\]
In other words, the linear system has $L^2$ input-output gain at most $B_T$:
\begin{equation}
\label{eq:stable_pl_inverse_bound}
\|\eta\|_{L^2}\le B_T\|r_s\|_{L^2}.
\end{equation}

\phantomsection\label{step:stable_pl_3}%
\paragraph{Step 3: Compare the decrease in loss with the gradient.}
Step 1 shows that
\[
\left.\frac{d}{d\varepsilon}\mathcal L[s-\varepsilon\eta]
\right|_{\varepsilon=0}
=-\|r_s\|_{L^2}^2.
\]
By the definition of the gradient, the same derivative is
$-\langle\nabla\mathcal L[s],\eta\rangle_{L^2}$.\footnote{Here the gradient
norm means the largest absolute directional derivative per unit $L^2$
trajectory perturbation, with perturbations in $H^1$ that vanish at $t=0$.
When an $L^2$ gradient exists, this is its usual norm. If these directional
derivatives are unbounded, we take the norm to be $+\infty$, and the PL
inequality is automatic. The calculation therefore only needs the case
of a finite gradient norm.}
Using Cauchy--Schwarz once more,
\begin{equation}
\label{eq:stable_pl_first_variation}
\begin{aligned}
\|r_s\|_{L^2}^2
&=\langle\nabla\mathcal L[s],\eta\rangle_{L^2}\\
&\le \|\nabla\mathcal L[s]\|_{L^2}\|\eta\|_{L^2}\\
&\le B_T\|\nabla\mathcal L[s]\|_{L^2}\|r_s\|_{L^2}.
\end{aligned}
\end{equation}
If the residual is zero, the PL inequality already holds. Otherwise,
cancel $\|r_s\|_{L^2}$ and square to obtain
\[
\frac12\|\nabla\mathcal L[s]\|_{L^2}^2
\ge \frac{1}{B_T^2}\,\frac12\|r_s\|_{L^2}^2
=\frac{c^2}{a^2(1-e^{-cT})^2}
 \bigl(\mathcal L[s]-\mathcal L^\ast\bigr).
\]
This holds for every candidate trajectory $s$, proving the claimed bound
on $\mu_\star$. Since $1-e^{-cT}\le 1$, it also gives
$\mu_\star\ge c^2/a^2$.
\end{proof}

\subsection{Proof of \cref{thm:unstable_pl}}
\label{app:proof_unstable_pl}

\unstablepl*

\begin{proof}
The idea is to introduce a perturbation over a short initial interval
and then let it follow the linearized dynamics. Its residual is confined
to that initial interval, but its size continues to grow. We then use
a backward linear ODE to turn this small residual-to-trajectory ratio
into a small PL ratio.

Write $A(t)=J(x(t),t)$, where $x$ is the exact solution, and use $L^2$
norms on $[0,T]$ throughout.

\paragraph{Step 1: Find a perturbation that keeps growing.}
Choose a unit vector $v$ that realizes the largest amplification at the
final time:
\[
\|\Phi_x(T,0)v\|_2=\|\Phi_x(T,0)\|
\ge b e^{\lambda T}.
\]
Set $z(t)=\Phi_x(t,0)v$. Since
$z(T)=\Phi_x(T,t)z(t)$, the upper bound in \eqref{eq:unstable_transition_bounds} gives
\[
b e^{\lambda T}
\le \|z(T)\|_2
\le a e^{\lambda(T-t)}\|z(t)\|_2.
\]
Thus this same initial direction satisfies
\begin{equation}
\label{eq:unstable_growing_direction}
\frac ba e^{\lambda t}
\le \|z(t)\|_2
\le a e^{\lambda t},
\qquad 0\le t\le T.
\end{equation}
This is where both growth bounds are used: growth at
the final time cannot come entirely from an arbitrarily large last
burst of amplification.

\paragraph{Step 2: Introduce the perturbation near the beginning.}
We cannot use $z$ directly, because a trajectory perturbation must vanish
at $t=0$. Instead, fix $0<\delta<T$ and gradually turn it on:
\[
\eta(t)=\chi(t)z(t),
\qquad
\chi(t)=
\begin{cases}
t/\delta, & 0\le t\le\delta,\\
1, & \delta<t\le T.
\end{cases}
\]
Because $\dot z=Az$, the residual of this perturbation under the
linearized dynamics is
\[
u(t):=\dot\eta(t)-A(t)\eta(t)=\dot\chi(t)z(t).
\]
In particular, $u$ is zero after time $\delta$: once the perturbation
has been introduced, it follows the dynamics without further forcing.
Using \eqref{eq:unstable_growing_direction},
\[
\begin{aligned}
\|u\|_{L^2}^2
&\le \frac{a^2}{\delta^2}\int_0^\delta e^{2\lambda t}\,dt
=\frac{a^2}{2\lambda\delta^2}
  \bigl(e^{2\lambda\delta}-1\bigr),\\
\|\eta\|_{L^2}^2
&\ge \frac{b^2}{a^2}\int_\delta^T e^{2\lambda t}\,dt
=\frac{b^2}{2\lambda a^2}
  \bigl(e^{2\lambda T}-e^{2\lambda\delta}\bigr).
\end{aligned}
\]
Therefore,
\begin{equation}
\label{eq:unstable_residual_ratio}
\frac{\|u\|_{L^2}^2}{\|\eta\|_{L^2}^2}
\le
\frac{a^4}{b^2\delta^2}
\frac{e^{2\lambda\delta}-1}
     {e^{2\lambda T}-e^{2\lambda\delta}}.
\end{equation}
For fixed $\delta$, the residual cost stays bounded while the trajectory
perturbation grows exponentially with $T$.

\paragraph{Step 3: Turn this ratio into an upper bound on the PL constant.}
The ratio in \eqref{eq:unstable_residual_ratio} compares a residual with
a trajectory perturbation. The PL inequality instead compares a gradient
with a residual. To connect the two, solve the backward linear ODE
\[
-\dot p(t)-A(t)^\top p(t)=\eta(t),
\qquad p(T)=0.
\]
This is the adjoint equation for the linearized dynamics. Integration
by parts, using $\eta(0)=0$ and $p(T)=0$, gives
\[
\|\eta\|_{L^2}^2
=\int_0^T(-\dot p-A^\top p)^\top\eta\,dt
=\int_0^T p^\top(\dot\eta-A\eta)\,dt
=\langle p,u\rangle_{L^2}.
\]
Cauchy--Schwarz therefore implies
\begin{equation}
\label{eq:unstable_adjoint_ratio}
\frac{\|\eta\|_{L^2}^2}{\|p\|_{L^2}^2}
\le \frac{\|u\|_{L^2}^2}{\|\eta\|_{L^2}^2}.
\end{equation}
In other words, the backward equation turns our perturbation with a
small residual into a residual $p$ whose gradient is small by comparison.

To see this for the nonlinear merit functional, let $s_\varepsilon$
solve the slightly forced IVP
\[
\dot s_\varepsilon(t)
=f(s_\varepsilon(t),t)+\varepsilon p(t),
\qquad s_\varepsilon(0)=x_0.
\]
For sufficiently small $\varepsilon$, this trajectory stays close to
$x$. Its residual is exactly $\varepsilon p$, so
$2\mathcal L[s_\varepsilon]=\varepsilon^2\|p\|_{L^2}^2$.
The gradient follows by differentiating the loss and integrating by
parts:
\[
\begin{aligned}
\nabla\mathcal L[s_\varepsilon]
&=\varepsilon\bigl(-\dot p-J(s_\varepsilon(t),t)^\top p\bigr)\\
&=\varepsilon\eta+o(\varepsilon).
\end{aligned}
\]
There is no terminal boundary term because $p(T)=0$, and the last
equality uses $s_\varepsilon\to x$ and continuity of the Jacobian.
Since $\mathcal L^\ast=0$, every valid PL constant must then satisfy
\[
\mu_\star
\le \lim_{\varepsilon\to0}
 \frac{\|\nabla\mathcal L[s_\varepsilon]\|_{L^2}^2}
      {2\mathcal L[s_\varepsilon]}
=\frac{\|\eta\|_{L^2}^2}{\|p\|_{L^2}^2}
\le \frac{\|u\|_{L^2}^2}{\|\eta\|_{L^2}^2}.
\]
Together with \eqref{eq:unstable_residual_ratio}, this gives an upper
bound for any $0<\delta<T$.

Finally, if $\lambda T\ge 2$, choose $\delta=1/\lambda$. Then
\[
\mu_\star
\le \frac{a^4}{b^2}\lambda^2
 \frac{e^2-1}{e^{2\lambda T}-e^2}
\le e^2\frac{a^4}{b^2}\lambda^2 e^{-2\lambda T},
\]
where the last inequality uses
$1-e^{2-2\lambda T}\ge 1-e^{-2}$.
For fixed $a$, $b$, and $\lambda>0$, the right-hand side tends to zero
as $T\to\infty$.
\end{proof}

\subsection{Lower Bound for a General Growth Rate}
\label{app:general_pl_bound}

Suppose that, for some $a\ge1$ and $\lambda\in\mathbb R$,
\begin{equation}
\label{eq:transition_upper_envelope}
\|\Phi_s(t,\tau)\|\le a e^{\lambda(t-\tau)}
\end{equation}
for every admissible candidate trajectory $s$ and all
$0\le\tau\le t\le T$. Then
\begin{equation}
\label{eq:ct_pl_lower}
\sqrt{\mu_\star}\ge\frac1a\frac{\lambda}{e^{\lambda T}-1},
\end{equation}
with limiting value $1/(aT)$ when $\lambda=0$. This recovers
\cref{thm:stable_pl} by taking $\lambda=-c$.

The bound follows from the same argument as \cref{app:proof_stable_pl},
with $ae^{\lambda(t-\tau)}$ in place of $ae^{-c(t-\tau)}$.
To also record the estimate for a general forcing,
fix a candidate trajectory $s$ and let $\eta$ solve
\[
\dot\eta(t)=J(s(t),t)\eta(t)+u(t),
\qquad \eta(0)=0,
\]
where $u\in L^2([0,T];\mathbb R^D)$. The solution formula and
\eqref{eq:transition_upper_envelope} give
\[
\eta(t)=\int_0^t\Phi_s(t,\tau)u(\tau)\,d\tau,
\qquad
\|\eta(t)\|_2\le\int_0^t ae^{\lambda(t-\tau)}\|u(\tau)\|_2\,d\tau.
\]
Define the total weight
\[
G_T:=a\int_0^T e^{\lambda v}\,dv
=\begin{cases}
\displaystyle a\frac{e^{\lambda T}-1}{\lambda},
&\lambda\ne0,\\[1ex]
aT,&\lambda=0.
\end{cases}
\]
Repeating the Cauchy--Schwarz estimate in \hyperref[step:stable_pl_2]{Step~2} of
\cref{app:proof_stable_pl} gives
\begin{equation}
\label{eq:general_pl_inverse_bound}
\|\eta\|_{L^2}\le G_T\|u\|_{L^2}.
\end{equation}
Equivalently, for the linearized residual map
$\mathcal J_s\eta=\dot\eta-J(s(t),t)\eta$, this says
$\|\mathcal J_s^{-1}u\|_{L^2}\le G_T\|u\|_{L^2}$.
Taking $u=r_s$ and applying \hyperref[step:stable_pl_3]{Step~3} of the same proof yields
\[
\frac12\|\nabla\mathcal L[s]\|_{L^2}^2
\ge \frac{1}{G_T^2}\bigl(\mathcal L[s]-\mathcal L^\ast\bigr).
\]
Thus $\sqrt{\mu_\star}\ge 1/G_T$, which is \eqref{eq:ct_pl_lower};
when $\lambda=0$, this becomes $\sqrt{\mu_\star}\ge1/(aT)$.
\section{Choice of Merit Functional}
\label{app:choice_merit_function}

This appendix considers two alternatives to the merit functional
\eqref{eq:L2_merit_functional}: a general differentiable penalty on the
residual (\cref{app:pl_penalties}) and an exponentially weighted $L^2$
norm (\cref{app:discounted_residuals}).

\subsection{Penalties That Satisfy a PL Inequality}
\label{app:pl_penalties}

In the main text, we focus on the squared-residual merit functional
\(\mathcal L[s]=\frac12\|r[s]\|_{L^2}^2\). A natural question is whether the
optimization behavior depends on this particular quadratic choice, or whether
different penalties on the residual can improve the Polyak--\L ojasiewicz
constant. The following result extends the PL lower-bound guarantee
to a broad class of residual merit functionals: any continuously
Fr\'echet differentiable functional of the residual that itself satisfies a
PL inequality inherits a PL lower bound when composed with the
trajectory residual map.

\begin{restatable}[PL bound under a change of merit functional]{prop}{meritchoice}
\label[proposition]{prop:PL_merit_ct}
Let \(V:L^2([0,T];\mathbb R^D)\to\mathbb R\) be continuously Fr\'echet
differentiable, and suppose that \(V\) satisfies the Polyak--\L ojasiewicz
inequality
\[
\frac12 \|\nabla V(u)\|_{L^2}^2
\ge
\mu_V \bigl(V(u)-V^\star\bigr)
\qquad
\text{for all } u\in L^2([0,T];\mathbb R^D),
\]
for some \(\mu_V>0\), where \(V^\star=\inf_{u\in L^2}V(u)\), and that
\(\nabla V(u)=0\) if and only if \(u=0\). Define
\(\mathcal L_V[s]\coloneq V(r[s])\), and suppose that
\(\sigma_{\min}(\mathcal J_s)^2\ge \gamma\) for all admissible \(s\), for
some \(\gamma>0\). Then \(\mathcal L_V\) satisfies the PL inequality
\[
\frac12 \|\nabla \mathcal L_V[s]\|_{L^2}^2
\ge
\mu_V\gamma\bigl(\mathcal L_V[s]-V^\star\bigr)
\qquad
\text{for all admissible }s.
\]
In particular,
\(\mathcal L_V[s]=V^\star\) if and only if \(r[s]=0\).
\end{restatable}

Under the upper bound \eqref{eq:transition_upper_envelope}, the inverse estimate \eqref{eq:general_pl_inverse_bound} shows
that the hypothesis on \(\sigma_{\min}(\mathcal J_s)\) holds with
\(\sqrt{\gamma} = \frac1a\,\lambda/(e^{\lambda T}-1)\)
(with value $1/(aT)$ when $\lambda=0$), so the
proposition applies to every system covered by our lower bound.

\begin{remark}
Any \(\mu\)-strongly convex, continuously Fr\'echet differentiable functional
\(V\) on \(L^2([0,T];\mathbb R^D)\) satisfies a PL inequality with
constant \(\mu_V\ge \mu\). A basic example is the weighted quadratic residual
functional
\[
V(u)
=
\frac12\int_0^T u(t)^\top M(t)u(t)\,dt,
\]
where \(M(t)=M(t)^\top\succ 0\) uniformly in \(t\), i.e., there exists
\(m>0\) such that \(u^\top M(t)u\ge m\|u\|_2^2\) for all \(u\in\mathbb R^D\)
and \(t\in[0,T]\). In this case, \(V\) is strongly convex on \(L^2\), and
therefore satisfies the hypotheses of \cref{prop:PL_merit_ct}.
\end{remark}

\begin{proof}[Proof of \cref{prop:PL_merit_ct}]
By the chain rule for Fr\'echet derivatives,
\(\nabla \mathcal L_V[s]=\mathcal J_s^\ast \nabla V(r[s])\).
Since the nonzero singular values of \(\mathcal J_s\) and
\(\mathcal J_s^\ast\) coincide,
\[
\|\mathcal J_s^\ast v\|_{L^2}
\ge
\sigma_{\min}(\mathcal J_s)\|v\|_{L^2}
\ge
\sqrt{\gamma}\,\|v\|_{L^2}
\qquad
\text{for all } v\in L^2([0,T];\mathbb R^D).
\]
Applying this with \(v=\nabla V(r[s])\), squaring, and using the PL
inequality for \(V\), we obtain
\[
\frac12 \|\nabla \mathcal L_V[s]\|_{L^2}^2
\ge
\frac{\gamma}{2}\|\nabla V(r[s])\|_{L^2}^2
\ge
\mu_V\gamma \bigl(V(r[s])-V^\star\bigr)
=
\mu_V\gamma \bigl(\mathcal L_V[s]-V^\star\bigr).
\]
Finally, the PL inequality for \(V\) implies that stationary points of \(V\)
are global minimizers, and by assumption \(\nabla V(u)=0\) if and only if
\(u=0\). Hence
\(\mathcal L_V[s]=V^\star
\Leftrightarrow \nabla V(r[s])=0
\Leftrightarrow r[s]=0\),
which completes the proof.
\end{proof}
\subsection{Exponential Weighting of the Merit Functional}
\label{app:discounted_residuals}
\label{app:discount_coordinates}

In an unstable system, small perturbations are amplified exponentially in
time, and \cref{thm:unstable_pl} shows that the PL constant of
\eqref{eq:L2_merit_functional} vanishes as $T$ grows. Often the early part
of a trajectory matters more than the late part, as in a weather forecast,
where the first few days matter more than a day one month ahead. We can
then give less weight to late-time residuals,
\begin{equation}
\label{eq:weighted_merit}
\mathcal L_\alpha[s]
=\frac12\int_0^T e^{-2\alpha t}
  \|\dot s(t)-f(s(t),t)\|_2^2\,dt
=\frac12\|r[s]\|_{L^2_\alpha}^2,
\qquad \alpha\ge0,
\end{equation}
where
$\|u\|_{L^2_\alpha}^2\coloneq\int_0^T e^{-2\alpha t}\|u(t)\|_2^2\,dt$.
We measure perturbations of $s$ in the same norm and write $\nabla_\alpha$
for the gradient with respect to the $L^2_\alpha$ inner product. A
\emph{weighted PL inequality} is \eqref{eq:pl_functional} with
$\|\nabla_\alpha\mathcal L_\alpha[s]\|_{L^2_\alpha}$ as the gradient norm,
and $\mu_{\alpha,\star}$ denotes its optimal constant.

\paragraph{Weighting as a change of coordinates.}
Let $(Eu)(t)\coloneq e^{-\alpha t}u(t)$ and map a candidate trajectory
$s$ to $\tilde s\coloneq Es$. The transformed trajectory is a candidate
for the IVP
\begin{equation}
\label{eq:discounted_dynamics}
\dot x=\tilde f(x,t),
\qquad
\tilde f(x,t)\coloneq-\alpha x+e^{-\alpha t}f(e^{\alpha t}x,t),
\qquad
x(0)=x_0.
\end{equation}
We write $\tilde r$, $\tilde{\mathcal L}$ and $\tilde\Phi$ for the
residual, the merit functional \eqref{eq:L2_merit_functional} and the
state-transition matrix of this transformed IVP.

\begin{lemma}[Weighting is a change of coordinates]
\label{lem:weighting_coordinates}
For every candidate trajectory $s$ and $\tilde s=Es$,
\begin{equation}
\label{eq:weighting_equivalence}
\tilde r[\tilde s]=E\,r[s],
\qquad
\tilde{\mathcal L}[\tilde s]=\mathcal L_\alpha[s],
\qquad
\|\nabla\tilde{\mathcal L}[\tilde s]\|_{L^2}
=\|\nabla_\alpha\mathcal L_\alpha[s]\|_{L^2_\alpha},
\end{equation}
and $\tilde\Phi_{\tilde s}(t,\tau)=e^{-\alpha(t-\tau)}\Phi_s(t,\tau)$ for
all $0\le\tau\le t\le T$.
\end{lemma}
\begin{proof}
Since $\dot{\tilde s}=-\alpha\tilde s+e^{-\alpha t}\dot s$ and
$e^{\alpha t}\tilde s=s$,
\[
\dot{\tilde s}(t)-\tilde f(\tilde s(t),t)
=e^{-\alpha t}\bigl(\dot s(t)-f(s(t),t)\bigr),
\]
which is the first identity. The second follows because
$\|Eu\|_{L^2}=\|u\|_{L^2_\alpha}$. For the third, $E$ maps the
perturbations of $s$ one-to-one onto the perturbations of $\tilde s$ and
preserves their size, $\|E\eta\|_{L^2}=\|\eta\|_{L^2_\alpha}$, while
$\mathcal L_\alpha[s+\eta]=\tilde{\mathcal L}[\tilde s+E\eta]$. The two
functionals therefore have the same directional derivatives per unit
perturbation, and the same gradient norm. Finally,
$\partial_x\tilde f(\tilde s(t),t)=J(s(t),t)-\alpha I$, and
$e^{-\alpha(t-\tau)}\Phi_s(t,\tau)$ solves
\eqref{eq:state_transition_matrix} with this Jacobian.
\end{proof}

\begin{thm}[PL bound for the weighted merit functional]
\label{thm:discounted_ct_pl}
Suppose the upper bound \eqref{eq:transition_upper_envelope} holds for
some $a\ge1$ and $\lambda\in\mathbb R$. Then, for every $\alpha\ge0$, the
weighted merit functional \eqref{eq:weighted_merit} satisfies a weighted
PL inequality, and its optimal constant obeys
\begin{equation}
\label{eq:weighted_pl_lower}
\sqrt{\mu_{\alpha,\star}}
\;\ge\;
\frac1a\,\frac{\lambda-\alpha}{e^{(\lambda-\alpha)T}-1},
\end{equation}
with value $1/(aT)$ when $\alpha=\lambda$. For $\alpha>\lambda$, the
right-hand side is at least $(\alpha-\lambda)/a$ for every $T$.
\end{thm}
\begin{proof}
Every candidate trajectory of the transformed IVP
\eqref{eq:discounted_dynamics} is $Es$ for a candidate $s$ of the original
one. By \cref{lem:weighting_coordinates}, the transformed IVP therefore
satisfies \eqref{eq:transition_upper_envelope} with $\lambda-\alpha$ in
place of $\lambda$, and \eqref{eq:ct_pl_lower} gives the stated bound for
the optimal PL constant of $\tilde{\mathcal L}$. By
\eqref{eq:weighting_equivalence}, a PL inequality for
$\tilde{\mathcal L}$ at $\tilde s$ is the weighted PL inequality for
$\mathcal L_\alpha$ at $s$ with the same constant.
\end{proof}

For an unstable system, where $\lambda>0$, any $\alpha>\lambda$ places the
transformed IVP in \CaseOne{} with contraction rate $\alpha-\lambda$, and the
weighted PL constant stays bounded away from zero as $T$ grows, unlike
the unweighted one in \cref{thm:unstable_pl}.

The PL estimate of \cref{thm:discounted_ct_pl} gives a decay rate for
gradient flow in the weighted norm. Exact Newton updates are unchanged by
the weighting. We make this distinction explicit below.

\paragraph{Decay along gradient flow.}
Let $\vartheta\mapsto s^{(\vartheta)}$ be the gradient flow
$\partial_\vartheta s^{(\vartheta)}
=-\nabla_\alpha\mathcal L_\alpha[s^{(\vartheta)}]$ started from an initial
guess $s^{(0)}$, and let $\mu_\alpha>0$ be a weighted PL constant. Then
$\frac{d}{d\vartheta}\mathcal L_\alpha
=-\|\nabla_\alpha\mathcal L_\alpha\|_{L^2_\alpha}^2
\le-2\mu_\alpha\mathcal L_\alpha$, and since
$e^{-2\alpha T}\mathcal L\le\mathcal L_\alpha\le\mathcal L$,
\[
\mathcal L[s^{(\vartheta)}]
\;\le\;
e^{2\alpha T}\mathcal L_\alpha[s^{(\vartheta)}]
\;\le\;
e^{2\alpha T-2\mu_\alpha\vartheta}\,\mathcal L[s^{(0)}].
\]
For $\alpha>\lambda$ we may take $\mu_\alpha=(\alpha-\lambda)^2/a^2$ for
every $T$, so the flow reaches $\mathcal L\le\varepsilon$ by the flow time
$\bigl(2\alpha T+\log(\mathcal L[s^{(0)}]/\varepsilon)\bigr)/(2\mu_\alpha)$,
which is linear in $T$. Without weighting, \eqref{eq:unstable_pl_upper}
bounds $\mu_\star$ by a multiple of $e^{-2\lambda T}$ for an exponentially
unstable system, so the rate guaranteed by the PL inequality decays
exponentially in $T$. These are statements about the continuous flow; the
number of steps of a numerical optimizer also depends on its step size.

The weighted norm on trajectories is needed as well as the weighted loss.
If $\mathcal L_\alpha$ is minimized in the unweighted $L^2$ metric, the
linearized problem
$\min_\eta\frac12\|W^{1/2}(r[s]+\mathcal J_s\eta)\|_{L^2}^2$, with
$W\coloneq e^{-2\alpha t}\le1$ and $\mathcal J_s$ the linearized residual
map of \cref{app:general_pl_bound}, has PL constant
$\sigma_{\min}(W^{1/2}\mathcal J_s)^2\le\sigma_{\min}(\mathcal J_s)^2$,
which is no larger than without weighting.

\paragraph{Exact Newton updates.}
A Gauss--Newton step for $\mathcal L_\alpha$ minimizes the local model
$\frac12\|r[s]+\mathcal J_s\eta\|_{L^2_\alpha}^2$ over perturbations
$\eta$ with $\eta(0)=0$. By variation of constants, $\mathcal J_s$ is a
bijection from $\{\eta\in H^1:\eta(0)=0\}$ onto $L^2$, so
$\eta_{\rm N}\coloneq-\mathcal J_s^{-1}r[s]$ makes the model vanish. It is
therefore the minimizer for every $\alpha\ge0$, and for any other positive
weight. The transformed IVP has the linearized residual map
$\tilde{\mathcal J}_{\tilde s}=E\mathcal J_sE^{-1}$ and the Newton step
$-\tilde{\mathcal J}_{\tilde s}^{-1}\tilde r[\tilde s]
=-E\mathcal J_s^{-1}r[s]=E\eta_{\rm N}$,
so the two iterations coincide in exact arithmetic.
The discrete DEER and quasi-DEER updates of \cref{app:deer_exp} behave in
the same way with $\mathbf E=\operatorname{diag}(e^{-\alpha t_n}I_D)$. The
residual becomes $\mathbf E\mathbf r$, the step
$\mathbf E\Delta\mathbf s$, and the Jacobian $\mathbf EJ\mathbf E^{-1}$,
in which each $\partial_xg_n$ is multiplied by $e^{-\alpha h}$, an
operation that commutes with taking its diagonal. From corresponding
initial guesses, these methods therefore produce the same trajectories in
the original coordinates, in exact arithmetic. Working in the transformed
coordinates can still reduce intermediate magnitudes and the risk of
overflow in an implementation, and a weighted stopping criterion places
less emphasis on late-time errors.

\paragraph{Convergence radius of Newton's method.}
We now ask how close to the solution $s^\ast$ a candidate trajectory must
be for Newton's method to converge. Suppose
\eqref{eq:transition_upper_envelope} holds and $x\mapsto J(x,t)$ is
$L_J$-Lipschitz for every $t$. Then the error $\xi\coloneq s-s^\ast$ of a
candidate trajectory and the error $\xi^+$ after one Newton update satisfy
\begin{equation}
\label{eq:newton_radius}
\|\xi^+\|_{L^\infty}\le\frac{L_JG_T}{2}\,\|\xi\|_{L^\infty}^2,
\end{equation}
with the constant $G_T$ of \cref{app:general_pl_bound}. Newton's method
therefore converges quadratically from any initial guess with
$\|s^{(0)}-s^\ast\|_{L^\infty}<\rho\coloneq2/(L_JG_T)$. Because $1/G_T$ is
the lower bound on $\sqrt{\mu_\star}$ in \eqref{eq:ct_pl_lower}, the
radius $\rho$ is $2/L_J$ times that bound, so the same constant controls
both the PL constant and the region in which Newton's method is guaranteed
to converge. In \CaseOne, $G_T\le a/c$ and $\rho\ge2c/(aL_J)$ for every
$T$, whereas for $\lambda>0$ the radius decays like $e^{-\lambda T}$. For
a linear IVP, $L_J=0$ and one step suffices however small $\mu_\star$ is.

To derive \eqref{eq:newton_radius}, write the Newton update as
$s^+=s+\eta_{\rm N}$ with $\eta_{\rm N}=-\mathcal J_s^{-1}r[s]$ as above.
Since $r[s^\ast]=0$, a Taylor expansion of $f$ around $s$ gives
$r[s]=\mathcal J_s\xi-R$, where the remainder
$R\coloneq f(s,t)-f(s^\ast,t)-J(s,t)\,\xi$ satisfies
$\|R(t)\|\le\frac{L_J}{2}\|\xi(t)\|^2$ at every $t$. The part of the
error that is linear in $\xi$ cancels in the update, which leaves
$\xi^+=\xi-\mathcal J_s^{-1}(\mathcal J_s\xi-R)=\mathcal J_s^{-1}R$. By
the solution formula of \cref{app:general_pl_bound},
\[
\xi^+(t)=\int_0^t\Phi_s(t,\tau)\,R(\tau)\,d\tau ,
\]
so the new error is the remainder propagated by the linearized dynamics.
Because the bound on $R$ is pointwise in time, we estimate this integral
in the supremum norm. By \eqref{eq:transition_upper_envelope},
$\|\xi^+(t)\|\le\|R\|_{L^\infty}\,a\int_0^te^{\lambda(t-\tau)}\,d\tau
\le G_T\|R\|_{L^\infty}$, which gives \eqref{eq:newton_radius}.

The same computation applies to the transformed IVP. There the constant
$G_T$ improves to $a(1-e^{-(\alpha-\lambda)T})/(\alpha-\lambda)$, the
reciprocal of the bound \eqref{eq:weighted_pl_lower}, but the Lipschitz
constant of the Jacobian grows:
\[
\partial_x^2\tilde f(x,t)
=e^{\alpha t}\,\partial_x^2f\bigl(e^{\alpha t}x,t\bigr),
\qquad
\tilde L_J=e^{\alpha T}L_J .
\]
Thus the smaller $G_T$ comes with a potentially larger remainder. A
larger weighted PL constant alone does not give a larger Newton
convergence region or fewer DEER iterations. This is consistent with the
previous paragraph, in which the Newton iterates were the same in both
coordinates.
\section{Picard and Jacobi Updates}
\label{app:proof_nonlinear_jacobi}

We derive the Picard and exact-flow Jacobi updates in
\cref{subsec:linearized_updates} and prove convergence of the latter under
\CaseOne. \Cref{tab:updates} lists the updates of that section. Throughout, $f$ is continuously differentiable, and the exact
flows are assumed to exist on the intervals and for the initial states
under consideration. We write $\phi(t,\tau;y)$ for the exact ODE solution
at time $t$ starting from $y$ at time $\tau$.

At optimization step $i$, let $s^{(i)}(t)$ be a differentiable
interpolation of the current nodal guesses, with $s^{(i)}(0)=x_0$, and
write $r^{(i)}=\dot s^{(i)}-f(s^{(i)},t)$.

\begin{table}[ht]
\centering
\caption{Choices of $A$ in the update $\delta\dot s = A\,\delta s - r$ of \cref{subsec:linearized_updates}
(all with $B = I$), at optimization step $i$. With a constant $\alpha$, the discrete analogue of the damped
update is scale-ELK; LASER sets $\alpha$ at every step by \eqref{eq:laser_ct}.}
\label{tab:updates}
\small
\begin{tabular}{llll}
\toprule
Method            & $A$                                               & Linear in $\delta s$? & Parallelized by       \\
\midrule
Newton / DEER     & $J(s^{(i)},t)$                                    & yes                   & scan                  \\
Damped / LASER    & $J(s^{(i)},t) - \alpha I$                         & yes                   & scan                  \\
Picard            & $0$                                               & yes                   & prefix sum            \\
Exact-flow Jacobi & $\int_0^1 J(s^{(i)}+\theta\,\delta s,t)\,d\theta$ & no                    & independent intervals \\
\bottomrule
\end{tabular}
\end{table}

\subsection{Derivation of Picard Iteration}
\label{app:picard_iteration}

Picking $A(s,\delta s,t)=0$ and $B(s,\delta s,t)=I$ gives the correction
\[
\delta\dot s^{(i)}=-r^{(i)},
\qquad \delta s^{(i)}(0)=0.
\]
Integrating and using $s^{(i)}(0)=x_0$ yields
\[
\begin{aligned}
s^{(i+1)}(t)
&=s^{(i)}(t)+\delta s^{(i)}(t)
 =s^{(i)}(t)-\int_0^t r^{(i)}(\tau)\,d\tau\\
&=s^{(i)}(t)-\int_0^t
 \left[\dot s^{(i)}(\tau)-f\!\left(s^{(i)}(\tau),\tau\right)\right]\,d\tau\\
&=x_0+\int_0^t f\!\left(s^{(i)}(\tau),\tau\right)\,d\tau,
\end{aligned}
\]
which is standard Picard iteration \citep[cf.][]{teschl2012ordinary, Shih2023}.

\subsection{Derivation of the Exact-Flow Jacobi Correction}
\label{app:exact_flow_correction}

Choose
\begin{equation}\label{eq:exact_flow_jacobi_matrices}
A(s,\delta s,t)=\int_0^1 J(s+\theta\delta s,t)\,d\theta,
\qquad B(s,\delta s,t)=I.
\end{equation}
By the fundamental theorem of calculus, these matrices satisfy
\[
A(s,\delta s,t)\,\delta s=f(s+\delta s,t)-f(s,t).
\]
On each interval $[t_{n-1},t_n]$, independently solve
\begin{equation}\label{eq:exact_flow_interval_correction}
\delta\dot s_n^{(i)}
=A\!\left(s^{(i)},\delta s_n^{(i)},t\right)\delta s_n^{(i)}-r^{(i)},
\qquad \delta s_n^{(i)}(t_{n-1})=0.
\end{equation}
The corrected local trajectory then obeys
\[
\begin{aligned}
\frac{d}{dt}\left(s^{(i)}+\delta s_n^{(i)}\right)
&=\dot s^{(i)}+f\!\left(s^{(i)}+\delta s_n^{(i)},t\right)
  -f(s^{(i)},t)-r^{(i)}\\
&=f\!\left(s^{(i)}+\delta s_n^{(i)},t\right).
\end{aligned}
\]
Its value at $t_{n-1}$ is $s^{(i)}(t_{n-1})$. Uniqueness of the local
IVP therefore gives
\begin{equation}\label{eq:exact_flow_jacobi_update}
s^{(i+1)}(t_n)
=s^{(i)}(t_n)+\delta s_n^{(i)}(t_n)
=\phi\!\left(t_n,t_{n-1};s^{(i)}(t_{n-1})\right).
\end{equation}
We recognize this as a nonlinear Jacobi iteration \citep[cf.][]{ortega1970iterative, song2021, gonzalez2026a}, where the solution $\phi$ of the differential equation on the interval $[t_{n-1}, t_n]$ serves as the update.
The endpoint update is independent of the chosen interpolation.
Adjacent corrected segments need not agree at their interfaces, since
each interval starts from the old nodal value. The new endpoints define
the next nodal iterate and can be interpolated before the next sweep.
Because $A$ depends on the unknown correction, each interval problem is
nonlinear and equivalent to solving the original ODE on that interval.

\subsection{Jacobi Convergence under Incremental Stability}
\label{subsec:jacobi_convergence}

Choose equally spaced times $t_n=nh$, with $Nh=T$. To cover both exact
flows and numerical integrators, let $g_n$ denote a generic discrete
step map. The corresponding discrete trajectory satisfies
\begin{equation}\label{eq:nonlinear_IVP_numerical_integrator}
x_n=\nimap{n}{x_{n-1}},
\qquad x_0\in\mathbb{R}^D,
\qquad n=1,\dots,N.
\end{equation}
For exact-flow Jacobi,
\[
g_n(y)=\phi(t_n,t_{n-1};y),
\]
and $x_n=\phi(t_n,0;x_0)$. In this case, $h$ is simply the length of a
time interval; no numerical approximation has been introduced.

For a trajectory guess with $s_0=x_0$, write
$R_n=s_n-g_n(s_{n-1})$. Linearizing the flow relation above gives the
Newton correction
\[
\Delta s_n=Dg_n(s_{n-1})\Delta s_{n-1}-R_n,
\qquad \Delta s_0=0.
\]
This has the same two ingredients as the continuous-time correction:
propagate a correction from the preceding time point, and subtract the
local residual. Newton-type methods such as DEER retain the propagated
correction \citep{lim2024parallelizing,gonzalez2024towards}.
Jacobi drops it, giving
\[
\Delta s_n=-R_n
\qquad\Longrightarrow\qquad
s_n^+=s_n-R_n=g_n(s_{n-1}).
\]
Thus each new state is obtained by evolving the preceding state from the
\emph{previous iterate} through one time interval:
\begin{equation}\label{eq:nonlinear_jacobi_repeat}
s_n^{(i+1)}=g_n\!\left(s_{n-1}^{(i)}\right),
\qquad s_0^{(i)}=x_0.
\end{equation}
All intervals can be processed in parallel, and the update requires no
Jacobians \citep{ortega1970iterative,song2021,chartier1993parallele}.
For later use, write $\mathbf{s}=(s_1,\dots,s_N)$,
$G_n(\mathbf{s})=g_n(s_{n-1})$, and
$\resvec{\mathbf{s}}=\mathbf{s}-\shiftop{\mathbf{s}}$.
Then Jacobi is simply $\mathbf{s}^{(i+1)}=\shiftop{\mathbf{s}^{(i)}}$,
and its fixed points are exactly the trajectories satisfying
\eqref{eq:nonlinear_IVP_numerical_integrator}.

Stability gives a simple explanation for fast convergence. Each sweep
propagates the initial guess through one more interval. After $i$ sweeps,
an error has therefore evolved through $i$ intervals, so stability of
the flow reduces that error. We express this using the following bound.

\begin{assumption}[Incremental exponential stability with overshoot]\label{ass:ies}
Let $\Psi_{\ell,n}\coloneq g_{\ell+n}\circ\cdots\circ g_{\ell+1}$
denote the $n$-step flow map of
\eqref{eq:nonlinear_IVP_numerical_integrator}. There exist $\kappa\ge1$
and $\rho\in[0,1)$, independent of $N$, such that for all
$0\le\ell\le N-1$, $1\le n\le N-\ell$, and all
$x,y\in\mathbb{R}^D$,
\[
\|\Psi_{\ell,n}(x)-\Psi_{\ell,n}(y)\|
\le \kappa\rho^n\|x-y\|.
\]
\end{assumption}

\paragraph{\CaseOneName{} implies the discrete stability bound.}
For the exact flow $\phi(t,\tau;y)$, the derivative with respect to $y$
is the state-transition matrix along that solution. Hence \CaseOne{} gives
\[
\|D_y\phi(t,\tau;y)\|\le a e^{-c(t-\tau)}.
\]
Integrating this derivative along the segment joining two initial
states $u$ and $v$ yields
\begin{equation}\label{eq:jacobi_exact_flow_stability}
\begin{aligned}
\|\phi(t,\tau;u)-\phi(t,\tau;v)\|
&=\left\|\int_0^1 D_y\phi(t,\tau;v+\theta(u-v))(u-v)\,d\theta\right\|\\
&\le a e^{-c(t-\tau)}\|u-v\|.
\end{aligned}
\end{equation}
The flow-composition property gives
$\Psi_{\ell,n}(y)=\phi(t_{\ell+n},t_\ell;y)$, so
\cref{ass:ies} holds with $\kappa=a$ and $\rho=e^{-ch}$.
The overshoot $a$ appears only once because the estimate applies to the
complete flow over time $nh$. This argument needs the variational bound
only along actual solution segments, which is weaker than \CaseOne's
requirement along every candidate trajectory.

\begin{thm}[Global convergence of nonlinear Jacobi]
\label{thm:nonlinear_jacobi}
Suppose \cref{ass:ies} holds. Let
\(\mathbf{s}^\ast=(x_1,\dots,x_N)\in\mathbb{R}^{ND}\) be the exact
trajectory of \eqref{eq:nonlinear_IVP_numerical_integrator}, and let
\(\{\mathbf{s}^{(i)}\}\) be generated by
\eqref{eq:nonlinear_jacobi_repeat}. Then, for every \(i\ge0\),
\begin{equation}\label{eq:jacobi_error}
\|\mathbf{s}^{(i)}-\mathbf{s}^\ast\|_\infty
\le \kappa\rho^i\|\mathbf{s}^{(0)}-\mathbf{s}^\ast\|_\infty.
\end{equation}
In particular, \(\mathbf{s}^{(i)}\to\mathbf{s}^\ast\) geometrically
in the block maximum norm
$\|\mathbf{s}\|_\infty=\max_{1\le n\le N}\|s_n\|$.
\end{thm}

\begin{proof}
Each Jacobi sweep moves information forward by one interval. The first
sweep sets $s_1^{(1)}=g_1(x_0)=x_1$; the next makes $s_2^{(2)}=x_2$,
and so on. Thus the first $i$ states are exact after $i$ sweeps.
At a later time point, repeatedly substituting the Jacobi update gives
\begin{equation}\label{eq:jacobi-iterate-formula}
s_m^{(i)}=
\begin{cases}
x_m, & m\le i,\\[3pt]
\Psi_{m-i,i}\!\left(s_{m-i}^{(0)}\right), & m>i,
\end{cases}
\end{equation}
where $\Psi_{\ell,i}=g_{\ell+i}\circ\cdots\circ g_{\ell+1}$ and
$\Psi_{\ell,0}=\mathrm{Id}$. In words, the state at time $m$ is the
initial guess from $i$ intervals earlier, propagated through those
$i$ intervals.

The exact trajectory passes through the same maps:
$x_m=\Psi_{m-i,i}(x_{m-i})$. Therefore, for $m>i\ge1$,
\[
\begin{aligned}
\|s_m^{(i)}-x_m\|
&=\left\|\Psi_{m-i,i}(s_{m-i}^{(0)})
          -\Psi_{m-i,i}(x_{m-i})\right\|\\
&\le \kappa\rho^i\|s_{m-i}^{(0)}-x_{m-i}\|\\
&\le \kappa\rho^i\|\mathbf{s}^{(0)}-\mathbf{s}^\ast\|_\infty.
\end{aligned}
\]
For $m\le i$ the error is zero, so taking the maximum over $m$ proves
\eqref{eq:jacobi_error}. The case $i=0$ follows from $\kappa\ge1$.
For exact flow maps, the composition above is simply the ODE flow over
time $ih$, and the factor $\kappa\rho^i$ becomes $ae^{-cih}$.
\end{proof}

\begin{remark}
For $0<\rho<1$, \eqref{eq:jacobi_error} shows that it suffices to take
\begin{equation}\label{eq:steps_needed_for_jacobi}
i\ge
\frac{\log\!\bigl(\kappa\,\|\mathbf{s}^{(0)}-\mathbf{s}^\ast\|_\infty/\epsilon\bigr)}
{\log(1/\rho)}
\end{equation}
iterations to reach error at most $\epsilon>0$, unless the initial guess
already meets this tolerance. If $\rho=0$, one sweep is sufficient.
For exact flow maps the decay factor is $e^{-cih}$: at fixed $h$,
initial-error bound, and tolerance, the iteration bound is independent
of the horizon $T=Nh$. Refining the grid at fixed $T$ decreases $h$
and weakens the per-sweep factor $e^{-ch}$. More generally, the horizon
independence holds whenever
$\kappa$, $\rho$, the initial-error bound, and the tolerance remain fixed.
The first $i$ states are also exact after $i$ sweeps, so Jacobi terminates
after at most $N$ sweeps even without stability; stability replaces this
worst case with the bound above.
\end{remark}

\begin{remark}
It is possible to find a metric in which the Jacobi steps are contractive at every time point; see \cref{app:contraction_on_average}.
\end{remark}

\paragraph{Numerical flow maps.}
In practice, the step map $g_n$ is supplied by a numerical integrator
approximating $\phi(t_n,t_{n-1};\cdot)$. The same theorem applies
whenever these maps satisfy \cref{ass:ies},
with $\mathbf{s}^\ast$ now denoting the numerical trajectory.
For a uniformly contracting ODE with rate $c$, backward Euler inherits
the bound with $\kappa=1$ and $\rho(h)=1/(1+ch)$. Forward Euler also
inherits contraction for sufficiently small $h$ under a uniform
Lipschitz bound, with $\rho(h)=1-ch+O(h^2)$
\citep{Alexander2024JMLR}. A sufficient condition that allows individual
steps to be expansive is given in \cref{app:contraction_on_average}.
In \cref{subsec:gpu_scaling}, we observe that at fixed tolerance the
Jacobi iteration count stays essentially constant as $N$ ranges from
$10^3$ to $10^7$.
\section{The LASER Update}
\label{app:laser_derivation}
The stability bounds of \cref{sec:methods} concern perturbation growth along
candidate trajectories, so a stable solution alone does not guarantee a
well-conditioned problem at the initial guess. For a discretized system
$x_n = g_n(x_{n-1})$, $n = 1,\dots,N$, with $T = N\Delta t$, let $X$ be the
current iterate with $X_0 = x_0$ fixed, $J_n = Dg_n(X_{n-1})$ its step
Jacobians and $r_n = X_n - g_n(X_{n-1})$ its residual. The DEER correction
(\cref{app:deer_exp}) solves $\Delta X_n = J_n\,\Delta X_{n-1} - r_n$ with
$\Delta X_0 = 0$, so it propagates through products of these Jacobians. We
measure their growth by the finite-time Lyapunov exponent of the iterate,
\begin{equation}\label{eq:finite_time_exponent}
\lambda_h(X)
=\frac{1}{N\Delta t}\log\bigl\lVert J_N\cdots J_1\bigr\rVert.
\end{equation}

The exponent is computed in $O(\log N)$ depth by a parallel reduction of the Jacobian product, in which every partial product is renormalized and the logarithm of its scale is accumulated, so that it does not overflow \citep[cf.][]{heinsen2025generalized}.

The damped update of \cref{subsec:linearized_updates},
$\delta\dot s = ( - \alpha I + J)\,\delta s - r$, multiplies the transition
matrix of the undamped update by $e^{-\alpha\Delta t}$ over one time step.
LASER applies the same factor to the step Jacobians, with a rate $\gamma$
set by the exponent:
\begin{equation}\label{eq:laser_rule}
\Delta X_n = e^{-\gamma\Delta t} J_n\,\Delta X_{n-1} - r_n,
\qquad
\gamma=\max\{0,\lambda_h(X)+\epsilon\},
\qquad
\epsilon=1/T.
\end{equation}
The recurrence is solved by the same parallel scan, and
$X \leftarrow X + \Delta X$. Setting $\gamma = 0$ gives DEER, and
$\gamma \to \infty$ gives the Jacobi update $X_n \leftarrow g_n(X_{n-1})$.
For every $\gamma$, $\Delta X = 0$ if and only if $r = 0$, so the trajectory
of the original system is still the only fixed point. With the $\gamma$ of
\eqref{eq:laser_rule}, the damped product $e^{-\gamma T} J_N\cdots J_1$ has
norm at most $e^{-1}$.

\paragraph{Safeguards.}
This bounds only the end-to-end product of the linearization, so every step
is checked before it is accepted. The first trial of an iteration uses the
larger of the $\gamma$ of \eqref{eq:laser_rule} and a quarter of the rate
accepted at the previous iteration. The trial step is accepted if its
residual $\max_n \lVert r_n \rVert_\infty$ is finite, at most twice the
current one, and at most $100$ times the smallest so far. Otherwise
$\gamma \leftarrow \max\{4\gamma, \epsilon\}$ and the step is recomputed;
after $8$ rejections a Jacobi step is taken. The experiments of
\cref{sec:experiments} use these settings.

\section{Jacobi-Specific Bounds for the Discretization--Parallelization Tradeoff}
\label{app:jacobi-bounds}

\begin{figure}[t]
  \centering
  \includegraphics[width=0.52\textwidth]{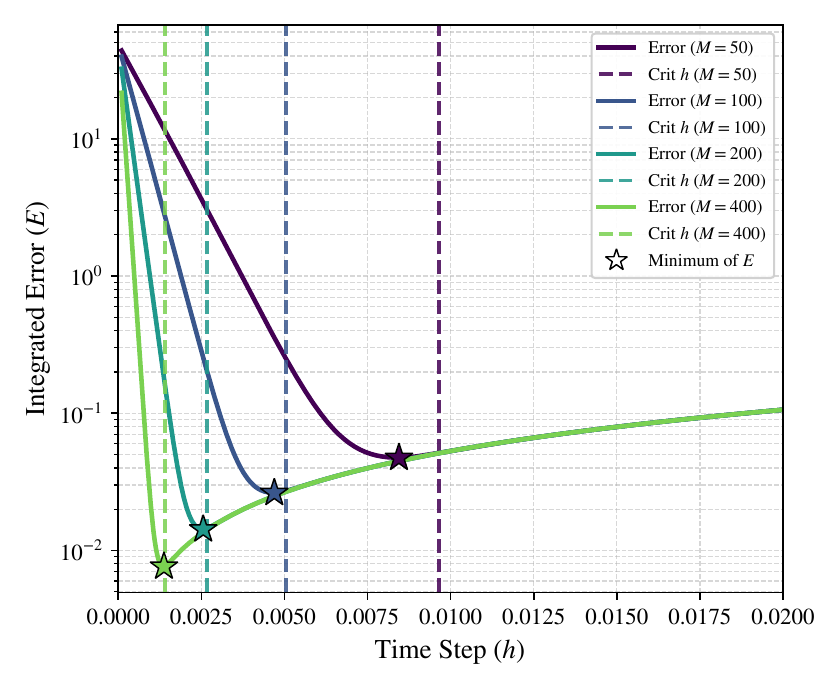}
  \caption{Total error for the system $\dot x = -20x(t) + 20\sin(2t)$, $x(0) = 10$, $T = 5$, as
    the step size varies for different values of the parallel iteration budget $M$. Dashed verticals
    mark the step-size estimate~\eqref{eq:step-size-midpoint}. Each curve has an
    interior minimum. For large $h$ the discretization error dominates, for small $h$ the $M$ Jacobi
    sweeps have not converged, and the predicted step size follows the empirical minimizer as $M$
    varies.
    The predicted step sizes lie $2.6$--$14.2\%$ above the empirical minimizers, with the
    gap shrinking as $M$ grows. $\bigstar$: the minimum of each curve. The error at the
    estimated step size exceeds this minimum by at most $9\%$.}
  \label{fig:step-size}
\end{figure}

In this appendix, we specialize the error decomposition in \cref{rem:step_size_selection} to the case where
the discrete problem is solved by a finite number of Jacobi iterations. The main text only uses the
abstract decomposition
\[
  E(M,h;T,x_0) \le E_M^{\mathrm{P}}(h;T,x_0) + E^{\mathrm{S}}(h;T,x_0),
\]
where $E^{\mathrm{S}}$ is the discretization error of the numerical method and $E_M^{\mathrm{P}}$ is the additional error
incurred by solving the discrete problem only approximately. Here we give one concrete bound on
$E_M^{\mathrm{P}}$, and use it to obtain the step-size selection rule used in \cref{fig:step-size}.

Fix $T>0$, an integer $K\ge1$, and $M\in\mathbb N_0$. Consider step maps
$g_k:\mathbb R^D\to\mathbb R^D$ with constant step size $h = T/K$,
\begin{equation}\label{eq:step-map}
  s_{k} = g_k(s_{k-1}), \qquad k = 1,\dots,K,
\end{equation}
with initial condition $s_0 = x_0$. The method may be explicit or implicit: for an implicit method,
$g_k$ denotes the solved one-step map, for instance
$g_k = \bigl(\mathrm{Id} - h f(\cdot, t_{k})\bigr)^{-1}$ for backward Euler. This is the step map
of~\eqref{eq:nonlinear_IVP_numerical_integrator}, so the Jacobi iteration~\eqref{eq:nonlinear_jacobi_repeat} applies unchanged. Let
$\mathbf{s}^{\star} = (s^{\star}_1,\dots,s^{\star}_K)$ denote the exact solution of the resulting discrete problem, and let
$\mathbf{p}^{(M)} = (p^{(M)}_1,\dots,p^{(M)}_K)$ denote the approximate trajectory obtained after $M$
Jacobi iterations. The first states are fixed, $s^{\star}_0 = p^{(M)}_0 = x_0$, and $\hat s$,
$\hat p_M$ are the interpolants of \cref{rem:step_size_selection}. Trajectories are measured in the block maximum
norm $\norm{\mathbf{p}}_\infty = \max_{1 \le k \le K}\norm{p_k}$ of \cref{thm:nonlinear_jacobi}.

\begin{lemma}[Upper bound on parallelization error after $M$ Jacobi steps]\label{lemma:parallel-error}
Let the Jacobi iterates be written as
\[
  \mathbf{p}^{(m+1)} = \mathbf G(\mathbf{p}^{(m)}),
  \qquad \mathbf G(\mathbf{p})_k = g_k(p_{k-1}),\quad k = 1,\dots,K,\qquad p^{(m)}_0 = x_0 \text{ for all } m,
\]
and suppose that the iterates converge geometrically:
\begin{equation}\label{eq:jacobi-geometric}
  \norm{\mathbf{p}^{(m)} - \mathbf{s}^{\star}}_\infty \le \rho(h)^m \norm{\mathbf{p}^{(0)} - \mathbf{s}^{\star}}_\infty,
  \qquad 0 \le \rho(h) < 1.
\end{equation}
This holds, for example, if every step map $g_k$ is $\rho(h)$-Lipschitz, since then $\mathbf G$ is a
$\rho(h)$-contraction in $\norm{\cdot}_\infty$ with fixed point $\mathbf{s}^{\star}$. This is \cref{thm:nonlinear_jacobi}
with $\kappa = 1$.
Then the parallelization error satisfies
\begin{equation}\label{eq:parallel-error-bound}
  E_M^{\mathrm{P}}(h;T,x_0) \le \max\{T - Mh, 0\}\, \rho(h)^M \norm{\mathbf{p}^{(0)} - \mathbf{s}^{\star}}_\infty.
\end{equation}
\end{lemma}

The factor $\rho(h)^M$ comes from the contraction of the Jacobi iteration, while the prefactor
$\max\{T - Mh, 0\}$ is the length of the time interval over which the finite Jacobi iteration has
not yet propagated exact information. Note that this prefactor stays bounded as $h \to 0$, whereas
$\max\{T/h - M, 0\}$ would diverge. If instead the iterates satisfy the bound~\eqref{eq:jacobi_error} of
\cref{thm:nonlinear_jacobi} with overshoot $\kappa \ge 1$ in the same trajectory norm, the
same proof gives~\eqref{eq:parallel-error-bound} with an extra factor $\kappa$. The precise form of $\rho(h)$ depends
on the discretization scheme. For example, for forward and backward Euler applied to a
vector field that satisfies assumption~\ref{ass:contractivity} of \cref{app:sequential-error}, the corresponding contraction factors are
\begin{equation}\label{eq:euler-factors}
  \rho_{\mathrm{FE}}(h) = e^{-ch} + e^{\ell_x h} - 1 - \ell_x h,
  \qquad\qquad
  \rho_{\mathrm{BE}}(h) = \frac{1}{1+ch},
\end{equation}
respectively \citep[Lemma~19(i) and Lemma~22]{Alexander2024JMLR}. The factor $\rho_{\mathrm{BE}}(h)$ is less than $1$ for
every $h > 0$, while $\rho_{\mathrm{FE}}(h) < 1$ only for $h$ small enough. Under the
assumptions of \cref{lemma:sequential-error}, with $d$ defined just before it, for both schemes the discretization error
satisfies
\begin{equation}\label{eq:sequential-error-order}
  E^{\mathrm{S}}(h;T,x_0) \le \frac{Td}{2c}\,h + O(h^2).
\end{equation}
Thus the sequential-error bound tends to zero as $h\to0$, whereas both Euler factors
tend to one. At fixed $M$, the resulting parallel-error bound need not decrease with $h$.
These bounds motivate a tradeoff; they do not prove monotonicity of either actual error. \Cref{tab:euler-jacobi} summarizes both schemes.

\begin{table}[ht]
  \centering
  \caption{Forward and backward Euler as Jacobi step maps. The columns give the step map
    $g_k$ of~\eqref{eq:step-map}, the bound on the sequential error $E^{\mathrm{S}}$ from
    \cref{lemma:sequential-error}, and the contraction factor $\rho(h)$ of the induced Jacobi
    iteration for a vector field that satisfies assumption~\ref{ass:contractivity}. The factors are from
    \citet[Lemma~19(i) and Lemma~22]{Alexander2024JMLR}.}
  \label{tab:euler-jacobi}
  \small
  \begin{tabular}{@{}llll@{}}
    \toprule
    Method & Step map $g_k(s)$ & Sequential error bound & Jacobi factor $\rho(h)$ \\
    \midrule
    Forward Euler  & $s + h f(s, t_{k-1})$
                   & $\frac{Td}{2c}\,h + O(h^2)$
                   & $e^{-ch} + e^{\ell_x h} - 1 - \ell_x h$ \\
    Backward Euler & $\bigl(\mathrm{Id} - h f(\cdot, t_{k})\bigr)^{-1}(s)$
                   & $\frac{Td}{2c}\,h + O(h^2)$
                   & $\dfrac{1}{1+ch}$ \\
    \bottomrule
  \end{tabular}
\end{table}

Combining \eqref{eq:parallel-error-bound} with an upper bound $B^{\mathrm{S}}(h;T,x_0)$ on the discretization error gives the
Jacobi-specific upper-bound minimization problem
\begin{equation}\label{eq:step-size-problem}
  h^{\star} \in \operatorname*{argmin}_{h>0,\ \rho(h)<1}\;
  \max\{T - Mh, 0\}\, \rho(h)^M \|\mathbf{p}^{(0)} - \mathbf{s}^{\star}\|_\infty + B^{\mathrm{S}}(h;T,x_0).
\end{equation}
The minimization is over $h > 0$. In practice, the minimizer is then rounded to the nearest
admissible step size $T/K$, $K \in \mathbb N$. For forward and backward Euler, $B^{\mathrm{S}}$ is the right-hand side of the bound on $E^{\mathrm{S}}$ in
the corresponding statement of \cref{lemma:sequential-error}, \eqref{eq:sequential-error-FE} or~\eqref{eq:sequential-error-BE}.
In practice, $\mathbf{s}^{\star}$ is not known a priori, since it is the discrete trajectory we are trying to
compute. A simple choice is to initialize the trajectory by the constant path
$\mathbf{p}^{(0)} \equiv x_0$. Since neither the actual error nor $\mathbf{s}^{\star}$ is available, we use
two computable choices based on a leading-order surrogate of~\eqref{eq:step-size-problem}. If $\norm{f(x,t)} \le \bar v$ for
all $t \in \inin{0}{T}$ and all $x$ in a set that contains the discrete trajectory $\mathbf{s}^{\star}$, a bound that
assumption~\ref{ass:bounded-velocity} does not provide, then, since $\norm{s^{\star}_{k+1} - s^{\star}_k} \le h\bar v$ for both Euler
schemes, $\norm{\mathbf{p}^{(0)} - \mathbf{s}^{\star}}_\infty \le T\bar v$. Assume $M\ge1$, $\bar v>0$ and $d>0$, and fix
a compact interval $I \subset \outout{0}{\infty}$ on which $\rho$ is continuous and $\rho(h)<1$. We use
\begin{equation}\label{eq:step-size-estimates}
  h^{\star}_{\mathrm{asy}} = \frac{1}{cM}\log\!\Bigl(\frac{2c^2 MT\bar v}{d}\Bigr),
  \qquad
  h^{\star}_{\mathrm{num}} \in \operatorname*{argmin}_{h\in I}\;
  \max\{T - Mh, 0\}\, \rho(h)^M + \frac{d}{2c\bar v}\,h.
\end{equation}
The minimum over $I$ is attained since the objective is continuous. Here $h^{\star}_{\mathrm{asy}}$ is an asymptotic stationary-point estimate for the approximate
objective, derived in \cref{app:critical-step} for small $h$ and large $T$ (precisely, $cT \gg 1$ and
$Mh \ll T$). It is positive when $2c^2MT\bar v > d$, and for forward Euler it must also satisfy
$\rho_{\mathrm{FE}}(h^{\star}_{\mathrm{asy}}) < 1$. Both hold in the example below. The estimate $h^{\star}_{\mathrm{num}}$
minimizes numerically the leading-order approximation of~\eqref{eq:step-size-problem}. In that approximation,
$\norm{\mathbf{p}^{(0)} - \mathbf{s}^{\star}}_\infty$ is replaced by its bound $T\bar v$, the bound $B^{\mathrm{S}}$ by its leading
term $\frac{Td}{2c}h$, and the objective is divided by $T\bar v$. In the experiments, we use
their midpoint as a heuristic step-size estimate,
\begin{equation}\label{eq:step-size-midpoint}
  h_{\mathrm{mid}} := \frac{h^{\star}_{\mathrm{asy}} + h^{\star}_{\mathrm{num}}}{2}.
\end{equation}
In practice, $T/h_{\mathrm{mid}}$ is rounded to the nearest integer $K$. We do not claim that $h^{\star}_{\mathrm{asy}}$ and $h^{\star}_{\mathrm{num}}$ bracket the minimizer of the
actual error. In the numerical search for~\eqref{eq:step-size-example}, both lie at or above
the empirical minimizer, by at most $20\%$. Their relative separation,
$h^{\star}_{\mathrm{num}}/h^{\star}_{\mathrm{asy}}-1$, is at most $10\%$.

\Cref{fig:step-size} uses the scalar contracting system
\begin{equation}\label{eq:step-size-example}
  \dot x = -20x(t) + 20\sin(2t), \qquad x(0) = 10,
\end{equation}
over the horizon $T = 5$. We discretize the system using forward Euler and solve the resulting
discrete problem using $M \in \{50, 100, 200, 400\}$ Jacobi iterations. The interval
$X = \inin{-10}{10}$ is forward invariant for~\eqref{eq:step-size-example} and, for $h \le 1/11$, for its forward Euler
discretization: the vector field points inward at both endpoints, and a forward Euler
step satisfies $|x_{k+1}|\le10|1-20h|+20h\le10$ for $0<h\le1/11$.
The assumptions~\ref{ass:contractivity}--\ref{ass:bounded-velocity} hold with $c = \ell_x = 20$,
$\ell_t = 40$ and $\bar v = 220$, so that $d = \ell_x \bar v + \ell_t = 4{,}440$, and $|f(x,t)| \le \bar v$ for every
$x \in X$. For each fixed $M$, we vary the step size over
a grid of values $h = T/K$, $K \in \mathbb N$, in $\inin{10^{-4}}{0.02}$, refined locally around the
smallest error, compute the approximate trajectory, and evaluate the total error
\[
  E(M,h;T,x_0) = \int_0^T \norm{\hat p_M(t) - \phi(t;x_0)}\,dt.
\]
For~\eqref{eq:step-size-estimates}, $I$ is the interval of stable $h < T/M$.
The resulting curves are shown in \cref{fig:step-size}. The vertical dashed lines correspond to the
step-size estimates~\eqref{eq:step-size-midpoint}. In these computations,
the smallest error occurs at an intermediate step size. For larger $h$ the discretization error
dominates, and for smaller $h$ the Jacobi parallelization error dominates.

\subsection{Proof of \cref{lemma:parallel-error}}
\label{app:proof-parallel-error}

\begin{proof}
Write $e_k := p^{(M)}_k - s^{\star}_k$ for $k = 0,\dots,K$. Since $\mathbf G(\mathbf{p})_k$ depends
only on $p_{k-1}$ and $p^{(m)}_0 = x_0 = s^{\star}_0$, induction on $m$ gives $p^{(m)}_j = s^{\star}_j$ for
$0 \le j \le \min\{m, K\}$: each sweep makes one more state exact, as in the proof of
\cref{thm:nonlinear_jacobi}. Hence $e_j = 0$ for $j \le \min\{M, K\}$, so $\hat p_M - \hat s$ vanishes on
$\inin{0}{\min\{Mh,T\}}$. On each interval $\inin{t_k}{t_{k+1}}$, the difference $\hat p_M(t) - \hat s(t)$ is a
convex combination of $e_k$ and $e_{k+1}$, so
$\norm{\hat p_M(t) - \hat s(t)} \le \max_i \norm{e_i} = \norm{\mathbf{p}^{(M)} - \mathbf{s}^{\star}}_\infty$. Therefore
\begin{align*}
  E_M^{\mathrm{P}}(h;T,x_0) &= \int_{\min\{Mh,T\}}^{T} \norm{\hat p_M(t) - \hat s(t)}\,dt
  \le \max\{T - Mh, 0\}\,\norm{\mathbf{p}^{(M)} - \mathbf{s}^{\star}}_\infty \\
  &\jacobistepleq{\eqref{eq:jacobi-geometric}} \max\{T - Mh, 0\}\, \rho(h)^M \norm{\mathbf{p}^{(0)} - \mathbf{s}^{\star}}_\infty,
\end{align*}
which is the bound~\eqref{eq:parallel-error-bound}. If $M\ge K$, the error is zero
by prefix propagation alone; this exact completion does not require contraction.
\end{proof}

\subsection{Estimates of the Sequential Error}
\label{app:sequential-error}

We bound the sequential error $E^{\mathrm{S}}$ of forward and backward Euler. The step map of either method
is a forward step or a resolvent of the operator $-f(\cdot,t)$, and \citet{Alexander2024JMLR} bound the
Lipschitz constants of both. The errors at the nodes accumulate as in the convergence proof
of \citet[Section~II.3]{HairerNorsettWanner1993}, and a bound on linear interpolation carries them
from the nodes to the interpolant. Throughout this subsection, $f:\mathbb R^D\times\inin{0}{T}\to\mathbb R^D$ and
$x_0\in\mathbb R^D$, with a fixed state norm. We assume that:
\begin{enumerate}[label=(A\arabic*),leftmargin=3em]
  \item\label{ass:contractivity} (\emph{contractivity}) for every $t \in \inin{0}{T}$, the map $f(\cdot,t)$ is globally Lipschitz on $\mathbb R^D$
    with constant $\ell_x$ and strongly infinitesimally contracting with rate $c > 0$, that is,
    $\operatorname{osL}\bigl(f(\cdot,t)\bigr) \le -c$, with respect to a norm $\norm{\cdot}$; and
  \item\label{ass:bounded-velocity} (\emph{bounded velocity}) the exact solution satisfies
    $\norm{f(\phi(t;x_0),t)} \le \bar v$ for every $t \in \inin{0}{T}$, and for every state $x$ the map
    $f(x,\cdot)$ is Lipschitz with constant $\ell_t$.
\end{enumerate}
Under~\ref{ass:contractivity}, the backward Euler solved map is defined uniquely on all
of $\mathbb R^D$ for every $h>0$: apply \citet[Theorem~17 and Lemma~22]{Alexander2024JMLR}
to the continuous strongly monotone operator $-f(\cdot,t_k)$.
If $f$ is continuously differentiable in the state, \ref{ass:contractivity} gives $\lognorm{D_x f(x,t)} \le -c$ for
all $x$ and $t$ \citep[Lemma~7]{Alexander2024JMLR}. By Coppel's inequality the decay estimate~\eqref{eq:stable_transition_bound}
of \CaseOne, measured in the norm of~\ref{ass:contractivity}, then holds along every trajectory with $a = 1$, so $c$ is the same rate as in
\cref{subsec:pl_bounds}. We set $d := \ell_x \bar v + \ell_t$. The velocity $\phi'(t;x_0) = f(\phi(t;x_0),t)$ is Lipschitz
with constant $d$: for all $t, \tau \in \inin{0}{T}$,
\begin{equation}\label{eq:velocity-lipschitz}
  \norm{\phi'(t;x_0) - \phi'(\tau;x_0)}
  \jacobistepleq{\text{\ref{ass:contractivity}, \ref{ass:bounded-velocity}}} \ell_x\norm{\phi(t;x_0) - \phi(\tau;x_0)} + \ell_t|t - \tau|
  \jacobistepleq{\text{\ref{ass:bounded-velocity}}} d\,|t - \tau|.
\end{equation}
On the grid $t_k = kh$, $h = T/K$, we write $\phi_k := \phi(t_k;x_0)$ for the
\emph{exact states} and $\varepsilon_k := s_k - \phi_k$ for the \emph{nodal errors} of a
numerical sequence $\{s_k\}_{k=0}^K$ with $s_0 = x_0$.

\begin{lemma}[Sequential error of the Euler methods]\label{lemma:sequential-error}
Suppose~\ref{ass:contractivity}--\ref{ass:bounded-velocity} hold, and let $\{s_k\}_{k=0}^K$ be the forward or the backward Euler
sequence with step size $h = T/K$ and interpolant $\hat s$. Then the following statements hold:
\begin{enumerate}[label=(\roman*),leftmargin=2.5em]
  \item\label{fact:sequential-error:FE} (\emph{forward Euler}) if $\rho := \rho_{\mathrm{FE}}(h) < 1$, then
  $\norm{\varepsilon_k} \le h^2 d/\bigl(2(1-\rho)\bigr)$ for every $k$, and
  \begin{equation}\label{eq:sequential-error-FE}
    E^{\mathrm{S}}(h;T,x_0) \le \frac{Td}{2c}\Bigl(\frac{c\,h^2}{1-\rho} + \frac{c\,h^2}{6}\Bigr)
    = \frac{Td}{2c}\Bigl(h + \Bigl(\frac{2c}{3} + \frac{\ell_x^2}{2c}\Bigr)h^2 + O(h^3)\Bigr)
    \text{; and}
  \end{equation}
  \item\label{fact:sequential-error:BE} (\emph{backward Euler}) for every $h > 0$,
  $\norm{\varepsilon_k} \le dh/(2c)$ for every $k$, and
  \begin{equation}\label{eq:sequential-error-BE}
    E^{\mathrm{S}}(h;T,x_0) \le \frac{Td}{2c}\Bigl(h + \frac{c}{6}h^2\Bigr).
  \end{equation}
\end{enumerate}
\end{lemma}

\begin{proof}
Both statements use two estimates, on the local errors and on the interpolation error. The local
errors of forward and backward Euler along the exact solution are
\begin{align*}
  r^{\mathrm{FE}}_k &:= \phi_{k+1} - \phi_k - h f(\phi_k, t_k)
      = \int_{t_k}^{t_{k+1}} \bigl(\phi'(\tau) - \phi'(t_k)\bigr)\,d\tau,\\
  r^{\mathrm{BE}}_k &:= \phi_{k+1} - \phi_k - h f(\phi_{k+1}, t_{k+1})
      = \int_{t_k}^{t_{k+1}} \bigl(\phi'(\tau) - \phi'(t_{k+1})\bigr)\,d\tau,
\end{align*}
where $\phi'(\tau)$ stands for $\phi'(\tau;x_0)$. By the velocity bound~\eqref{eq:velocity-lipschitz}, the
integrands are at most $d(\tau - t_k)$ and $d(t_{k+1} - \tau)$ in norm, so
\begin{equation}\label{eq:local-errors}
  \norm{r^{\mathrm{FE}}_k} \le \frac{h^2}{2}d, \qquad \norm{r^{\mathrm{BE}}_k} \le \frac{h^2}{2}d.
\end{equation}
On $\inin{t_k}{t_{k+1}}$, let $\hat\phi$ be the linear interpolant of $\phi_k$ and $\phi_{k+1}$. Then
$\hat s - \hat\phi$ is the linear interpolant of $\varepsilon_k$ and $\varepsilon_{k+1}$, and
\[
  \phi(t;x_0) - \hat\phi(t)
  = \frac{1}{h}\int_{t_k}^{t}\!\int_{t}^{t_{k+1}} \bigl(\phi'(\tau) - \phi'(\sigma)\bigr)\,d\sigma\,d\tau,
  \qquad\]
  which gives us
\[ \qquad
  \norm{\phi(t;x_0) - \hat\phi(t)} \jacobistepleq{\eqref{eq:velocity-lipschitz}} \frac{d}{2}(t - t_k)(t_{k+1} - t).
\]
Integrating over $\inin{t_k}{t_{k+1}}$ and summing over the $K = T/h$ intervals gives
\begin{equation}\label{eq:interpolation-bound}
  E^{\mathrm{S}}(h;T,x_0)
  \le \sum_{k=0}^{K-1}\Bigl(\frac{h}{2}\bigl(\norm{\varepsilon_k} + \norm{\varepsilon_{k+1}}\bigr)
      + \frac{d h^3}{12}\Bigr)
  \le T\max_{0 \le k \le K}\norm{\varepsilon_k} + \frac{T d h^2}{12}.
\end{equation}

Regarding statement~\ref{fact:sequential-error:FE}, the forward Euler step map $g_{k+1}(x) = x + h f(x,t_k)$ is the
forward step operator $\mathrm{Id} - hF$ of $F = -f(\cdot,t_k)$. By~\ref{ass:contractivity}, $F$ is Lipschitz with
constant $\ell_x$ and strongly monotone with parameter $c$ \citep[Remark~13]{Alexander2024JMLR}.
\citet[Lemma~19(i)]{Alexander2024JMLR} show that then $g_{k+1}$ is Lipschitz with constant
$\rho_{\mathrm{FE}}(h) = \rho$. Since $s_{k+1} = g_{k+1}(s_k)$ and $\phi_{k+1} = g_{k+1}(\phi_k) + r^{\mathrm{FE}}_k$,
\[
  \norm{\varepsilon_{k+1}} \le \norm{g_{k+1}(s_k) - g_{k+1}(\phi_k)} + \norm{r^{\mathrm{FE}}_k}
  \jacobistepleq{\eqref{eq:local-errors}} \rho\norm{\varepsilon_k} + \frac{h^2}{2}d.
\]
Because $\varepsilon_0 = 0$ and $\rho < 1$, induction on $k$ gives
$\norm{\varepsilon_k} \le \frac{h^2 d}{2}\sum_{i=0}^{k-1}\rho^i \le \frac{h^2 d}{2(1-\rho)}$.
Inserting this into the interpolation bound~\eqref{eq:interpolation-bound} gives~\eqref{eq:sequential-error-FE}. The
expansion uses $1 - \rho_{\mathrm{FE}}(h) = ch - \frac12(c^2 + \ell_x^2)h^2 + O(h^3)$.

Regarding statement~\ref{fact:sequential-error:BE}, the backward Euler step map
$g_{k+1} = \bigl(\mathrm{Id} - h f(\cdot,t_{k+1})\bigr)^{-1}$ is the resolvent $(\mathrm{Id} + hF)^{-1}$ of
$F = -f(\cdot,t_{k+1})$. Since $F$ is strongly monotone with parameter $c$,
\citet[Lemma~22]{Alexander2024JMLR} show that $g_{k+1}$ is Lipschitz with constant $1/(1+ch)$. Since $s_{k+1} = g_{k+1}(s_k)$ and $\phi_{k+1} = g_{k+1}(\phi_k + r^{\mathrm{BE}}_k)$,
\[
  \norm{\varepsilon_{k+1}} \le \frac{\norm{\varepsilon_k} + \norm{r^{\mathrm{BE}}_k}}{1+ch}
  \jacobistepleq{\eqref{eq:local-errors}} \frac{1}{1+ch}\Bigl(\norm{\varepsilon_k} + \frac{h^2}{2}d\Bigr).
\]
Because $\varepsilon_0 = 0$, induction on $k$ gives
$\norm{\varepsilon_k} \le \frac{h^2 d}{2}\sum_{i=1}^{k}(1+ch)^{-i} \le \frac{h^2 d}{2}\cdot\frac{1}{ch}
= \frac{dh}{2c}$. Inserting this into the interpolation bound~\eqref{eq:interpolation-bound}
gives~\eqref{eq:sequential-error-BE}.
\end{proof}

\subsection{Estimate of Critical Step Size}
\label{app:critical-step}

We now simplify the objective of~\eqref{eq:step-size-problem}. Recall $d = \ell_x \bar v + \ell_t$ from \cref{app:sequential-error}. If $\norm{f(x,t)} \le \bar v$ along the discrete trajectory $\mathbf{s}^{\star}$, as in the example~\eqref{eq:step-size-example},
then $\norm{\mathbf{p}^{(0)} - \mathbf{s}^{\star}}_\infty \le T\bar v$.
Since
$\rho_{\mathrm{FE}}(h) = 1 - ch + \tfrac12(c^2 + \ell_x^2)h^2 + O(h^3)$ and
$\rho_{\mathrm{BE}}(h) = (1+ch)^{-1}$, both methods satisfy $\log\rho(h) = -ch + \beta h^2 + O(h^3)$, with
$\beta = \ell_x^2/2$ for forward Euler and $\beta = c^2/2$ for backward Euler. Hence
\[
  \rho(h)^M = e^{M\log\rho(h)} = e^{-cMh}\, e^{\beta Mh^2 + O(Mh^3)}.
\]
A binomial expansion of $\rho(h)^M$ in powers of $h$ would require $cMh \ll 1$. This fails at the
optimum, where $cMh^{\star}_{\mathrm{asy}} = \log\bigl(2c^2MT\bar v/d\bigr)$ is about $9$ to $11$ in the example
of~\eqref{eq:step-size-example}. Replacing $\rho(h)^M$ by $e^{-cMh}$ changes the exponent $-cMh$ by
$\beta Mh^2 + O(Mh^3)$, a relative change of order $\beta h/c$, which is small even where $\beta Mh^2$
is not. Using it, together with the
leading term $\frac{Td}{2c}h$ of the sequential-error bound, the objective of~\eqref{eq:step-size-problem}
for $h < T/M$ is approximated by the function
\[
  \psi(h) := T\bar v\,(T - Mh)\,e^{-cMh} + \frac{Td}{2c}h.
\]
Setting $\psi'(h) = 0$ yields the stationarity condition
$M\bar v\,e^{-cMh}\bigl(1 + c(T - Mh)\bigr) = d/(2c)$. In the regime $cT \gg 1$ and
$Mh \ll T$, we have $1 + c(T - Mh) \approx cT$, so $e^{-cMh} \approx d/(2c^2MT\bar v)$, and taking
logarithms gives the closed form $h^{\star}_{\mathrm{asy}}$ in~\eqref{eq:step-size-estimates}.
On $\outout{0}{T/M}$ the function $\psi$ is strictly convex, since
$\psi''(h) = cM^2 T\bar v\,e^{-cMh}\bigl(2 + c(T - Mh)\bigr) > 0$. Hence, whenever
$\psi'(0) < 0 < \psi'(T/M)$, the stationary point is the unique minimizer of $\psi$ on that interval.
In the example of~\eqref{eq:step-size-example}, $h^{\star}_{\mathrm{asy}}$ lies within $1\%$ of the exact
stationary point for $M \in \{50, 100, 200, 400\}$, where $Mh \approx 0.1\,T$. The factor
$\rho(h)^M$ itself is approximated only roughly for small $M$: at $h^{\star}_{\mathrm{asy}}$, the term
$\beta Mh^2 = \ell_x^2 Mh^2/2$ decreases from $0.85$ for $M = 50$ to $0.16$ for $M = 400$, and
$\rho_{\mathrm{FE}}(h)^M / e^{-cMh}$ is about $2.9$, $1.7$, $1.35$ and $1.18$ for $M = 50$, $100$, $200$, $400$.
What matters for the minimizer is the exponent. Keeping the term $\beta Mh^2$ in the stationarity
condition, with the same approximations as above, gives $cMh(1 - \beta h/c) \approx cMh^{\star}_{\mathrm{asy}}$, that is,
$h \approx h^{\star}_{\mathrm{asy}}(1 + \beta h/c)$ to first order. In the example, $\beta h/c = \ell_x^2 h/(2c)$ is about
$0.09$, $0.05$, $0.03$ and $0.01$, and $h^{\star}_{\mathrm{num}}$ in~\eqref{eq:step-size-estimates}, which keeps $\rho(h)^M$ exact,
lies above the stationary point of $\psi$ by about $11\%$, $5\%$, $2\%$ and $1\%$, respectively. This shift is the
source of the gap of at most $10\%$ between the two estimates, and the reason we also use $h^{\star}_{\mathrm{num}}$.
At fixed $T$, the condition $Mh \ll T$ also limits the logarithmic estimate as $M$ grows, since
$Mh^{\star}_{\mathrm{asy}}$ grows like $\log(M)/c$. The objective that defines $h^{\star}_{\mathrm{num}}$ is not an upper bound
on the objective of~\eqref{eq:step-size-problem}: replacing the unknown initial error by $T\bar v$ increases one term,
while by \cref{lemma:sequential-error} the full bound $B^{\mathrm{S}}$ exceeds its leading term $\frac{Td}{2c}h$ by a
term of order $h^2$.

\section{Training ELCD on Long Rollouts}
\label{app:elcd}

This appendix gives the details of the ELCD experiment in
\cref{subsec:learned_contracting_model}. We describe the two tasks
(\cref{app:elcd_tasks}) and the model (\cref{app:elcd_model}), and explain
why the PiT solvers do not see a contracting system even though ELCD is
contracting by construction (\cref{app:elcd_contraction}). We then give the
two losses and the metrics (\cref{app:elcd_training}), the solvers and the
timing protocol (\cref{app:elcd_solvers}), and the details of \cref{fig:elcd}
(\cref{app:elcd_figure}). The last three subsections report further results
on chain8z (\cref{app:elcd_more}), the pendulum (\cref{app:elcd_pendulum}),
and the original, shorter tasks of \citet{jaffe2024learning}
(\cref{app:elcd_lasa}).

\subsection{Tasks}
\label{app:elcd_tasks}

\paragraph{Chained LASA shapes (chain8z).}
The LASA dataset \citep{khansari2011learning} contains $7$ demonstrations of
each of $30$ planar handwriting shapes, each about $1{,}000$ samples long. To
obtain a long and complex motion, we resample eight shapes\footnote{In
chaining order: \texttt{CShape}, \texttt{Saeghe}, \texttt{JShape},
\texttt{Snake}, \texttt{Angle}, \texttt{Worm}, \texttt{Sshape} and
\texttt{Multi\_Models\_1}.} to
$\Delta t = 0.005$\,s and join them by short straight segments, the $i$-th demonstration of every shape into the $i$-th chained demonstration, giving $7$ chained demonstrations of $N = 7{,}689$ samples ($38.4$\,s) each. The order and vertical
offsets of the shapes are chosen so that no chained demonstration crosses
itself, since an autonomous vector field cannot follow a self-crossing path.
As in \citet{jaffe2024learning}, we train on the first $3$ demonstrations,
hold out the other $4$, and divide positions by the per-coordinate standard
deviation of the training demonstrations.

\paragraph{Eight-link pendulum.}
The eight-link pendulum data of \citet{jaffe2024learning} have $1{,}000$ samples
at $\Delta t = 0.1$\,s. We fit a damped point-mass model to these data and
re-simulate it at $\Delta t = 0.005$\,s for $N = 5{,}000$ samples ($25$\,s),
from $7$ initial conditions drawn as in their data, $3$ for training and $4$
held out. The state is $(q, \dot q) \in \mathbb{R}^{16}$ and the goal
is the rest state.

\subsection{Model}
\label{app:elcd_model}

We use the architecture of \citet{jaffe2024learning}, ported from their
PyTorch code to JAX. The latent dynamics are \eqref{eq:elcd} with
\begin{equation}
  A(z) = -P_s(z)^\top P_s(z) - \alpha I + P_a(z) - P_a(z)^\top ,
  \label{eq:elcd_A}
\end{equation}
where $P_s(z), P_a(z) \in \mathbb{R}^{D \times D}$ are the outputs of two
networks with one hidden layer of $16$ $\tanh$ units, and $\alpha = 0.01$.
Then $A + A^\top \preceq -2\alpha I$ for any weights. The diffeomorphism
$\varphi$ is their normalizing flow built from rational-quadratic spline
couplings \citep{Durkan2019NeuralSF}, and the goal is
$z^\star = \varphi(x_{\mathrm{eq}})$, with $x_{\mathrm{eq}}$ the common
endpoint of the demonstrations. The model has $9{,}608$ parameters on chain8z
and $32{,}428$ on the pendulum.

A rollout is solved in latent coordinates: $z_0 = \varphi(x_0)$, fourth-order Runge--Kutta (RK4) steps of
\eqref{eq:elcd} at the demonstration's $\Delta t$, and
$x_n = \varphi^{-1}(z_n)$. The flow enters only at the two ends, so the
PiT solvers see only the Jacobians of the latent RK4 step.

\subsection{Contraction of ELCD}
\label{app:elcd_contraction}

Along any solution of \eqref{eq:elcd},
\[
  \tfrac{d}{dt}\,\tfrac12\lVert z - z^\star\rVert^2
  = (z - z^\star)^\top A(z)\,(z - z^\star)
  \le -\alpha \lVert z - z^\star\rVert^2 ,
\]
so every solution converges to the goal. This bounds the distance to one
point, not the distance between two solutions, which is governed by
$Df(z) = A(z) + \tfrac{\partial A}{\partial z}(z)\,(z - z^\star)$. The
constraint bounds only the first term; the second grows with
$\lVert z - z^\star\rVert$ at a rate set by how fast $A$ varies, which nothing
in \eqref{eq:elcd_A} limits.

Trained models are indeed not contracting in the Euclidean norm: along the
training demonstrations of chain8z, in latent coordinates, the symmetric part
of $Df$ has a positive eigenvalue at $22\%$ to $85\%$ of the $23{,}067$ sample
points, across the ten models trained with LASER in single precision (fp32).

\citet{jaffe2024learning} also show, by a converse contraction theorem, that
ELCD is contracting in some state-dependent metric on any compact set
containing the goal. The metric is defined by an integral along solutions
and is never computed, so its condition number and contraction rate are unknown. It gives
a bound of the form \eqref{eq:stable_transition_bound} along solutions of the
model, but not the uniform bound along every candidate trajectory that
\cref{thm:stable_pl} requires.

\subsection{Training}
\label{app:elcd_training}

\paragraph{Multi-start rollout loss.}
At every optimizer step, for each training demonstration $b$ with samples
$x^b_0, \dots, x^b_{N-1}$, we draw a set $K_b$ of $64$ start indices uniformly
without replacement from $\{0, \dots, N-2\}$. From each start $k \in K_b$ the
model is rolled out (\cref{app:elcd_model}), giving $X^{b,k}_1, X^{b,k}_2,
\dots$, and compared with the demonstration at matched times:
\begin{equation}
  \mathcal{L}(\theta) = \frac{1}{D\,|\mathcal{P}|}
  \sum_{(b,k,j) \in \mathcal{P}} \bigl\lVert X^{b,k}_j - x^b_{k+j}\bigr\rVert^2,
  \qquad
  \mathcal{P} = \bigl\{(b, k, j) : k \in K_b,\ 1 \le j \le N-1-k\bigr\}.
  \label{eq:elcd_loss}
\end{equation}
All $192$ rollouts are run for $N - 1$ steps, so that one compiled program
solves them; steps past the end of the demonstration are left out of
\eqref{eq:elcd_loss}. The seed sets both the initial weights and the draws of
the starts, so all solvers of a seed train from the same initial model on the
same starts.

\paragraph{Optimizer and gradients.}
We train for $10{,}000$ steps with Adam \citep{adam}, a learning rate decaying
from $10^{-3}$ to $10^{-5}$ by a cosine schedule, and gradient clipping at
global norm $1$, starting from the initialization in the code of
\citet{jaffe2024learning}. For a PiT solver, the gradient of the converged
rollout follows from the implicit function theorem: the adjoint is a linear
recurrence in the transposed step Jacobians, solved by the same parallel scan.
The sequential solver backpropagates through its steps.

\paragraph{Velocity loss.}
\citet{jaffe2024learning} fit the data-space velocity
$F(x) = D\varphi(x)^{-1} f(\varphi(x))$ to the recorded velocities by mean
squared error over mini-batches of $100$ samples, for $100$ epochs at a
constant learning rate of $10^{-3}$. Besides this recipe, we train for
$1{,}000$ epochs at the constant rate (about the training time of our rollout runs),
for $1{,}000$ epochs with our cosine schedule, and, on seed
$1$, for $43{,}290$ epochs ($\approx 10^7$ steps) with the cosine schedule. The
recorded velocities are forward differences of the positions at the
demonstration's $\Delta t$.

\paragraph{Evaluation.}
We roll the model out from the first sample of each demonstration as in
training, for as many steps as the demonstration has, and compare the rollout
$X = (X_i)$ with the demonstration $Y = (y_j)$ by the Chamfer distance
\[
  d_{\mathrm{C}}(X, Y) = \operatorname*{mean}_j \min_i \lVert X_i - y_j\rVert
  + \operatorname*{mean}_i \min_j \lVert X_i - y_j\rVert ,
\]
which \citet{jaffe2024learning} report as DTWD, averaged over the $3$ training
or the $4$ held-out demonstrations. We also report the multi-start RMSE, the
root mean square of the errors in \eqref{eq:elcd_loss} over evenly spaced
starts, which is the quantity the rollout loss minimizes.

\subsection{Solvers and Timing Protocol}
\label{app:elcd_solvers}

\paragraph{Solvers.}
Every PiT solver applies Gauss--Newton to the latent RK4 rollout, with dense step Jacobians and the parallel scan of
\cref{app:deer_exp}. DEER \citep{lim2024parallelizing} takes the full Newton
step. Scale-ELK \citep{gonzalez2024towards} multiplies every step Jacobian by
$e^{-g\Delta t}$ for a constant rate $g$. LASER chooses the rate at every
iteration by \eqref{eq:laser_rule}, with the safeguards of
\cref{app:laser_derivation}. In the notation of \cref{subsec:linearized_updates}, with $B = I$, DEER is $A = J$, scale-ELK is $A = J - gI$, and LASER is $A = J - \gamma I$ with $\gamma$ chosen at every iteration; subtracting $\gamma I$ from $A$ corresponds to multiplying each step Jacobian by $e^{-\gamma\Delta t}$ (\cref{app:laser_derivation}).

\paragraph{Tuning.}
We tuned $g$ on seeds $10$ and $11$, outside the reported seeds $0$ to $9$, by
the training time of their first $2{,}000$ steps ($53$ GPU hours in total). In
every setting the smallest rate tried was the fastest
(\cref{tab:elcd_settings}). \Cref{fig:elcd}C shows $g = 0.03$, which in fp32
has about the same median training time as the tuned $g = 0.01$ ($0.284$
against $0.289$\,h) and fewer fallback steps;
\cref{tab:elcd_chain8z_fp32,tab:elcd_chain8z_fp64} report both. ELK
\citep{gonzalez2024towards} took a median of at least $2.6$\,s per step over
the first $200$ steps of chain8z in fp32
($\sigma^2 \in \{1, 10^2, 10^4\}$), against $0.45$\,s for LASER, so we did not
train with it.

\paragraph{Convergence and fallback.}
A solve stops when its maximum residual $\max_n \lVert r_n\rVert_\infty$ is at
most $\tau$ (\cref{tab:elcd_settings}), when an iterate is not finite, when the
update stalls, or after $N - 1$ iterations, the length of the longest rollout,
by which DEER is exact in exact arithmetic (\cref{app:deer_exp}). It has
converged if its final residual is finite and at most $\tau$. If any of the
$192$ solves of an optimizer step has not converged, the sequential solver
re-solves that step's rollouts, and its time is charged to the PiT
solver.

\paragraph{Warm starts.}
Each start index keeps its own initial guess. The first time a start $k$ is
drawn, its guess is the encoded demonstration $\varphi(x_{k+1}), \dots,
\varphi(x_{N-1})$, padded with $z^\star$ (a \emph{cold} guess); afterwards it
is that start's last converged rollout (a \emph{warm} guess). On chain8z every
guess is warm from about step $1{,}000$ on, and a warm guess comes on average
from the model of $120$ optimizer steps earlier.

\paragraph{Timing.}
Every run used one NVIDIA B200, with JAX's matrix-multiply precision set to
the highest in fp32. The training time of a run is the sum of the wall-clock
times of its $10{,}000$ optimizer steps, including the solves, any fallback,
the adjoint and the Adam update, and excluding evaluations. The $192$ solves
of a step are processed in vmapped chunks of $C$ solves, chosen per task and
precision by short pilot runs (\cref{tab:elcd_settings}); a chunk runs until
its slowest solve has finished. The sequential solver integrates all $192$
rollouts of a step in one vmapped call and was timed in the same way over
all $10{,}000$ steps. LASER was run in a later job than the other
solvers, with a later version of the code; a $20$-step calibration run of DEER
gives identical losses under both versions.

\begin{table}[ht]
\centering
\caption{Settings per task and precision (fp32: single; fp64: double). $\tau$: residual tolerance. $C$:
solves per vmapped chunk of the PiT solvers. $g$: the rate of scale-ELK
selected by tuning. Every solver has the iteration cap $N - 1$; LASER has no
tuned constant.}
\label{tab:elcd_settings}
\small
\begin{tabular}{llrrr}
\toprule
Task     & Precision &    $\tau$ & $C$ &  $g$ \\
\midrule
chain8z  & fp32      & $10^{-5}$ &  32 & 0.01 \\
chain8z  & fp64      & $10^{-7}$ &   2 & 0.01 \\
pendulum & fp32      & $10^{-5}$ &   8 &  0.1 \\
pendulum & fp64      & $10^{-7}$ &   4 & 0.03 \\
\bottomrule
\end{tabular}
\end{table}

\subsection{Details of \cref{fig:elcd}}
\label{app:elcd_figure}

\paragraph{Panel A.}
Left: the model of \cref{app:elcd_model}. The diffeomorphism $\varphi$ is
drawn as the encoder and $\varphi^{-1}$ as the decoder, with the latent
dynamics \eqref{eq:elcd} between them. Right: one LASER solve of a rollout of
a trained model on chain8z. It converges in $K = 7$ iterations, and the cards
show the iterates $k = 0$, $1$ and $7$. The iterates are those of the solve;
only the deviation of the initial guess from the solution was doubled before
the solve, to make it visible. The black marker on each card is the step a
sequential solver reaches in the same time: one LASER iteration of this
rollout costs about as much as $33$ sequential RK4 steps, so after the $7$
iterations the sequential solver is at step $232$ of $2{,}737$. Solves during
training are shorter: with warm
guesses (\cref{app:elcd_solvers}), a solve takes one or two iterations after
the first $2{,}100$ optimizer steps (\cref{fig:elcd_mechanism}).

\paragraph{Panel B, trajectories.}
The first training demonstration of chain8z in normalized coordinates (gray)
and the rollouts from its first sample and from four later samples
($1{,}513$, $3{,}087$, $4{,}600$ and $6{,}174$), each run to the end of the
demonstration. The starts are marked $\bullet$ and the goal $\bigstar$. Top: the model
trained with the velocity loss for $1{,}000$ epochs at the constant learning rate, ten
times the epochs of \citet{jaffe2024learning} and about the same training time as
the rollout runs. Bottom: the model trained with the multi-start rollout loss
and LASER for $10{,}000$ steps in fp32. For each loss we show the seed with
the lowest final training Chamfer distance of the ten: seed $7$ ($0.30$) for
the velocity loss and seed $1$ ($0.09$) for the rollout loss.

\paragraph{Panel B, curves.}
The training Chamfer distance (mean over the $3$ training
demonstrations) of two long runs on chain8z, seed $1$, fp32, against the
training time: the wall-clock time of the optimizer steps before each
evaluation, evaluations excluded as in \cref{app:elcd_solvers}. Both use the
cosine schedule over the whole run. The rollout loss with LASER runs for
$10^6$ steps ($25.0$\,h) and is evaluated at steps $500$,
$1{,}000$, $2{,}000$ and $5{,}000$, and then every $10{,}000$ steps. The
velocity loss runs for $43{,}290$ epochs ($\approx 10^7$ steps, $10.7$\,h,
an epoch being $231$ mini-batches on chain8z) and is evaluated every $500$
epochs ($115{,}500$ steps).

\paragraph{Panel C.}
The training time of $10{,}000$ steps on chain8z in fp32, over seeds $0$ to
$9$, as box plots: the median (black line), the quartiles (box) and the
minimum and maximum (whiskers). Scale-ELK is shown at $g = 0.03$. All times
are measured, the sequential solver's included (\cref{app:elcd_solvers}). The axis is
broken between the sequential solver and the PiT solvers. The per-seed values are in
\cref{tab:elcd_chain8z_fp32}.

\subsection{Further Results on chain8z}
\label{app:elcd_more}

\Cref{tab:elcd_chain8z_fp32,tab:elcd_chain8z_fp64} give the training time and
the fallback steps of every seed. A \emph{fallback step} is an optimizer step
that the sequential solver re-solved because a PiT solve had not
converged (\cref{app:elcd_solvers}). LASER had none on any seed in either
precision.

\begin{table}[ht]
\centering
\caption{Training time of the $10{,}000$ optimizer steps and number of
fallback steps on chain8z in fp32, by seed. The last three rows give the
median, the minimum and the maximum over the ten seeds; bold marks the
shortest training time in each of them.}
\label{tab:elcd_chain8z_fp32}
\small
\setlength{\tabcolsep}{4.5pt}
\begin{tabular}{lrrrrrrrrr}
\toprule
 & \multicolumn{5}{c}{Training time (h) ($\downarrow$)} & \multicolumn{4}{c}{Fallback steps ($\downarrow$)} \\
\cmidrule(lr){2-6}\cmidrule(lr){7-10}
 & & & \multicolumn{2}{c}{scale-ELK} & & & \multicolumn{2}{c}{scale-ELK} & \\
\cmidrule(lr){4-5}\cmidrule(lr){8-9}
Seed   & sequential & DEER  & $g = 0.01$ & $g = 0.03$ & LASER        & DEER & $g = 0.01$ & $g = 0.03$ & LASER \\
\midrule
0      &      10.74 & 0.455 &      0.513 &      0.483 &        0.292 &  515 &        646 &        554 &     0 \\
1      &       9.75 & 0.243 &      0.243 &      0.247 &        0.250 &    0 &          0 &          0 &     0 \\
2      &       9.80 & 0.293 &      0.298 &      0.300 &        0.295 &   10 &         22 &          8 &     0 \\
3      &      10.15 & 0.291 &      0.298 &      0.287 &        0.261 &  179 &        193 &        164 &     0 \\
4      &       9.96 & 0.270 &      0.276 &      0.279 &        0.275 &   11 &         15 &         16 &     0 \\
5      &       9.94 & 0.289 &      0.289 &      0.281 &        0.267 &   86 &         79 &         72 &     0 \\
6      &       9.77 & 0.248 &      0.249 &      0.252 &        0.238 &   24 &         21 &         20 &     0 \\
7      &       9.84 & 0.353 &      0.378 &      0.361 &        0.296 &  464 &        473 &        397 &     0 \\
8      &       9.56 & 0.259 &      0.259 &      0.261 &        0.264 &   13 &         11 &          9 &     0 \\
9      &       9.75 & 0.279 &      0.289 &      0.293 &        0.284 &   81 &         87 &         84 &     0 \\
\midrule
median &       9.82 & 0.284 &      0.289 &      0.284 & \best{0.271} & 52.5 &       50.5 &         46 &     0 \\
min    &       9.56 & 0.243 &      0.243 &      0.247 & \best{0.238} &    0 &          0 &          0 &     0 \\
max    &      10.74 & 0.455 &      0.513 &      0.483 & \best{0.296} &  515 &        646 &        554 &     0 \\
\bottomrule
\end{tabular}
\end{table}

\begin{table}[ht]
\centering
\caption{Training time and fallback steps on chain8z in fp64, by seed. Columns,
summary rows and bold as in \cref{tab:elcd_chain8z_fp32}.}
\label{tab:elcd_chain8z_fp64}
\small
\setlength{\tabcolsep}{4.5pt}
\begin{tabular}{lrrrrrrrrr}
\toprule
 & \multicolumn{5}{c}{Training time (h) ($\downarrow$)} & \multicolumn{4}{c}{Fallback steps ($\downarrow$)} \\
\cmidrule(lr){2-6}\cmidrule(lr){7-10}
 & & & \multicolumn{2}{c}{scale-ELK} & & & \multicolumn{2}{c}{scale-ELK} & \\
\cmidrule(lr){4-5}\cmidrule(lr){8-9}
Seed   & sequential & DEER         & $g = 0.01$ & $g = 0.03$ & LASER        & DEER & $g = 0.01$ & $g = 0.03$ & LASER \\
\midrule
0      &       9.54 &        3.064 &      3.273 &      3.577 &        3.044 &   18 &         18 &         16 &     0 \\
1      &       9.84 &        2.541 &      2.758 &      3.102 &        2.620 &    0 &          0 &          0 &     0 \\
2      &       9.89 &        2.789 &      2.991 &      3.581 &        2.981 &    0 &          0 &          0 &     0 \\
3      &       9.82 &        2.644 &      2.838 &      3.284 &        2.734 &    0 &          2 &          0 &     0 \\
4      &       9.39 &        2.762 &      2.927 &      3.327 &        2.903 &    1 &          1 &          1 &     0 \\
5      &       9.24 &        2.768 &      2.879 &      3.263 &        2.824 &    6 &          5 &          1 &     0 \\
6      &       9.97 &        2.523 &      2.618 &      2.873 &        2.640 &    0 &          0 &          0 &     0 \\
7      &       9.19 &        2.713 &      3.138 &      3.600 &        3.043 &   24 &         34 &         19 &     0 \\
8      &       9.84 &        2.603 &      2.806 &      3.201 &        2.725 &    2 &          0 &          0 &     0 \\
9      &       9.31 &        2.681 &      2.854 &      3.252 &        2.790 &    3 &          8 &          8 &     0 \\
\midrule
median &       9.68 & \best{2.697} &      2.867 &      3.274 &        2.807 &  1.5 &        1.5 &        0.5 &     0 \\
min    &       9.19 & \best{2.523} &      2.618 &      2.873 &        2.620 &    0 &          0 &          0 &     0 \\
max    &       9.97 &        3.064 &      3.273 &      3.600 & \best{3.044} &   24 &         34 &         19 &     0 \\
\bottomrule
\end{tabular}
\end{table}

\paragraph{Time.}
In fp32, DEER trains $24$ to $40\times$ faster than the sequential solver and
LASER $33$ to $41\times$. LASER's training time varies least over the seeds,
$0.238$ to $0.296$\,h against $0.243$ to $0.455$\,h for DEER, whose slow seeds
are the ones with many fallback steps. In fp64, fallback steps are rare (at
most $24$ per seed for DEER) and every PiT solver is $2.6$ to $4.0\times$ faster
than the sequential solver. LASER is $2$ to $12\%$ slower than DEER on $9$
of the $10$ seeds, because it computes the finite-time Lyapunov exponent at every iteration, which gains
nothing when the plain Newton steps already converge.

\begin{figure}[ht]
\centering
\includegraphics[width=\textwidth]{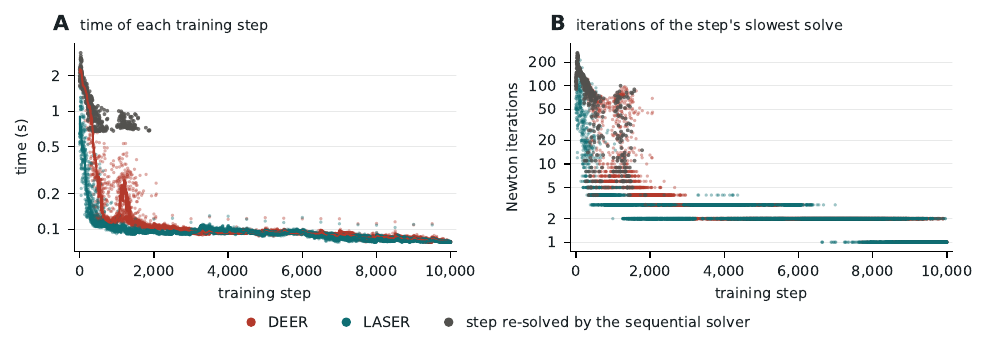}
\caption{DEER and LASER over the $10{,}000$ optimizer steps on chain8z in
fp32, seed $0$. \textbf{A}: time of each step; the lines are medians over $51$
consecutive steps. \textbf{B}: Newton iterations of the slowest of the step's
$192$ solves. Dark gray: the steps re-solved by the sequential solver, all of
them DEER's ($515$, the last at step $1{,}882$). The first step, which
includes compilation, is not drawn. Where the two solvers coincide, LASER's
dots cover DEER's.}
\label{fig:elcd_mechanism}
\end{figure}

\paragraph{Where the failures happen.}
\Cref{fig:elcd_mechanism} shows seed $0$ in fp32. DEER's fallback steps and
the long solves of both solvers fall in the first $2{,}100$ steps, when the
guesses are cold or come from a model that still changes quickly
(\cref{app:elcd_solvers}). LASER's slowest solve there takes $213$ iterations
against $263$ for DEER, but none of its solves fails. After that, the slowest
of a step's $192$ solves takes $2$ iterations (median) and never more than
$6$ with either solver, and a step takes the same time with both solvers.

\paragraph{Quality is the same across solvers.}
Every PiT solver stops by the same residual test
(\cref{app:elcd_solvers}), and the final training Chamfer distance does not
depend on the solver in a systematic way. Over the ten seeds it is
$0.186 \pm 0.032$ (DEER), $0.198 \pm 0.039$ (LASER) and $0.170 \pm 0.021$
(sequential solver) in fp32, and $0.174 \pm 0.021$, $0.172 \pm 0.022$ and
$0.177 \pm 0.022$ in fp64 (mean $\pm$ standard error). The fp32 means of DEER
and LASER each include one seed on which training stalls, at $0.415$ (DEER,
seed $9$) and $0.502$ (LASER, seed $7$).

\begin{figure}[ht]
\centering
\includegraphics[width=\textwidth]{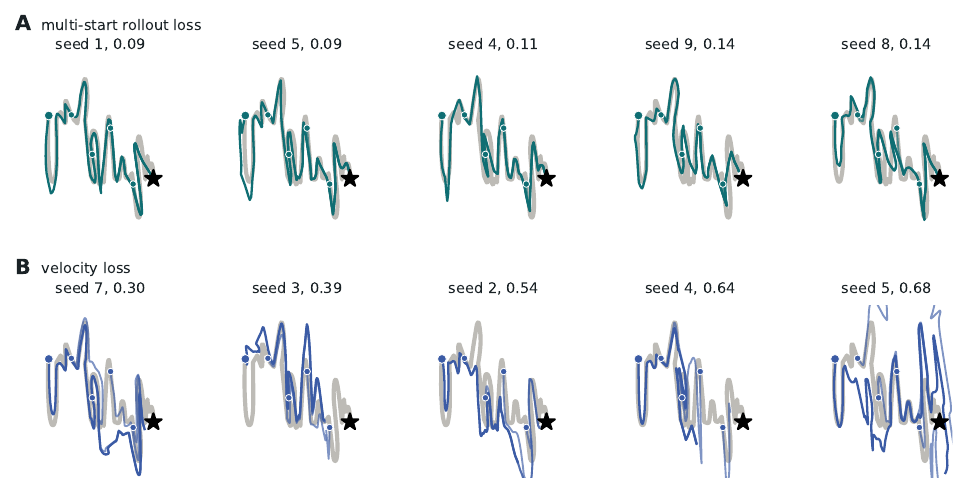}
\caption{On chain8z in fp32, the five seeds of each loss with the lowest final
training Chamfer distance of the ten, the best at the left, drawn as in
\cref{fig:elcd}B (demonstration in gray, rollouts from five of its samples in
color). \textbf{A}: multi-start rollout loss with LASER. \textbf{B}: velocity
loss, $1{,}000$ epochs at the constant learning rate. Above each panel: the seed and
its training Chamfer distance. The other five seeds are between $0.19$ and
$0.50$ (A) and between $0.78$ and $5.69$ (B).}
\label{fig:elcd_seed_trajectories}
\end{figure}

\paragraph{Rollout loss against the velocity loss.}
\Cref{tab:elcd_velocity} compares the final models of the two losses on
chain8z in fp32. The rollout loss gives the lowest median on every metric, at
the training time of the $1{,}000$-epoch velocity runs, and gives lower values on
all three metrics in every seed than the recipe of \citet{jaffe2024learning}
and than the cosine-schedule run. Against $1{,}000$ epochs at the constant
learning rate it gives lower values on the multi-start RMSE in every seed and on both Chamfer
distances in $9$ of $10$. On seed $7$ the rollout run stalls ($0.50$ on the
training demonstrations) while the velocity loss has its best seed ($0.30$,
the one drawn in \cref{fig:elcd}B).
\Cref{fig:elcd_seed_trajectories} shows the five best seeds of each loss.

\begin{table}[ht]
\centering
\caption{Final models of the velocity loss and of the multi-start rollout
loss (\cref{app:elcd_training}) on chain8z in fp32, medians over seeds $0$
to $9$. Bold: the lowest value of each metric.}
\label{tab:elcd_velocity}
\small
\begin{tabular}{lrrrr}
\toprule
 & \multicolumn{2}{c}{Chamfer distance ($\downarrow$)} & Multi-start & Training \\
\cmidrule(lr){2-3}
                                                      & Training    & Held-out    & RMSE ($\downarrow$) & time (h) \\
\midrule
initial model                                         &        1.26 &        1.27 &                1.31 & \\
velocity loss, $100$ epochs \citep{jaffe2024learning} &        1.51 &        1.33 &                1.73 &     0.04 \\
velocity loss, $1{,}000$ epochs                       &        0.73 &        0.77 &                1.17 &     0.26 \\
velocity loss, $1{,}000$ epochs, cosine schedule      &        1.11 &        1.09 &                1.48 &     0.26 \\
rollout loss, LASER, $10{,}000$ steps                 & \best{0.17} & \best{0.23} &         \best{0.28} &     0.27 \\
\bottomrule
\end{tabular}
\end{table}

\paragraph{Long runs.}
The curves of \cref{fig:elcd}B are two long runs of seed $1$ in fp32: $10^6$
steps of the rollout loss with LASER and $43{,}290$ epochs of the velocity
loss (\cref{app:elcd_figure}). The rollout run levels off at a Chamfer
distance of $0.042$ on the training and $0.102$ on the held-out
demonstrations (median of the last ten evaluations). The $10{,}000$-step run
of the same seed already reaches $0.089$ and $0.124$. This run is not a point of
the curve: after $10{,}000$ steps the long run is at $0.107$ and $0.154$,
because its schedule spans the $10^6$ steps and its learning rate is still
close to $10^{-3}$. Over the $10^6$ steps LASER had no fallback step and took
at most $5$ iterations per solve. The
velocity loss falls throughout, to $0.013$, but the training Chamfer distance
of its model does not level off. It is lowest at $0.24$, after
$4.6\times 10^6$ steps, and $0.60$ at the end, and the final model's
multi-start RMSE ($1.69$) is above the initial model's ($0.87$).

\subsection{Eight-Link Pendulum}
\label{app:elcd_pendulum}

\begin{figure}[ht]
\centering
\includegraphics[width=\textwidth]{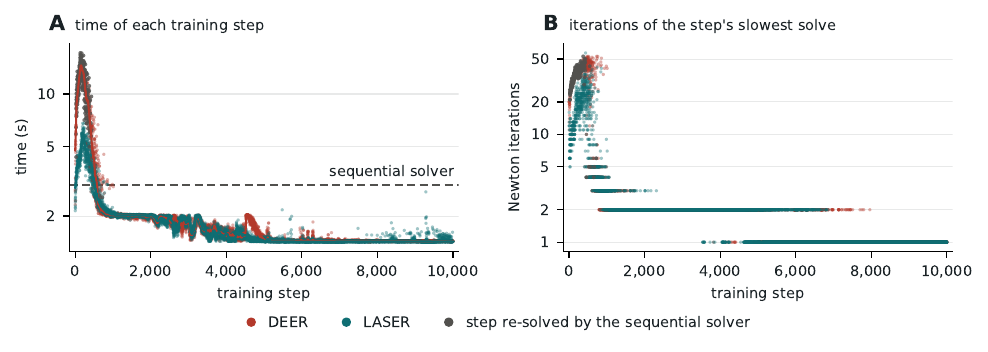}
\caption{Eight-link pendulum in fp32, seed $0$: DEER and LASER over the
$10{,}000$ optimizer steps, drawn as in \cref{fig:elcd_mechanism}. Dashed
line in \textbf{A}: the median step time of the sequential solver
($3.0$\,s). Dark gray: DEER's $311$ fallback steps, the last at step $719$.}
\label{fig:elcd_pendulum_mechanism}
\end{figure}

\Cref{tab:elcd_pendulum} gives the results on the pendulum ($3$ seeds per
precision). LASER has no fallback step and the shortest time in all $6$
rows, and all solvers reach about the same final training Chamfer distance
($0.023$ to $0.031$). LASER's speedup over the sequential solver is smaller
than on chain8z: $1.7$ to $1.8\times$ in fp32 and $1.1$ to $1.2\times$ in
fp64. Even an optimizer step in which every solve converges in its first
iteration takes $1.43$\,s in fp32, against $3.0$\,s for the sequential solver ($0.08$
against $3.4$ to $3.9$\,s on chain8z). In fp32, $30$ to $48\%$ of LASER's
steps are of this kind (\cref{fig:elcd_pendulum_mechanism}); in fp64 the
slowest solve of a step takes two iterations (median) and a step $2.5$\,s.

DEER needs more iterations than LASER in the first $1{,}000$ steps.
These contain all of DEER's fallback steps and take it $0.9$ to $1.7$\,h,
against $0.7$ to $1.2$\,h for LASER. Afterwards the two solvers run the same
number of iterations (within $3\%$).

\begin{table}[ht]
\centering
\caption{Training time of the $10{,}000$ optimizer steps and number of
fallback steps on the eight-link pendulum ($N = 5{,}000$, $D = 16$), by seed,
with scale-ELK at its tuned rate ($g = 0.1$ in fp32, $0.03$ in fp64). Bold:
the shortest training time of each row.}
\label{tab:elcd_pendulum}
\small
\begin{tabular}{llrrrrrrr}
\toprule
 & & \multicolumn{4}{c}{Training time (h) ($\downarrow$)} & \multicolumn{3}{c}{Fallback steps ($\downarrow$)} \\
\cmidrule(lr){3-6}\cmidrule(lr){7-9}
Precision & Seed & sequential & DEER  & scale-ELK & LASER        & DEER & scale-ELK & LASER \\
\midrule
fp32      &    0 &       8.34 & 5.694 &     6.415 & \best{4.900} &  311 &       352 &     0 \\
fp32      &    1 &       8.50 & 4.902 &     5.623 & \best{4.738} &   91 &        75 &     0 \\
fp32      &    2 &       8.33 & 4.937 &     5.853 & \best{4.761} &  112 &        90 &     0 \\
\midrule
fp64      &    0 &       8.46 & 8.330 &     8.621 & \best{7.433} &    1 &         3 &     0 \\
fp64      &    1 &       8.43 & 8.076 &     7.766 & \best{7.295} &    3 &         1 &     0 \\
fp64      &    2 &       8.40 & 7.344 &     8.250 & \best{7.223} &    1 &         5 &     0 \\
\bottomrule
\end{tabular}
\end{table}

\subsection{The Original Tasks of \citet{jaffe2024learning}}
\label{app:elcd_lasa}

To check that the results do not depend on the tasks we built, we repeat
the comparison on the original, shorter tasks of \citet{jaffe2024learning}:
the $30$ LASA shapes ($985$ samples, $3$ training and $4$ held-out
demonstrations) and their eight-link pendulum ($1{,}000$ samples,
$\Delta t = 0.1$\,s, $3$ training and $7$ held-out demonstrations). For
seeds $0$ to $2$ in both precisions, we train two models from the same
initial weights: one with their velocity loss and recipe ($100$ epochs) and
one with the rollout loss and LASER ($10{,}000$ steps).

\begin{figure}[ht]
\centering
\includegraphics[width=\textwidth]{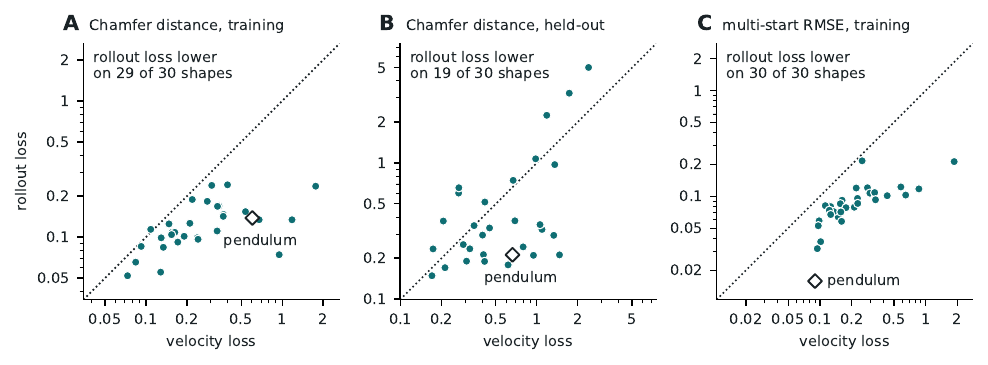}
\caption{The original tasks of \citet{jaffe2024learning} in fp32: the rollout
loss against the velocity loss. Each point is one task, the mean over seeds
$0$ to $2$: the $30$ LASA shapes ($\bullet$) and the pendulum ($\lozenge$). Below the
dotted line the rollout loss gives the lower value. \textbf{A}: Chamfer distance on the
training demonstrations. \textbf{B}: on the held-out demonstrations.
\textbf{C}: multi-start RMSE on the training demonstrations.}
\label{fig:elcd_lasa_loss}
\end{figure}

\paragraph{Loss.}
In fp32 the rollout loss gives the lower training Chamfer distance on $29$
of the $30$ shapes and the lower held-out Chamfer distance on $19$
(\cref{fig:elcd_lasa_loss}); in fp64 the counts are $30$ and $20$. On the
pendulum it gives the lower value on every metric in every seed. The difference is
smaller than on chain8z: the median training Chamfer distance over the $90$
fp32 runs on the LASA shapes is $0.124$ against $0.205$ for the velocity
loss, compared with $0.17$ against $1.51$ in \cref{tab:elcd_velocity}.

\paragraph{Speed.}
LASER had no fallback step in any of the $186$ runs.
\Cref{tab:elcd_lasa_speed} gives the training time on three LASA shapes
(\texttt{Sshape}, \texttt{JShape} and \texttt{Angle}) and on the pendulum. On the LASA shapes DEER and
LASER are about $30\times$ faster than the sequential solver in
fp32 and $4$ to $6\times$ in fp64. On the pendulum, LASER is $1.9\times$
faster in fp32 and $1.15\times$ in fp64; DEER is $1.7\times$ faster in fp32
and slower than the sequential solver in fp64. DEER has no fallback step on
the three LASA shapes, so these tasks do not distinguish it from LASER as
chain8z does.

\begin{table}[ht]
\centering
\caption{Training time on the original tasks (one NVIDIA B200): median over
seeds $0$ to $2$ of the time of $10{,}000$ steps, and the largest number of
fallback steps in any seed. The time of the sequential solver is
extrapolated from a $200$-step run. Bold: the shortest training time of
each row.}
\label{tab:elcd_lasa_speed}
\small
\begin{tabular}{llrrrrr}
\toprule
 & & \multicolumn{3}{c}{Training time (h) ($\downarrow$)} & \multicolumn{2}{c}{Fallback steps ($\downarrow$)} \\
\cmidrule(lr){3-5}\cmidrule(lr){6-7}
Task            & Precision & sequential & DEER         & LASER        & DEER & LASER \\
\midrule
\texttt{Sshape} & fp32      &      1.277 & \best{0.042} &        0.044 &    0 &     0 \\
\texttt{JShape} & fp32      &      1.251 & \best{0.040} &        0.045 &    0 &     0 \\
\texttt{Angle}  & fp32      &      1.255 & \best{0.040} &        0.042 &    0 &     0 \\
pendulum        & fp32      &      1.730 &        1.028 & \best{0.893} &  121 &     0 \\
\midrule
\texttt{Sshape} & fp64      &      1.283 & \best{0.215} &        0.254 &    0 &     0 \\
\texttt{JShape} & fp64      &      1.213 & \best{0.233} &        0.322 &    0 &     0 \\
\texttt{Angle}  & fp64      &      1.206 & \best{0.234} &        0.243 &    0 &     0 \\
pendulum        & fp64      &      1.718 &        1.813 & \best{1.495} &    3 &     0 \\
\bottomrule
\end{tabular}
\end{table}
\section{Details of the Bistable Lorenz Experiment}
\label{app:lorenz}

\paragraph{Setup.}
The system of \cref{subsec:beyond_global_stability} is discretized by explicit
Euler with $\Delta t = 0.01$ and solved in double precision over horizons of $N = 10^3$,
$10^4$ and $10^5$ steps, from the zero initial guess, the constant trajectory at the saddle. Its finite-time Lyapunov exponent \eqref{eq:finite_time_exponent} is $\lambda_h = +5.32$, against $-0.19$ to $-0.40$ along the solution. The first DEER step is
therefore of order $e^{\lambda_h T}$: at $N = 10^3$ the iterate reaches
$1.5\times 10^{23}$, and the quadratic term of the Lorenz system makes its
residual $1.3\times 10^{44}$ (\cref{fig:lorenz_bistable}C). The next step
is non-finite.
A solve has converged
when its residual $\max_n \lVert r_n\rVert_\infty$ is below $10^{-9}$. Every
solver is given the budget of $200$ iterations used for \cref{fig:lorenz_bistable}
($N = 10^3$); a baseline that has not converged by then is run again with
$2{,}000$, and ELK with $\sigma^2 = 10^4$ at $N = 10^5$, which needs more, with
$5{,}000$. Times are measured on one NVIDIA B200, as the median of ten solves
after a compilation run.

\paragraph{Solvers.}
DEER \citep{lim2024parallelizing} takes the full Newton step. Scale-ELK
\citep{gonzalez2024towards} multiplies every step Jacobian by
$1 - k$ for a constant $k$, which is $e^{-g\Delta t}$ with the rate $g = -\log(1-k)/\Delta t$ in the notation of
\cref{app:elcd_solvers}.
ELK \citep{gonzalez2024towards} takes a Levenberg--Marquardt step with damping parameter $1/\sigma^2$ and is run with a
constant $\sigma^2$. A smaller $\sigma^2$ gives a smaller trust region and more damping, and $\sigma^2 \to \infty$ recovers DEER. LASER uses \eqref{eq:laser_rule} with the safeguards of
\cref{app:laser_derivation}.

\begin{figure}[ht]
\centering
\includegraphics[width=\textwidth]{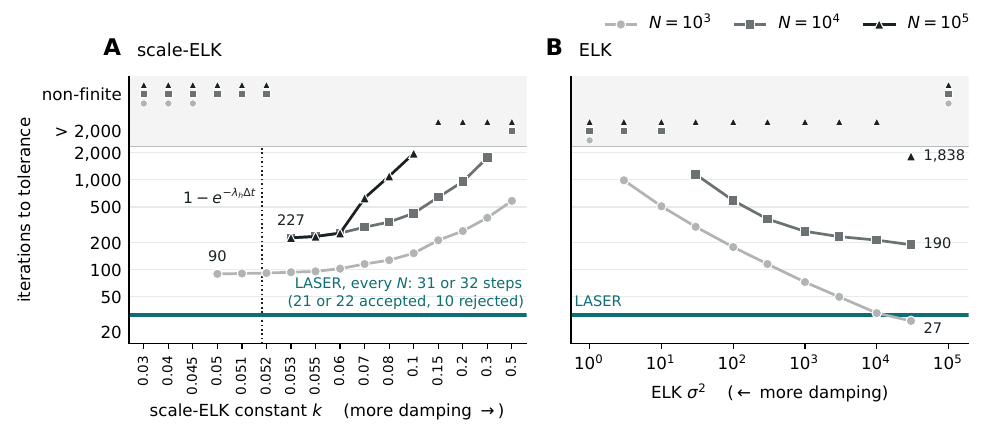}
\caption{Iterations to reach the tolerance on the bistable Lorenz problem
against the constant of each baseline, at three horizons. \textbf{A}:
scale-ELK; the tested values of $k$ are drawn equally spaced, and the dotted
line marks $k = 1 - e^{-\lambda_h\Delta t}$ for the initial guess.
\textbf{B}: ELK. Markers in the shaded band are runs that returned a
non-finite iterate or did not converge in $2{,}000$ iterations. Numbers give
the fewest iterations at each horizon. Teal line: LASER, counting its
rejected trial steps.}
\label{fig:lorenz_tuning}
\end{figure}

\begin{figure}[ht]
\centering
\includegraphics[width=\textwidth]{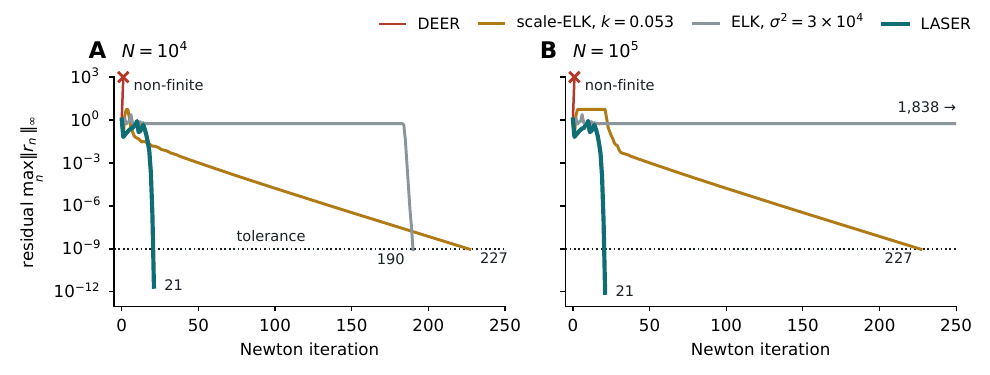}
\caption{Residual against iteration on the bistable Lorenz problem with the
best constants of \cref{tab:lorenz}. \textbf{A}: $N = 10^4$. \textbf{B}:
$N = 10^5$. Dotted line: the tolerance. Numbers: the iteration at which a
solver reaches it. The axis ends at $250$ iterations; ELK at $N = 10^5$
reaches the tolerance at iteration $1{,}838$. DEER's residual is non-finite
after its first step. LASER's $10$ rejected trial steps are not drawn.}
\label{fig:lorenz_residual}
\end{figure}

\paragraph{Tuning.}
We ran scale-ELK at $16$ values of $k$ from $0.03$ to $0.5$ and ELK at $11$
values of $\sigma^2$ from $1$ to $10^5$, at every horizon
(\cref{fig:lorenz_tuning}). \Cref{tab:lorenz} reports the constants of
\cref{fig:lorenz_bistable} ($k = 0.05$ and $\sigma^2 = 10^4$) and the best
ones found. Scale-ELK returns a non-finite iterate when $k$ is too small, at
$N \geq 10^4$ for every $k \leq 0.052$. This boundary is close to $k = 1 - e^{-\lambda_h\Delta t} = 0.0518$, above which the damped Jacobian product $(1-k)^N J_N\cdots J_1$ of the guess stops growing. Among the values
that converge, its iteration count increases with $k$, so the best constant
is the smallest that converges: $k = 0.05$ at $N = 10^3$ and $k = 0.053$ at
$N \geq 10^4$. ELK needs the fewest iterations at $\sigma^2 = 3\times 10^4$
at every horizon and returns a non-finite iterate at $\sigma^2 = 10^5$.
LASER has no constant to tune and is the fastest solver at every horizon, $1.3\times$, $4.1\times$ and $4.0\times$ faster in wall-clock time than the fastest baseline at $N = 10^3$, $10^4$ and $10^5$ (\cref{tab:lorenz}).
It is also $2.0\times$, $9.8\times$ and $28\times$ faster than the sequential solver.
\Cref{fig:lorenz_residual} shows the residual at every iteration for the best
constants at $N = 10^4$ and $10^5$.

\begin{table}[ht]
\centering
\caption{Iterations to reach the tolerance on the bistable Lorenz problem and
wall-clock time of the solve, for the constants of \cref{fig:lorenz_bistable}
and the best constants found, at $N = 10^3$, $10^4$ and $10^5$. LASER:
accepted iterations, with rejected trial steps in parentheses; its time
includes them. Sequential: the $N$ Euler steps one after another (no
iterations). nf: the iterate became non-finite, so the solve has no time.
ELK with $\sigma^2 = 10^4$ at $N = 10^5$ was given $5{,}000$ iterations, every
other solve at most $2{,}000$. Bold: the shortest time at each $N$.}
\label{tab:lorenz}
\small
\begin{tabular}{lrrrrrr}
\toprule
 & \multicolumn{3}{c}{Iterations ($\downarrow$)} & \multicolumn{3}{c}{Time (ms) ($\downarrow$)} \\
\cmidrule(lr){2-4}\cmidrule(lr){5-7}
Solver & $10^3$ & $10^4$ & $10^5$ & $10^3$ & $10^4$ & $10^5$ \\
\midrule
sequential                      & --      & --      & --          & 14.4 & 123  & 1{,}280     \\
DEER                            & \nf     & \nf     & \nf         & \nf  & \nf  & \nf         \\
scale-ELK, $k = 0.05$           & 90      & \nf     & \nf         & 9.3  & \nf  & \nf         \\
scale-ELK, $k = 0.053$          & 94      & 227     & 227         & 9.6  & 51.3 & 179         \\
ELK, $\sigma^2 = 10^4$          & 33      & 214     & 2{,}063     & 62.2 & 682  & 16{,}700    \\
ELK, $\sigma^2 = 3\times 10^4$  & 27      & 190     & 1{,}838     & 51.0 & 607  & 15{,}000    \\
LASER                           & 22 (10) & 21 (10) & 21 (10)     & \best{7.3} & \best{12.6} & \best{45.2} \\
\bottomrule
\end{tabular}
\end{table}

\section{Supplementary Experiments}
\label{app:supplementary_experiments}

We complement the experiments in \cref{sec:experiments} with three settings:
a fixed contractive reservoir, a nonlinear state-space model whose
contractivity is enforced throughout training, and robotic systems stabilized
by feedback. Each subsection presents the results together with the associated
model, solver, and training details.

\subsection{GPU Acceleration of Reservoir Computing}
\label{subsec:gpu_scaling}

By \cref{thm:nonlinear_jacobi}, Jacobi iteration reaches precision $\epsilon$
in a number of iterations independent of $N$; each iteration is
embarrassingly parallel across time steps, with no inter-step communication
and no Jacobian storage. Parallel-scan methods like DEER
\citep{lim2024parallelizing} and quasi-DEER \citep{gonzalez2024towards} take
fewer but more expensive iterations: each Newton step incurs an
$O(\log N)$ parallel-scan depth and stores Jacobians at
$O(ND^2)$ memory for Full-DEER ($O(ND)$ for quasi-DEER).

\begin{figure}[!htb]
    \centering
    \includegraphics[width=\linewidth]{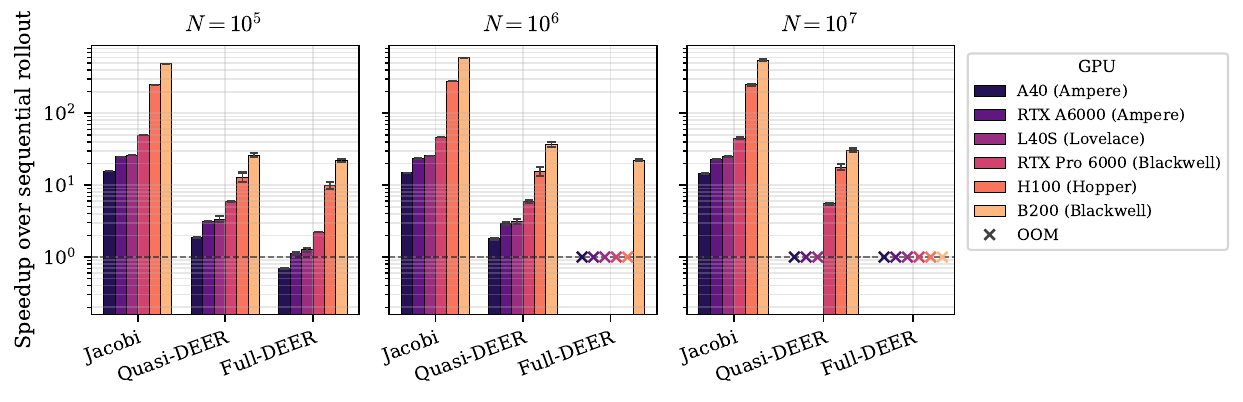}
    \caption{Wall-clock speedup over sequential rollout for three parallel-in-time solvers ({Jacobi}, {quasi-DEER}, {Full-DEER}) across six GPU classes (bar colors), with sequence length increasing left to right ($N{=}10^5$, $10^6$, $10^7$); $\times$ marks indicate out-of-memory, and all solvers run to the same stopping tolerance. Speedups grow with both sequence length and GPU generation. On these dense-weight dynamics Jacobi is competitive with the Newton-based methods at every $N$ while storing no Jacobians; Full-DEER runs out of memory at large $N$, quasi-DEER at $N{=}10^7$ on 48\,GB GPUs.
See \cref{tab:multigpu-jacobi} for multi-GPU scaling on the same dynamics.}
    \label{fig:singlegpu-jacobi}
\end{figure}

Wall-clock time, however, is not determined by iteration count alone. For
sufficiently long sequences, even an embarrassingly parallel iteration
saturates the compute units of a single GPU, at which point the per-iteration
cost grows linearly in $N$. \cref{fig:singlegpu-jacobi} reports the resulting
speedups over sequential rollout, with all solvers run to the same stopping
tolerance (\cref{app:gpu_scaling_setup}): newer GPUs deliver larger speedups
for all three solvers, Full-DEER runs out of memory at large $N$, and Jacobi
continues to scale to $N = 10^7$.

We evaluate on a simple contractive recurrent system, representative of the
fixed-reservoir dynamics used in reservoir computing and echo-state networks,
where a nonlinear recurrent system is driven by an input sequence and only a
downstream readout is typically trained
\citep{jaeger2001echo,lukosevicius2009reservoir,lukosevicius2012practical,
tanaka2019recent,yan2024emerging}. Concretely, we consider the non-autonomous
contractive RNN
\begin{equation}\label{eq:contractive_rnn_experiment}
\dot{x} = -x + W \tanh(x) + c(t),
\end{equation}
discretized with explicit Euler at step size $h = 1$,
\begin{equation}\label{eq:contractive_rnn_discrete}
x_{n+1} = W \tanh(x_n) + c_n, \qquad n = 0, \dots, N-1,
\end{equation}
with $W \in \mathbb{R}^{D\times D}$ rescaled to have operator norm $\rho<1$
so that the hypotheses of \cref{thm:nonlinear_jacobi} are met. We report
results at $D=64$, $\rho=0.6$; full setup in \cref{app:gpu_scaling_setup}.

Multi-GPU partitioning is also cheap: each iteration is local except for a single boundary exchange between adjacent devices. \cref{tab:multigpu-jacobi} reports the resulting scaling. Scaling improves with sequence length: at $N = 10^7$, going from one to eight GPUs raises the speedup from $548\times$ to $3{,}209\times$ (a factor of $5.9$, close to the ideal $8$), while at $N = 10^6$ the gain saturates near four GPUs (a factor of $2.5$ at eight). At $N = 10^5$ the per-device workload no longer saturates a B200 and inter-device latency dominates, so multi-GPU is slower than single-GPU.

\begin{table}[htbp]
    \centering
        \caption{Wall-clock speedup of Jacobi iteration over sequential rollout as the number of GPUs increases (rows) and as sequence length grows (columns);
  $D{=}64$, $\rho{=}0.6$, fp64, mean $\pm$ std over 5 seeds. Scaling approaches linear as sequence length grows, while short sequences are slower on multiple GPUs because inter-device latency dominates. Bold: the highest speedup at each $N$.}
    \begin{tabular}{l r@{\,$\pm$\,}l r@{\,$\pm$\,}l r@{\,$\pm$\,}l}
      \toprule
      \multirow{2}{*}{GPUs} & \multicolumn{6}{c}{Wall-clock speedup ($\uparrow$)} \\
      \cmidrule(lr){2-7}
       & \multicolumn{2}{c}{$N{=}10^5$} & \multicolumn{2}{c}{$N{=}10^6$} & \multicolumn{2}{c}{$N{=}10^7$} \\
      \midrule
      $1\times$ B200 & $\mathbf{492.7}$ & $0.2$  & $591.0$           & $0.1$  & $547.6$           & $13.6$ \\
      $2\times$ B200 & $419.3$          & $0.7$  & $1{,}003.9$          & $0.6$  & $1{,}058.1$          & $25.5$ \\
      $4\times$ B200 & $342.3$          & $2.9$  & $1{,}428.9$          & $1.8$  & $2{,}053.2$          & $49.3$ \\
      $8\times$ B200 & $168.4$          & $5.9$  & $\mathbf{1{,}457.7}$ & $21.7$ & $\mathbf{3{,}209.1}$ & $76.7$ \\
      \bottomrule
    \end{tabular}

  \label{tab:multigpu-jacobi}
\end{table}

\subsubsection{Experimental Protocol}
\label{app:gpu_scaling_setup}

We use the contractive RNN
\eqref{eq:contractive_rnn_experiment}--\eqref{eq:contractive_rnn_discrete}
with $D=64$ and $\rho=0.6$ for both the single- and multi-GPU experiments.

\paragraph{Weight matrix.}
$W \in \mathbb{R}^{D \times D}$ is constructed to have operator norm exactly
$\rho$: we draw a matrix with i.i.d.\ $\mathcal{N}(0,1)$ entries, compute its
singular value decomposition $U \Sigma V^\top$, and set $W = \rho\, U
V^\top$, so that every singular value of $W$ equals $\rho$. Since $\tanh$ is
$1$-Lipschitz, the resulting discrete map $x_{n+1} = W\tanh(x_n) + c_n$ is
globally contractive with rate $\rho < 1$, satisfying the hypotheses of
\cref{thm:nonlinear_jacobi}. For results in \cref{subsec:gpu_scaling},
$D{=}64$, $\rho{=}0.6$.

\paragraph{Inputs and initialization.}
The inputs $c_n$ and the initial state $x_0$ are drawn i.i.d.\ from
$\mathcal{N}(0, I_D)$, independently for each seed. Jacobi starts from a
random trajectory guess $\mathbf{s}^{(0)}\in\mathbb{R}^{ND}$ with
i.i.d.\ standard normal entries, and Full-DEER and quasi-DEER from zeros.

\paragraph{Solver settings.}
All arithmetic is in fp64, and all three solvers are run to the same stopping
criterion, the mixed absolute/relative tolerance test of
\citet{gonzalez2024towards}: iteration stops when
$\max_{n,i}\bigl(|\Delta s_{n,i}| - r_{\mathrm{tol}}\,|s_{n,i}|\bigr) <
\tau_{\mathrm{tol}}$ with $\tau_{\mathrm{tol}} = 10^{-7}$ and
$r_{\mathrm{tol}} = 10^{-4}$, where $\Delta\mathbf{s}$ is the most recent
update. For Jacobi the update equals the negative residual, so this criterion
is a relative residual tolerance. Full-DEER and quasi-DEER run as
early-stopping while-loops with an iteration cap of $2{,}000$, which is never
reached. Jacobi wall-clock time is measured with a fixed-length scan of $120$
iterations and rescaled by (iterations to tolerance)$/120$, which is
equivalent to a scan of exactly the required length; we use this scan-based
measurement because a while-loop inside a sharded multi-GPU program cannot
overlap the boundary exchange with computation, and the rescaling keeps the
methodology identical across single- and multi-GPU runs. At this
tolerance the measured iteration counts are essentially independent of $N$
across $N = 10^3$ to $10^7$: $6$ for Full-DEER, $86$--$106$ for quasi-DEER,
and $20$--$22$ for Jacobi under the criterion above ($22$--$23$ for the
scan-based Jacobi runner, which stops on the stricter condition that the
error to the sequential ground-truth trajectory falls below
$\tau_{\mathrm{tol}}$).

\paragraph{Hardware and timing.}
Single-GPU experiments (\cref{fig:singlegpu-jacobi}) sweep
$N \in \{10^5, 10^6, 10^7\}$ across six GPU classes: A40, RTX A6000,
L40S, RTX Pro 6000, H100, and B200. Multi-GPU experiments
(\cref{tab:multigpu-jacobi}) use $\{1,2,4,8\}\times$ B200. Each reported
wall-clock time is the median of $3$ timed runs, taken after one untimed run
that triggers JIT compilation; results are aggregated over $5$ seeds. The
sequential baseline is a JIT-compiled scan rollout timed with the same
protocol on a single GPU of the same type. The out-of-memory marks in
\cref{fig:singlegpu-jacobi} arise as follows: Full-DEER exceeds memory for
$N \ge 3\times10^5$ on the 48\,GB GPUs (A40, RTX A6000, L40S), for $N \ge
10^6$ on H100 and RTX Pro 6000, and for $N \ge 3\times10^6$ on B200;
quasi-DEER exceeds memory at $N = 10^7$ on the 48\,GB GPUs.

\FloatBarrier

\subsection{Parallel Training of Contractive State-Space Models}
\label{subsec:contracting_ssm}

We test whether parallel-in-time solvers accelerate \textit{training} a
nonlinear sequence model end-to-end. We consider a continuous-time, diagonal SSM cell similar to
\citet{farsang2025scaling}, modified so that contractivity is enforced
\textit{globally} rather than locally, satisfying the hypotheses of
\cref{thm:stable_pl}. Each layer evolves a hidden state
$h(t) \in \mathbb{R}^D$ under input $u_n$:
\begin{equation}
\label{eq:contracting_ssm_cell}
\footnotesize
\dot h
= -\gamma_\theta(u_n)\odot h
+ A_\theta(u_n)\odot \tanh(h)
+ b_\theta(u_n).
\end{equation}
Here $\gamma_\theta,\ A_\theta \in \mathbb{R}^D$ are diagonal vectors produced by shallow MLPs with sigmoid heads constraining $A_\theta \in [-\alpha_{\max}, -\alpha_{\min}]^D$ and
$\gamma_\theta \in [\gamma_{\min}, \gamma_{\max}]^D$ with $\gamma_{\min} > 0$,
and $b_\theta$ is an input-dependent forcing. By construction, the
explicit-Euler propagator is a strict contraction with worst-case rate
$\rho \le 0.99$ at our defaults, independently of the trained weights. Cells
are stacked into an $L$-layer pre-norm residual model; full derivation,
parametrization, and training details are in
\cref{app:contracting_ssm_setup}.

\begin{figure}[!tb]
    \centering
    \includegraphics[width=0.56\textwidth]{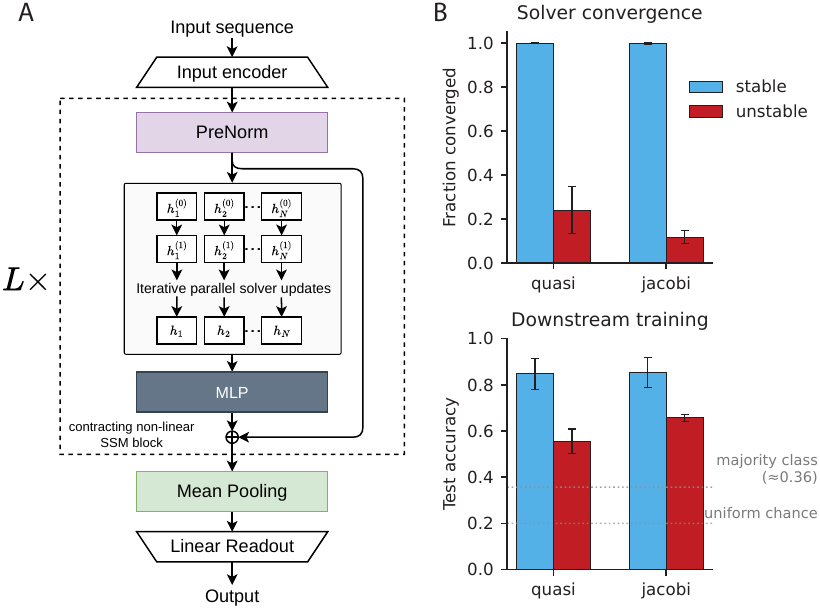}
    \caption{\textbf{A}: contracting nonlinear SSM architecture. The input sequence is first passed through an input encoder, followed by $L$ contracting SSM blocks. Each block runs a pre-norm followed by the cell ODE $\dot h = -\gamma\odot h + A\odot\tanh(h) + b$ solved by a parallel-in-time solver and an MLP. A mean-pooled linear readout produces the output. \textbf{B}: ablation in which the contractivity constraint ($\gamma_\theta$ head) on the nonlinear SSM cell is either enforced (blue) or removed (red). Without the contractivity constraint, both solvers (quasi-DEER and Jacobi) fail to converge and downstream accuracy collapses.}
    \label{fig:ssm_exp}
\end{figure}

We test on EigenWorms \citep{yemini2013database}, a 5-class \textit{C.\ elegans} genotype-classification benchmark with $N = 17{,}984$ time steps. \cref{fig:ssm_exp}B shows that the contractivity constraint is necessary: with $\gamma_\theta$ removed, both Jacobi and quasi-DEER fail to converge and downstream accuracy collapses.\footnote{Accuracy does not fall all the way to chance because, even when the
parallel solver fails to find the cell's fixed point, training and
evaluation both use the same partially converged solver iterate as
the effective forward map; the network learns to make that perturbed
map informative for the labels.} This observed failure is consistent with the conditioning picture of \cref{thm:unstable_pl}. Without the leak term the cell admits no uniform contraction rate (\cref{app:contracting_ssm_setup}); applying the theorem would additionally require the growth bounds \eqref{eq:unstable_transition_bounds}. With contractivity enforced, classification accuracy is roughly flat ($83$--$85\%$) across a $20\times$ range of $\gamma_{\min}$, while the Jacobi speedup grows monotonically from $4\times$ to $36\times$ (\cref{tab:eigenworms_gamma_min}). The speedup growth matches \cref{thm:nonlinear_jacobi}, since tighter contractivity gives a smaller $\rho$ and so fewer iterations to fixed precision.

\begin{table}[!htb]
  \centering
  \caption{EigenWorms classification with the contracting nonlinear SSM ($L{=}4$, $D{=}32$). Mean $\pm$ std over $n{=}5$ seeds. We sweep the contraction floor $\gamma_{\min}$ (rows) from $10^{-2}$ to $0.2$ and report test accuracy (averaged over the three solvers) and the speedups of Jacobi and quasi-DEER over the sequential baseline. Test accuracy is roughly flat across this range, while Jacobi's speedup grows monotonically from $4\times$ to $36\times$, matching \cref{thm:nonlinear_jacobi}, since tighter contractivity gives a smaller $\rho$ and so fewer iterations to fixed precision.}
  \label{tab:eigenworms_gamma_min}
  \small
  \begin{tabular}{c r@{\,$\pm$\,}l r@{\,$\pm$\,}l r@{\,$\pm$\,}l r@{\,$\pm$\,}l r@{\,$\pm$\,}l r@{\,$\pm$\,}l}
    \toprule
    & \multicolumn{2}{c}{} & \multicolumn{6}{c}{Wall time per epoch (s) ($\downarrow$)} & \multicolumn{4}{c}{Speedup vs.\ sequential ($\uparrow$)} \\
    \cmidrule(lr){4-9} \cmidrule(lr){10-13}
    $\gamma_{\min}$ & \multicolumn{2}{c}{Test acc.\ (\%) ($\uparrow$)} & \multicolumn{2}{c}{sequential} & \multicolumn{2}{c}{quasi-DEER} & \multicolumn{2}{c}{Jacobi} & \multicolumn{2}{c}{quasi-DEER} & \multicolumn{2}{c}{Jacobi} \\
    \midrule
    0.01 & 84.8 & 5.2 & 51.2 & 5.9 & 0.56 & 0.04 & 12.12 & 1.02 & 91$\times$  & 8.7  & 4.2$\times$  & 0.4 \\
    0.02 & 85.4 & 6.8 & 45.8 & 1.5 & 0.52 & 0.03 &  7.83 & 0.38 & 89$\times$  & 6.0  & 5.9$\times$  & 0.3 \\
    0.05 & 85.0 & 6.6 & 49.5 & 3.6 & 0.46 & 0.02 &  4.06 & 0.07 & 108$\times$ & 9.2  & 12.2$\times$ & 1.0 \\
    0.10 & 84.8 & 5.5 & 50.2 & 6.0 & 0.42 & 0.02 &  2.25 & 0.06 & 121$\times$ & 17.2 & 22.3$\times$ & 3.1 \\
    0.20 & 83.1 & 8.2 & 45.0 & 1.0 & 0.39 & 0.01 &  1.25 & 0.02 & 117$\times$ & 4.2  & 36.0$\times$ & 1.0 \\
    \bottomrule
\end{tabular}
\end{table}

Quasi-DEER is fastest in absolute terms on this task because the cell's
state Jacobian is diagonal by construction
(\cref{app:contracting_ssm_setup}), so its diagonal Jacobian is exact and
the method collapses to Full-DEER's Newton-type convergence at
$O(ND)$ rather than $O(ND^2)$ memory. This also explains
the reversed ordering relative to \cref{subsec:gpu_scaling}: there the
recurrent weights are dense, the diagonal approximation is inexact, and
Jacobi's matrix-free profile becomes the relevant alternative.

All solvers stop at residual tolerance $10^{-4}$ (iteration caps $200$ for
quasi-DEER, $1{,}000$ for Jacobi) and solve the same discrete system; their test
accuracies coincide in $23$ of the $25$ ($\gamma_{\min}$, seed) pairs. The
sequential baseline uses the same parallel backward pass as the other two, so
the speedups reflect the forward solve. They are ratios of the wall time of
the final epoch (training and validation), paired by seed. Full
hyperparameters are in \cref{tab:contracting_ssm_hparams}.

\subsubsection{Architecture and Training Details}
\label{app:contracting_ssm_setup}

The EigenWorms experiments use the following cell parametrization,
initialization, residual-block architecture, and training protocol.

\begin{table}[!tb]
  \centering
  \caption{Hyperparameter defaults for the contracting-SSM EigenWorms
    experiments. All entries are shared across the $\gamma_{\min}$ sweep of
    \cref{tab:eigenworms_gamma_min}; only $\gamma_{\min}$ varies across
    rows.}
  \label{tab:contracting_ssm_hparams}
  \small
  \begin{tabular}{lll}
    \toprule
    Group & Hyperparameter & Value \\
    \midrule
    Architecture & layers $L$                              & $4$ \\
                 & hidden dim $D$                          & $32$ \\
                 & MLP backbone width $H$                  & $32$ \\
                 & FFN expansion ratio $r$                 & $2$ \\
    \midrule
    Cell         & $A_\theta$ parametrization              & sigmoid, $A_\theta\in[-\alpha_{\max},0]$ \\
                 & $\gamma_\theta$ parametrization         & sigmoid, $\gamma_\theta\in[\gamma_{\min},\gamma_{\max}]$ \\
                 & $\alpha_{\max}$ / $\alpha_{\min}$       & $1.5\,/\,0$ \\
                 & $\gamma_{\max}$                         & $0.4$ \\
                 & $\gamma_{\min}$                         & $\{0.01,0.02,0.05,0.10,0.20\}$ \\
                 & forcing                                 & $\tanh\bigl(\mathrm{MLP}_2\bigr)$ \\
    \midrule
    Init         & weights                                 & Xavier-normal \\
                 & $A$-head bias $b^{(A)}_2$               & $\mathcal U(-2,2)$ \\
                 & $\gamma$-head bias $b^{(\gamma)}_2$     & $\mathcal U(-2,2)$ \\
                 & other biases, LN scale/shift            & $0,\,1,\,0$ \\
    \midrule
    Solver       & discretization                          & explicit Euler, $\Delta t=1$ \\
                 & residual tolerance                      & $10^{-4}$ \\
                 & max iters (quasi-DEER / Jacobi)         & $200\,/\,1{,}000$ \\
    \midrule
    Optimizer    & algorithm                               & AdamW \\
                 & peak LR $\eta_{\max}$                   & $3\times 10^{-4}$ \\
                 & schedule                                & warmup--cosine, warmup $=\min(500,T_{\mathrm{steps}}/4)$ \\
                 & weight decay                            & $10^{-4}$ \\
                 & gradient clip (global norm)             & $1.0$ \\
                 & batch size                              & $8$ \\
                 & epochs / patience                       & $60\,/\,30$ \\
    \midrule
    Hardware     & device                                  & $1\times$ NVIDIA B200 \\
                 & precision                               & fp32 \\
    \bottomrule
  \end{tabular}
\end{table}

\paragraph{State Jacobian and contraction rate.}
The cell \eqref{eq:contracting_ssm_cell} has diagonal state Jacobian
\[
\frac{\partial \dot h}{\partial h}
=
-\operatorname{diag}\bigl(\gamma_\theta(u_n)\bigr)
+\operatorname{diag}\!\bigl(A_\theta(u_n)\odot\operatorname{sech}^2(h)\bigr),
\]
with entries in $[-(\gamma_{\max}+\alpha_{\max}),\,-\gamma_{\min}]$ uniformly
in $h, u_n$. For explicit Euler with step $\Delta t$ satisfying
$\Delta t(\gamma_{\max}+\alpha_{\max}) < 2$, every diagonal entry of the
one-step propagator lies in
$[1 - \Delta t(\gamma_{\max}+\alpha_{\max}),\,1 - \Delta t\gamma_{\min}]$,
giving the contraction rate
\[
\rho \;\le\; \max\bigl\{\,1 - \Delta t\,\gamma_{\min},\;
\lvert 1 - \Delta t(\gamma_{\max}+\alpha_{\max})\rvert\,\bigr\}.
\]
At our defaults $(\Delta t, \alpha_{\max}, \gamma_{\max}, \gamma_{\min})
= (1, 1.5, 0.4, 10^{-2})$, this evaluates to $\rho \le 0.99$.

\paragraph{Why the leak term is essential.}
Without it, $\operatorname{sech}^2(h)$ vanishes in saturation and the
discrete propagator approaches the identity. The simpler cell
$\dot h = A_\theta(u_n)\odot\tanh(h) + b_\theta(u_n)$ therefore admits no
uniform contraction rate, and so does not satisfy the hypotheses of
\cref{thm:nonlinear_jacobi}.

\paragraph{Layer stacking.}
We stack $L$ such cells as pre-norm residual blocks using the residual-block layout of
Transformers and Mamba \citep{vaswani2017attention, gu2023mamba}, with a
two-layer MLP encoder and a mean-pooled linear head.

\paragraph{Parametrization of the contracting dynamics.} The diagonal vectors $A_\theta(u)$ and $\gamma_\theta(u)$ in \eqref{eq:contracting_ssm_cell} share a single hidden layer $\mathrm{pre}(u)=\tanh(W^{(g)}_1 u + b^{(g)}_1)\in\mathbb R^H$ with $H=D$, and split into two independent sigmoid heads producing $A_\theta\in [-\alpha_{\max},-\alpha_{\min}]^D$ and $\gamma_\theta\in[\gamma_{\min}, \gamma_{\max}]^D$. Both heads modulate the same diagonal Jacobian $\partial\dot h/\partial h$, so coupling them through one feature stage halves the head parameter count without observable loss in accuracy. The forcing $b_\theta(u)=\tanh(\mathrm{MLP}_2(u))\in(-1,1)^D$ uses an independent two-layer MLP, since it enters the dynamics additively rather than multiplicatively.

\paragraph{Initialization.}
All weight matrices are Xavier-normal. We set
$b^{(A)}_2, b^{(\gamma)}_2 \sim \mathcal{U}(-2, 2)$, which spreads the initial
$|A_{ii}(0)|$ and $\gamma_i(0)$ across most of their respective ranges.
Other biases are zero; LayerNorm is initialized to scale $1$, shift $0$.

\paragraph{Residual block.} Each of the $L$ blocks ($\ell=1,\dots,L$ indexing layers throughout this appendix) is a pre-norm residual block with the ODE solve in the residual branch:
\[
\begin{aligned}
z_t^{(\ell)} &= \mathrm{LN}(h_t^{(\ell)}),\qquad
\bar h_t^{(\ell)} = \mathrm{ODESolve}(z_{1:T}^{(\ell)};\theta^{(\ell)})_t,\\
h_t^{(\ell+1)} &= h_t^{(\ell)} + W^{\mathrm{ffn}}_2\,
   \mathrm{GELU}(W^{\mathrm{ffn}}_1\bar h_t^{(\ell)}+b_1) + b_2,
\end{aligned}
\]
with FFN expansion $r=2$ and LN $\varepsilon=10^{-5}$. The cell consumes the post-LN signal $z_t$ as its input $u_t$, keeping $u$ on a controlled scale throughout depth. The encoder $\mathrm{enc}(x_t)=W^{\mathrm{enc}}_2\tanh(W^{\mathrm{enc}}_1 x_t+b_1)+b_2$ lifts $x_t\in\mathbb R^{n_{\mathrm{inp}}}$ to the residual stream; the readout mean-pools the final layer over time and applies a linear classifier.

\paragraph{Training.} Cross-entropy with AdamW \citep{loshchilov2017decoupled}, weight decay $10^{-4}$, peak LR $3\times10^{-4}$ on a warmup--cosine schedule (warmup $=\min(500,T_{\mathrm{steps}}/4)$), global gradient clipping at $1.0$, batch size $8$, $60$ epochs. The backward pass is implemented via a parallel scan on the implicit-adjoint equation. We use the EigenWorms split in \citet{morrill2021neural}; channels are z-scored using train-set statistics. All runs use a single NVIDIA B200 in fp32. Hyperparameters are summarized in \cref{tab:contracting_ssm_hparams}; only $\gamma_{\min}$ varies across the rows of \cref{tab:eigenworms_gamma_min}.
\FloatBarrier

\subsection{Parallel-in-Time Robotic Control and Simulation}
\label{subsec:robotic_control}
\label{app:robotic_control}

\paragraph{Setup.}
We study trajectory tracking for a planar two-link manipulator, a nonlinear
robotic system whose unforced dynamics are the classical double pendulum.
In this regime, the dynamics are not uniformly contractive: the system has
multiple gravity equilibria and can be chaotic at sufficiently high energy
\citep{shinbrot1992chaos}. Thus, without feedback, the residual merit
functional \eqref{eq:L2_merit_functional} need not admit a
$T$-independent PL constant. The plant has state $x=(q,\dot q)\in\mathbb{R}^4$ and dynamics
\[
M(q)\ddot q + C(q,\dot q)\dot q + G(q) + b\dot q = u,
\]
where $M(q)\succ0$ is the inertia matrix, $C(q,\dot q)\dot q$ contains
Coriolis and centrifugal terms, $G(q)$ is the gravity torque, and $b>0$
is joint friction.

\paragraph{Neural optimal controller.}
We evaluate parallel trajectory solvers in the stabilizing-feedback regime. A
weak gravity-compensated PD controller serves as a baseline stabilizer, and a
neural residual controller supplies the remaining torque,
$u(t,x) = u_{\rm PD}(t,x) + \pi_\theta\bigl(x(t), q_{\rm ref}(t), \dot q_{\rm ref}(t)\bigr)$.

For bounded reference trajectories, the PD-stabilized system is locally
incrementally exponentially stable around the tracking trajectory
\citep{lohmiller1998contraction,FB-CTDS}; hence the corresponding residual
minimization problem is locally well-conditioned in the sense of
\cref{thm:stable_pl}. Details of the controller, objective, and
contractivity argument are given in \cref{app:neural_robot_controller}.

We compare a memoryless MLP residual controller against a recurrent controller
whose hidden state evolves according to the contractive nonlinear SSM cell of
\cref{subsec:contracting_ssm}; the recurrent controller can use trajectory
history to compensate for effects not identifiable from the instantaneous
state alone. All three learned residuals cut tracking RMSE by $5$--$6\times$
over the weak PD baseline (from $0.58$ to ${\sim}0.10$), and the 2.3k-parameter
SSM outperforms the 2.7k MLP while trailing the 17.9k MLP by $0.012$. Parallel
training accelerates the full differentiable training step (forward
simulation, implicit-adjoint backward pass, and optimizer update) by
$14$--$28\times$ with Euler-DEER and $50$--$74\times$ with DEER-exp
(\cref{app:deer_exp}) across the three controllers, at stopping tolerance
$10^{-5}$ with a cap of $50$ Newton iterations (converged runs use $6$--$32$),
each compared against the sequential integrator of the same discretization.
Across five seeds, the contractive SSM controller trains and solves reliably
in every run, with the DEER-exp iteration count constant at seven, whereas
the MLP controllers are seed sensitive: one large-MLP and three small-MLP
seeds either diverge at initialization or drive the closed loop past the
solver's iteration cap. Full numbers are in \cref{tab:controllers}; training
details are in \cref{app:neural_robot_controller}.

\begin{figure}[!htbp]
    \centering
    \includegraphics[width=\linewidth]{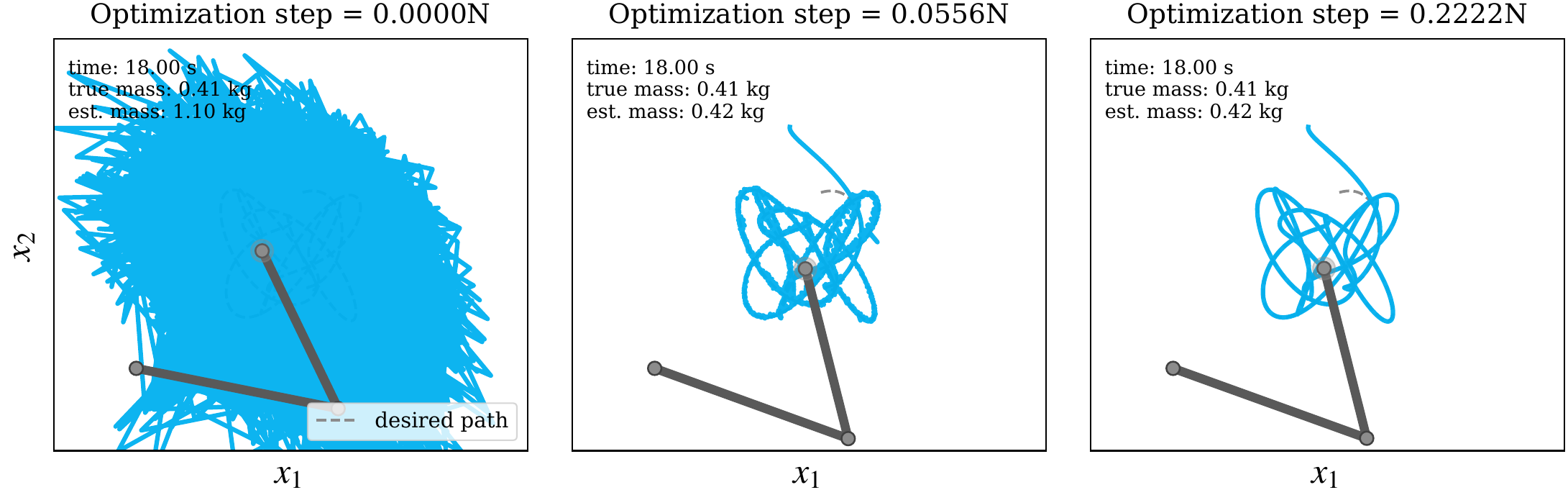}
    \caption{
    Parallel-in-time Jacobi rollouts for the Slotine--Li adaptive controller \citep{slotine1987adaptive} at increasing progress fractions $k/N$, with $N = 9{,}000$ temporal integration points.
    From left to right, the rollout trajectory (blue) converges to the reference path (dashed gray), while the terminal robot configuration and adaptive payload-mass estimate improve.
    All panels share workspace coordinates $(x_1,x_2)$.
    }
    \label{fig:slotine-li-fixedpoint-rollout}
\end{figure}

\begin{table}[!htb]
\centering
\caption{
Neural controller training on a two-link arm tracking a Lissajous reference: $k_p=3$,
$k_d=0.6$, $dt=10^{-2}$, $T=10$\,s, $N=1{,}000$, $1{,}200$ AdamW epochs on a single B200.
Mean $\pm$ std over the converged seeds out of $5$ (SSM $5/5$, MLP large $4/5$, MLP small $2/5$; the same seeds fail for both solvers); failed seeds diverge at initialization or exceed the Newton-iteration cap. Final RMSE is for the DEER-exp-trained controllers. Each learned residual cuts tracking error by $5$--$6\times$ over the PD baseline, the SSM matches the MLPs at the smallest parameter count and is the only controller that converges for every seed, and parallel training accelerates all three controllers by $14$--$74\times$.}
\label{tab:controllers}
\begin{adjustbox}{max width=\linewidth}
\begin{tabular}{l@{\hspace{0.1em}}c@{\hspace{0.35em}}c@{\hspace{0.35em}}c}
\toprule
Controller & Final RMSE ($\downarrow$) & Speedup (DEER-exp) ($\uparrow$) & Speedup (Euler-DEER) ($\uparrow$) \\
\midrule
PD only                   & 0.584 & --            & --           \\
\midrule
MLP large (17.9k params)  & 0.096\,$\pm$\,0.001 & $66.6\times$\,$\pm$\,20.6  & $13.6\times$\,$\pm$\,1.8 \\
MLP small (2.7k params)   & 0.117\,$\pm$\,0.001 & $73.5\times$\,$\pm$\,20.6  & $19.8\times$\,$\pm$\,7.3 \\
SSM (2.3k params)         & 0.108\,$\pm$\,0.001 & $50.4\times$\,$\pm$\,0.8   & $28.1\times$\,$\pm$\,2.5 \\
\bottomrule
\end{tabular}
\end{adjustbox}
\end{table}
\paragraph{Adaptive controller (online gradient descent).}
Finally, we evaluate parallel-in-time rollouts on a two-link manipulator with an unknown payload under an adaptive controller, where the payload parameter is updated online using a
Slotine--Li-style gradient rule~\citep{slotine1987adaptive}. This setting is not globally contractive, but
the Lyapunov-stable closed-loop dynamics become locally contractive near the
limiting trajectory under standard hyperbolicity assumptions.
\cref{fig:slotine-li-fixedpoint-rollout} shows Jacobi rollouts of the
closed-loop system with $N = 9{,}000$ integration points: as the iteration
proceeds, the rollout converges to the reference path while the online
payload-mass estimate is refined, and after about $0.2N$ sweeps it coincides
with the sequential rollout. Full details are given in
\cref{app:adaptive_robot}.

\FloatBarrier
\subsubsection{Neural Controller Details}
\label{app:neural_robot_controller}

The two-link arm obeys
\[
M(q)\ddot q + C(q,\dot q)\dot q + G(q) + b\dot q = u.
\]
We use the gravity-compensated, mass-scaled PD baseline
\[
u_{\rm PD}(t,x)
=
G(q)
+
M(q)\Bigl[
-K_p\bigl(q-q_{\rm ref}(t)\bigr)
-
K_d\bigl(\dot q-\dot q_{\rm ref}(t)\bigr)
\Bigr].
\]
Writing $\tilde q=q-q_{\rm ref}$ gives
\[
\ddot{\tilde q}
=
-K_p\tilde q
-
K_d\dot{\tilde q}
-
M(q)^{-1}\bigl[C(q,\dot q)\dot q+b\dot q\bigr].
\]
For bounded reference trajectories, the leading terms define a damped
oscillator and the remaining velocity-product terms are locally bounded
perturbations. Hence, for $K_p,K_d\succ0$, the closed loop is locally
incrementally exponentially stable around the reference trajectory
\citep{lohmiller1998contraction,FB-CTDS}. The weak PD gains used in the
experiments stabilize the rollout but intentionally leave substantial tracking
error, allowing the learned residual controller to improve performance.

The learned controller is
\[
u(t,x)
=
u_{\rm PD}(t,x)
+
\pi_\theta\bigl(x(t),q_{\rm ref}(t),\dot q_{\rm ref}(t)\bigr),
\]
and is trained to minimize
\[
\mathcal J(\theta)
=
\int_0^T \|q(t)-q_{\rm ref}(t)\|_2^2\,dt
+
\alpha\int_0^T \|\pi_\theta(t)\|_2^2\,dt .
\]
We consider both memoryless MLP policies and recurrent policies. In the
recurrent case, a hidden state evolves according to the contractive nonlinear
SSM cell of \cref{subsec:contracting_ssm}, driven by
$(x,q_{\rm ref},\dot q_{\rm ref})$, and the torque is produced by a small MLP
readout. All parallel speedups are measured against the corresponding
sequential solver; for example, DEER-exp is compared against a sequential
exponential integrator.

\subsubsection{Adaptive Controller Details}
\label{app:adaptive_robot}

For the adaptive experiment, suppose the gravity term depends on an unknown
payload parameter $\theta$ and the robot dynamics are linearly parameterized:
\[
M(q)\ddot q_r + C(q,\dot q)\dot q_r + G(q,\theta)
=
Y(q,\dot q,\dot q_r,\ddot q_r)\theta .
\]
Given a desired trajectory $q_d(t)$, define
\[
\tilde q=q-q_d,\qquad
\dot q_r=\dot q_d-\Lambda\tilde q,\qquad
s=\dot q-\dot q_r,
\]
with $\Lambda\succ0$. The Slotine--Li controller is
\[
\tau
=
Y(q,\dot q,\dot q_r,\ddot q_r)\hat\theta
-
K_Ds,
\qquad
\dot{\hat\theta}
=
-\Gamma Y(q,\dot q,\dot q_r,\ddot q_r)^\top s,
\]
where $K_D\succ0$ and $\Gamma\succ0$. The parameter update is an online
gradient-style rule driven by the instantaneous tracking error $s$.

Let
\[
\tilde\theta=\hat\theta-\theta,\qquad
V=
\frac12s^\top M(q)s
+
\frac12\tilde\theta^\top\Gamma^{-1}\tilde\theta .
\]
Using the standard identity that $\dot M(q)-2C(q,\dot q)$ is skew-symmetric,
the closed-loop derivative satisfies
\[
\dot V=-s^\top K_Ds\le0.
\]
Thus the adaptive controller yields a nonincreasing Lyapunov function. Under
persistent excitation, the parameter estimate converges and the tracking error
vanishes asymptotically.

This example illustrates that global uniform contractivity is not required for
parallel trajectory iteration. Near the limiting closed-loop trajectory, the
adaptive robot dynamics can be viewed as a fixed point of the rollout operator.
If this fixed point is hyperbolically stable, then the nonlinear rollout is
locally stable by the linearization theorem for hyperbolic fixed points
\citep[Lemma~1.10]{FB-CTDS}. Hence Jacobi-style trajectory iteration can
converge rapidly once initialized inside the local region of attraction, even
when no global contraction bound is available.

\FloatBarrier
\section{Parallel Scan for Linear ODEs}\label{app:pscan_gentle}

In this section, we provide a gentle discussion of why the techniques in this paper are, in fact, parallel-in-time.

Our original goal was to solve the differential equation given by \eqref{eq:nonlinear_IVP} to find the solution $x(t)$. To leverage parallel computation over time, we instead make some guess about a candidate trajectory $s^{(0)}(t)$ over the entire time interval, subject only to the constraint given by the initial condition, i.e., $s^{(0)}(0) = x_0$. We can evaluate the quality of this guess by our merit functional given by \eqref{eq:L2_merit_functional}. If we can obtain candidate updates $\delta s^{(i)}(t)$ in a manner that is parallel-in-time, then clearly we can update our trajectories in an embarrassingly parallel manner as
\begin{equation*}
    s^{(i+1)}(t) = s^{(i)}(t) + \delta s^{(i)}(t).
\end{equation*}
In \eqref{eq:deer}, we propose one such way to obtain the candidate updates: solve the ODE
\begin{equation*}
    \delta \dot{s} = J(s^{(i)},t)\, \delta s - r^{(i)}(t).
\end{equation*}
However, the astute reader might ask: if our original goal was to solve the differential equation \eqref{eq:nonlinear_IVP}, how have we made our lives any easier by transforming the problem into the repeated solution of the differential equation \eqref{eq:deer}?

The key distinction is that the differential equation in \eqref{eq:nonlinear_IVP} in general permits \emph{nonlinear} dynamics. In contrast, the differential equation \eqref{eq:deer} is a \emph{linear time-varying} (LTV) system. Crucially, both $J(s^{(i)},t)$ and $r^{(i)}(t)$ can be computed in an embarrassingly parallel manner over the entire sequence length. So solving \eqref{eq:deer} reduces to solving a \emph{linear} dynamical system. Linear dynamical systems can be parallelized with a parallel associative scan \citep{BlellochTR90, kaul_lds, smith2022simplified, gu2023mamba, iacob2025parallel, gonzalez2026a}.

To provide some intuition for what the parallel associative scan is, and how it can parallelize linear dynamical systems, consider solving the simplified LTV system
\begin{equation*}
    \dot{x}(t) = A(t) x(t) + b(t), \quad x(0) = x_0.
\end{equation*}
If we solve this system numerically, what we seek is some solution $\hat{x}(t) \approx x(t)$ on some time grid $[0, t_1, t_2, \hdots, t_n]$. Thus, most numerical integrators end up discretizing the original continuous-time system into a discrete-time recurrence of the form
\begin{equation}\label{eq:discrete_time}
    \hat{x}(t_{i+1}) = \bar{A}(t_i) \hat{x}(t_i) + \bar{b}(t_i),
\end{equation}
where $\bar{A}(t_i)$ and $\bar{b}(t_i)$ can often be precomputed across the time grid. For instance, in the simplest case of Euler integration with step size $h$, the discretizations take the form
\begin{align*}
    \bar{A}(t_i) & = I + h A(t_i) \\
    \bar{b}(t_i) & = h b(t_i).
\end{align*}
Having obtained the discrete-time recurrence \eqref{eq:discrete_time}, how do we bring the parallel associative scan to bear on it? Well, we observe that \eqref{eq:discrete_time} gives us ``one-step ahead'' maps from $\hat{x}(t_i)$ to $\hat{x}(t_{i+1})$. What if we wanted ``two-step ahead'' maps that took us from $\hat{x}(t_i)$ to $\hat{x}(t_{i+2})$? Well, we could iterate the recurrence to obtain
\begin{align*}
    \hat{x}(t_{i+1}) & = \bar{A}(t_i) \hat{x}(t_i) + \bar{b}(t_i) \\
    \hat{x}(t_{i+2}) & = \bar{A}(t_{i+1}) \hat{x}(t_{i+1}) + \bar{b}(t_{i+1}).
\end{align*}
Or, we could expand out this recurrence to obtain the ``two-step ahead'' map directly as
\begin{align*}
    \hat{x}(t_{i+2}) = \underbrace{\bar{A}(t_{i+1}) \bar{A}(t_i)}_{\text{linear map}} \hat{x}(t_{i}) + \underbrace{\bar{b}(t_{i+1}) + \bar{A}(t_{i+1}) \bar{b}(t_i)}_{\text{offset}}.
\end{align*}
Crucially, the ``two-step ahead'' map has the same functional form as the ``one-step ahead'' map! Therefore, by induction, all $n$-step ahead maps must also share this functional form, for any $n$.

In general, we can adopt the notation $\left(\hat{A}(t_i \to t_j), \hat{b}(t_i \to t_j)\right)$ to represent the transition operator from time $t_i$ to time $t_j$, i.e., our numerical solution $\hat{x}(t)$ satisfies
\begin{equation*}
    \hat{x}(t_j) = \hat{A}(t_i \to t_j) \hat{x}(t_i) + \hat{b}(t_i \to t_j).
\end{equation*}
Thus, if we obtain all the transition operators $\left\{ \left(\hat{A}(0 \to t_i), \hat{b}(0 \to t_i)\right) \right\}_{i=1}^n$, then in an embarrassingly parallel manner we can obtain all the nodal values $\{ \hat{x}(t_i) \}_{i=1}^n$, i.e., solve the linear dynamical system. \textbf{The parallel associative scan lets us start with the set of one-step maps $\{ \bar{A}(t_i), \bar{b}(t_i) \}_{i=0}^{n-1}$ and, using an algorithm that can be parallelized across the time grid, obtain the full set of transition operators $\left\{ \left(\hat{A}(0 \to t_i), \hat{b}(0 \to t_i)\right) \right\}_{i=1}^n$}.

To make our notation easier, let's define the transition map
\begin{equation*}
    \mathcal{T}(t_i \to t_j) \coloneqq \left( \hat{A}(t_i \to t_j), \hat{b}(t_i \to t_j) \right).
\end{equation*}
Notice that we can compose the transition maps according to
\begin{align*}
    \mathcal{T}(t_j \to t_k) \circ \mathcal{T}(t_i \to t_j) & = \mathcal{T}(t_i \to t_k) \\
    & = \left( \hat{A}(t_j \to t_k) \hat{A}(t_i \to t_j), \hat{b}(t_j \to t_k) + \hat{A}(t_j \to t_k) \hat{b}(t_i \to t_j) \right).
\end{align*}

With this notation defined, let's consider a time grid of length $n=8$ (see \cref{tab:upsweep}). We start out with the one-step associative maps in each position, and then we repeatedly merge neighbors in a divide-and-conquer manner, thus obtaining all $2^k$-ahead maps with $\log_2(n)$ iterations. This part is called the ``up-sweep'' of the parallel scan.

\begin{table}[ht]
\centering
\caption{\textbf{Up-sweep} of the parallel scan. Gray: the one-step maps given at the start; blue: the maps formed in that step.}
\label{tab:upsweep}
\small
\begin{tabular}{*{8}{>{$}c<{$}}}
\toprule
\text{Position 1} & \text{Position 2} & \text{Position 3} & \text{Position 4} &
\text{Position 5} & \text{Position 6} & \text{Position 7} & \text{Position 8} \\
\midrule
{ \color{gray} \mathcal{T}(0 \to 1)} & { \color{gray} \mathcal{T}(1 \to 2) }  & { \color{gray} \mathcal{T}(2 \to 3)} & { \color{gray} \mathcal{T}(3 \to 4) } & { \color{gray} \mathcal{T}(4 \to 5)} & { \color{gray} \mathcal{T}(5 \to 6) }  & { \color{gray} \mathcal{T}(6 \to 7) } & { \color{gray} \mathcal{T}(7 \to 8) } \\
\mathcal{T}(0 \to 1) & { \color{blue} \mathcal{T}(0 \to 2)} & \mathcal{T}(2 \to 3) & { \color{blue} \mathcal{T}(2 \to 4)} & \mathcal{T}(4 \to 5) & { \color{blue} \mathcal{T}(4 \to 6) } & \mathcal{T}(6 \to 7) & { \color{blue} \mathcal{T}(6 \to 8) } \\
\mathcal{T}(0 \to 1) & \mathcal{T}(0 \to 2) & \mathcal{T}(2 \to 3) & { \color{blue} \mathcal{T}(0 \to 4) } & \mathcal{T}(4 \to 5) & \mathcal{T}(4 \to 6) & \mathcal{T}(6 \to 7) & { \color{blue} \mathcal{T}(4 \to 8) }  \\
\mathcal{T}(0 \to 1) & \mathcal{T}(0 \to 2) & \mathcal{T}(2 \to 3) & \mathcal{T}(0 \to 4) & \mathcal{T}(4 \to 5) & \mathcal{T}(4 \to 6) & \mathcal{T}(6 \to 7) & { \color{blue} \mathcal{T}(0 \to 8) }  \\
\bottomrule
\end{tabular}
\end{table}

\begin{table}[ht]
\centering
\caption{\textbf{Down-sweep} of the parallel scan. Blue: the maps formed in that step.}
\label{tab:downsweep}
\small
\begin{tabular}{*{8}{>{$}c<{$}}}
\toprule
\text{Position 1} & \text{Position 2} & \text{Position 3} & \text{Position 4} &
\text{Position 5} & \text{Position 6} & \text{Position 7} & \text{Position 8} \\
\midrule
\mathcal{T}(0 \to 1) & \mathcal{T}(0 \to 2) & \mathcal{T}(2 \to 3) & \mathcal{T}(0 \to 4) & \mathcal{T}(4 \to 5) & { \color{blue} \mathcal{T}(0 \to 6) } & \mathcal{T}(6 \to 7) & \mathcal{T}(0 \to 8) \\
\mathcal{T}(0 \to 1) & \mathcal{T}(0 \to 2) & { \color{blue} \mathcal{T}(0 \to 3) } & \mathcal{T}(0 \to 4) & { \color{blue} \mathcal{T}(0 \to 5) } & \mathcal{T}(0 \to 6) & { \color{blue} \mathcal{T}(0 \to 7) } & \mathcal{T}(0 \to 8) \\
\bottomrule
\end{tabular}
\end{table}

Finally, with all the $2^k$-ahead maps formed, we can effectively use the binary representation of numbers to fill in all the other transition maps we want, again in a maximum of $\log_2(n)$ iterations (this is called the down-sweep, see \cref{tab:downsweep}). Thus, with $n$ parallel processors, we can evaluate the trajectory over the time grid, i.e., $\{ \hat{x}(t_i) \}_{i=1}^n$, in $O(\log(n))$ time, leveraging computation that is parallelized over the time grid.

For an alternative presentation of the parallel scan, see Section 2.2 of \citet{gonzalez_thesis}. For a discussion of how the parallel scan arises in DEER-type methods, see \cref{app:deer_exp}.

\section{DEER, quasi-DEER, and DEER-exp}
\label{app:deer_exp}

We give a brief description of the three parallel-in-time Newton
variants used in the experiments: Full-DEER \citep{lim2024parallelizing,danieli2023deeppcr} (\cref{fig:singlegpu-jacobi}),
quasi-DEER \citep{gonzalez2024towards} (\cref{fig:singlegpu-jacobi,tab:eigenworms_gamma_min}), and
DEER-exp (\cref{tab:controllers}). All three apply Gauss--Newton to the
discrete residual $\mathbf{r}(\mathbf{s}) = \mathbf{s} - \shiftop{\mathbf{s}}$
from \cref{subsec:jacobi_convergence}, whose Jacobian is block-bidiagonal,
\[
J(\mathbf{s}) =
\begin{pmatrix}
I_D & & & \\
-\partial_x g_2(s_1) & I_D & & \\
& \ddots & \ddots & \\
& & -\partial_x g_N(s_{N-1}) & I_D
\end{pmatrix},
\]
so each Newton step $\Delta\mathbf{s} = -J(\mathbf{s})^{-1}\mathbf{r}(\mathbf{s})$
reduces to a linear recurrence in the time index, solved in $O(\log N)$
depth via a parallel associative scan
over the per-step Jacobians
$\partial_x g_n$. Storing
these Jacobians explicitly is what we call \emph{Full-DEER}, costing
$O(N D^2)$ memory and $O(N D^3)$ work per Newton iteration; \emph{quasi-DEER}
 replaces each $\partial_x g_n$ with its
diagonal, estimated by a single Hutchinson probe, reducing memory and work
to $O(N D)$ at the cost of a coarser linearization. Both variants recover
the exact discrete trajectory in at most $N$ Newton steps
\citep[Prop.~1]{gonzalez2024towards}. The variant we call \emph{DEER-exp}
(used in \cref{tab:controllers}) instead applies continuous-time
Gauss--Newton to the merit functional \eqref{eq:L2_merit_functional} first,
then discretizes the resulting linear update with an exponential integrator
\citep{hochbruck2010exponential}; we derive it next.

\paragraph{Continuous linearization.}
At Newton iteration $i$, linearize $f$ around the current trajectory iterate
$s^{(i)}(t)$ with
\[
A^{(i)}(t) := \partial_x f\bigl(s^{(i)}(t), t\bigr),
\qquad
b^{(i)}(t) := f\bigl(s^{(i)}(t), t\bigr) - A^{(i)}(t)\,s^{(i)}(t).
\]
The next iterate $s^{(i+1)}$ then satisfies the affine linear ODE
\begin{equation}\label{eq:deer_exp_lin_ode}
\dot{s}^{(i+1)}(t) = A^{(i)}(t)\,s^{(i+1)}(t) + b^{(i)}(t),
\qquad
s^{(i+1)}(0) = x_0.
\end{equation}
Discretizing \eqref{eq:deer_exp_lin_ode} with forward Euler reproduces
standard (Euler-)DEER exactly: Euler discretization and Gauss--Newton
linearization commute because the Euler map is affine in $f$.

\paragraph{Exponential-integrator discretization.}
Freezing $A^{(i)}$ and $b^{(i)}$ at the left endpoint of each interval
$[t_n, t_{n+1}]$, the affine ODE \eqref{eq:deer_exp_lin_ode} admits the
closed-form variation-of-constants solution
\begin{equation}\label{eq:deer_exp_recurrence}
s^{(i+1)}_{n+1}
= e^{h A_n}\, s^{(i+1)}_n + h\,\varphi_1(h A_n)\, b_n,
\qquad
\varphi_1(Z) := \int_0^1 e^{(1-\tau)Z}\,d\tau = \frac{e^Z - I}{Z},
\end{equation}
where $A_n := A^{(i)}(t_n)$, $b_n := b^{(i)}(t_n)$, and $\varphi_1$ is the
first $\varphi$-function of exponential-integrator theory. Both $e^{hA_n}$
and $\varphi_1(hA_n)\,b_n$ are recovered from a single matrix-exponential
call via the augmented identity
\begin{equation}\label{eq:deer_exp_augmented}
\exp\!\begin{pmatrix} h A_n & h b_n \\ 0 & 0 \end{pmatrix}
=
\begin{pmatrix} e^{h A_n} & h\,\varphi_1(h A_n)\, b_n \\ 0 & 1 \end{pmatrix},
\end{equation}
which avoids the catastrophic cancellation in
$A_n^{-1}(e^{h A_n} - I)\,b_n$ as $hA_n \to 0$.

\paragraph{Parallel scan.}
Setting $\Delta s_n := s^{(i+1)}_n - s^{(i)}_n$ and substituting into
\eqref{eq:deer_exp_recurrence} yields the linear recurrence
\begin{equation}\label{eq:deer_exp_increment}
\Delta s_{n+1} = e^{h A_n}\,\Delta s_n + c_n,
\qquad
c_n := e^{h A_n}\, s^{(i)}_n + h\,\varphi_1(h A_n)\, b_n - s^{(i)}_{n+1},
\end{equation}
with $\Delta s_0 = 0$. This has the same form as the Euler-DEER recurrence,
with the propagator $I + h A_n$ replaced by $e^{h A_n}$, and is solved in
$O(\log N)$ depth by the associative scan with combining operator
\[
(\Phi_2, c_2) \oplus (\Phi_1, c_1)
\;:=\;
\bigl(\Phi_2 \Phi_1,\;\Phi_2 c_1 + c_2\bigr).
\]
The trajectory is updated as $s^{(i+1)} = s^{(i)} + \Delta s$ and the procedure
repeats until $\|c\|_\infty < \varepsilon$. Each Newton iteration costs $N$
matrix exponentials, $N$ Jacobian evaluations, and one parallel scan.

\paragraph{When DEER-exp helps.}
The exponential propagator preserves the contraction of the underlying
ODE: if the linearized dynamics have logarithmic norm $\mu(A_n) < 0$
in some inner product, then $\|e^{h A_n}\| \le e^{h\mu(A_n)} < 1$ for every
$h > 0$. By contrast, $I + hA_n$ can have spectral radius greater than one
even when $A_n$ is contractive, whenever $h\|A_n\|$ is not small. DEER-exp
is therefore preferable when the dynamics are stiff or the step size is
coarse relative to $\|A_n\|^{-1}$, at the cost of one matrix exponential per
time step per Newton iteration.

\section{Contraction on Average for Incremental Exponential
  Stability with Overshoot and Global Jacobi Convergence}

\label{app:contraction_on_average}

The convergence guarantee of \cref{thm:nonlinear_jacobi} rests on the
incremental exponential stability assumption
$\norm{\Psi_{\ell,n}(x)-\Psi_{\ell,n}(y)}\le\kappa\rho^n\norm{x-y}$
introduced in \cref{app:proof_nonlinear_jacobi}. This appendix presents a concrete,
checkable sufficient condition for that assumption, namely a metric (linear
matrix inequality, LMI) condition on the per-step Jacobians. The condition may
hold even when some individual maps $g_n$ are \emph{expansive}, and
therefore extends \cref{thm:nonlinear_jacobi} to systems contracting only
\emph{on average}.

Throughout, $\{g_n\}_{n\ge1}$, $\nimap{n}{\cdot}:\R^D\to\R^D$, are the maps
of the discrete system \eqref{eq:nonlinear_IVP_numerical_integrator},
assumed continuously differentiable, with Jacobians
$J_n(x):=\tfrac{\partial g_n}{\partial x}(x)\in\R^{D\times D}$. For
$P_0\succ0$, we write $\norm{z}_{P_0}:=\norm{P_0^{1/2}z}_2=\sqrt{z^\top
  P_0\,z}$ for the weighted Euclidean norm and
$\norm{M}_{P_0}:=\norm{P_0^{1/2}MP_0^{-1/2}}_2$ for its induced matrix
norm, so that the standard equivalence $\norm{M}_{P_0}\le c\iff M^\top
P_0\,M\preceq c^2 P_0$ holds. As in \cref{app:proof_nonlinear_jacobi},
$\Psi_{\ell,n}:=g_{\ell+n}\circ\cdots\circ g_{\ell+1}$ (with
$\Psi_{\ell,0}=\mathrm{Id}$) denotes the $n$-step flow map from time
$\ell$, and $\mathbf{s}^\ast=(x_1,\dots,x_N)$ the exact trajectory.

\begin{definition}[Contraction on average]
\label{def:contraction_on_average}
The discrete system \eqref{eq:nonlinear_IVP_numerical_integrator} is
\emph{contracting on average with rate $\rho\in[0,1)$} if there exist a
positive-definite matrix $P_0\succ0$ and a \emph{bounded} weight sequence
$\{w_n\}_{n\ge0}\subset\R$, with $w_{\textup{min}}:=\inf_{n\ge0}w_n$ and
$w_{\textup{max}}:=\sup_{n\ge0}w_n$ finite, such that each
time-varying metric $P_n:=e^{w_n}P_0$, $n\geq1$,  satisfies
\begin{equation}\label{eq:coa_lmi}
J_n(x)^\top P_n\,J_n(x)\;\preceq\;\rho^2\,P_{n-1} \qquad\text{for all }
x\in\R^D.
\end{equation}
\end{definition}

The time-varying metric $P_n=e^{w_n}P_0$ is the discrete-time version of
the time-dependent metric $P(t)=e^{w(t)}P_0$ proposed by
\citet{AYP-ASM:13,AYP-ASM:16}.  Inequality~\eqref{eq:coa_lmi} is the
discrete-time contraction condition in the metric $P_n$; dividing by
$e^{w_n}>0$ shows it is equivalent to the per-step gain bound
\begin{equation}\label{eq:coa_gain}
\norm{J_n(x)}_{P_0}\;\le\;\rho_0(n):=\rho\,e^{(w_{n-1}-w_n)/2}
\qquad\text{for all } x\in\R^D.
\end{equation}
Boundedness of $\{w_n\}_{n\ge0}$ is essential and has three consequences, developed in
\cref{lem:contraction_on_average}. First, it keeps the metrics uniformly
equivalent, $e^{w_{\textup{min}}}P_0\preceq P_n\preceq e^{w_{\textup{max}}}P_0$,
so no single step expands by more than a fixed factor. Second, and this is the
precise sense of ``on average'', although the gains $\rho_0(n)$ may exceed $1$ at
locally expansive steps (when $w_{n-1}>w_n$), the weights telescope, so their
long-run geometric mean is at most $\rho$. Third, it makes the overshoot factor
$\kappa:=e^{(w_{\textup{max}}-w_{\textup{min}})/2}$ of the resulting guarantee
finite and independent of the time horizon $N$.

\begin{lemma}[Properties of systems contracting on average]
\label{lem:contraction_on_average}
Suppose the discrete system \eqref{eq:nonlinear_IVP_numerical_integrator} is
contracting on average with rate $\rho\in[0,1)$, metric $P_0$, and bounded
weights $\{w_n\}_{n\ge0}$ with $w_{\textup{min}}=\inf_{n}w_n$, $w_{\textup{max}}=\sup_{n}
w_n$, and overshoot factor $\kappa:=e^{(w_{\textup{max}}-w_{\textup{min}})/2}$,
as in \cref{def:contraction_on_average}. Then:
\begin{enumerate}[label=(\roman*)]
\item\label{coa:lip} \emph{(One-step gains and uniform metric equivalence.)}
Each map $g_n$ is globally Lipschitz in the norm $\norm{\cdot}_{P_0}$ with
constant $\rho_0(n)=\rho\,e^{(w_{n-1}-w_n)/2}$, that is,
$\norm{g_n(x)-g_n(y)}_{P_0}\le\rho_0(n)\norm{x-y}_{P_0}$ for all $x,y\in\R^D$.
Boundedness of $\{w_n\}_{n\ge0}$ moreover yields the uniform bounds
\begin{equation}\label{eq:coa_uniform}
\rho\,\kappa^{-1}\le\rho_0(n)\le\rho\,\kappa
\qquad\text{and}\qquad
e^{w_{\textup{min}}}P_0\preceq P_n\preceq e^{w_{\textup{max}}}P_0,
\qquad\text{for all } n,
\end{equation}
with constants independent of $n$ and of the time horizon $N$.
\item\label{coa:avg} \emph{(Contraction on average.)} The per-step gains have
long-run geometric mean at most $\rho$: for every $m\ge1$,
\begin{equation}\label{eq:coa_geomean}
\Bigl(\prod_{n=1}^{m}\rho_0(n)\Bigr)^{1/m}
=\rho\,e^{(w_0-w_m)/(2m)}
\le\rho\,\kappa^{1/m},
\end{equation}
so that, using only the boundedness of $\{w_n\}_{n\ge0}$,
\begin{equation}\label{eq:coa_limsup}
\limsup_{m\to\infty}\Bigl(\prod_{n=1}^{m}\rho_0(n)\Bigr)^{1/m}\le\rho,
\qquad\text{equivalently}\qquad
\limsup_{m\to\infty}\frac1m\sum_{n=1}^{m}\log\rho_0(n)\le\log\rho.
\end{equation}
Thus, although individual gains may exceed $1$, their geometric mean over a long
window does not exceed $\rho$.
\item\label{coa:flow} \emph{(Incremental exponential stability with overshoot.)} The flow maps
contract up to a uniform overshoot: for all $0\le\ell\le N-1$,
$1\le n\le N-\ell$, and $x,y\in\R^D$,
\begin{equation}\label{eq:coa_ies}
\norm{\Psi_{\ell,n}(x)-\Psi_{\ell,n}(y)}_{P_0}
\;\le\;
\kappa\,\rho^n\,\norm{x-y}_{P_0}.
\end{equation}
In particular, contraction on average implies the hypothesis of
\cref{thm:nonlinear_jacobi} in the norm $\norm{\cdot}_{P_0}$, with overshoot
factor $\kappa$ and the same rate $\rho$, both independent of $N$.
\item\label{coa:jacobi} \emph{(Global Jacobi convergence.)} Let
$\{\mathbf{s}^{(i)}\}$ be the iterates of the nonlinear Jacobi iteration
\eqref{eq:nonlinear_jacobi_repeat}. Writing
$\norm{\mathbf{s}}_{\infty,P_0}:=\max_{1\le n\le N}\norm{s_n}_{P_0}$,
\begin{equation}\label{eq:coa_jacobi_rate}
\norm{\mathbf{s}^{(i)}-\mathbf{s}^\ast}_{\infty,P_0}
\;\le\;
\kappa\,\rho^i\,\norm{\mathbf{s}^{(0)}-\mathbf{s}^\ast}_{\infty,P_0}
\qquad\text{for every } i\ge0,
\end{equation}
so $\mathbf{s}^{(i)}\to\mathbf{s}^\ast$ geometrically; to reach precision
$\epsilon>0$ it suffices to take
$i\ge\bigl(\log\kappa+\log(\norm{\mathbf{s}^{(0)}-\mathbf{s}^\ast}_{\infty,P_0}/\epsilon)\bigr)/\log(1/\rho)$
iterations, with $\log\kappa=(w_{\textup{max}}-w_{\textup{min}})/2$, independently
of the horizon $N$.
\end{enumerate}
\end{lemma}

\begin{proof}
\ref{coa:lip}~Fix $n\ge1$ and $x\in\R^D$. Since $e^{w_n}>0$, \eqref{eq:coa_lmi}
is equivalent to
$J_n(x)^\top P_0\,J_n(x)\preceq\rho^2 e^{w_{n-1}-w_n}P_0=\rho_0(n)^2P_0$, which by
the norm/LMI equivalence is exactly the gain bound~\eqref{eq:coa_gain},
$\norm{J_n(x)}_{P_0}\le\rho_0(n)$. As $g_n$ is continuously differentiable, the
fundamental theorem of calculus along the segment $y+t(x-y)$, $t\in[0,1]$, gives
$g_n(x)-g_n(y)=\bigl(\int_0^1 J_n(y+t(x-y))\,dt\bigr)(x-y)$, so by the triangle
inequality for the integral and the uniform bound~\eqref{eq:coa_gain},
\[
\norm{g_n(x)-g_n(y)}_{P_0}
\le\Bigl(\int_0^1\norm{J_n\!\bigl(y+t(x-y)\bigr)}_{P_0}\,dt\Bigr)\norm{x-y}_{P_0}
\le\rho_0(n)\,\norm{x-y}_{P_0}.
\]
The uniform bounds~\eqref{eq:coa_uniform} follow from $w_{\textup{min}}\le
w_n\le w_{\textup{max}}$, which gives $\lvert w_{n-1}-w_n\rvert\le
w_{\textup{max}}-w_{\textup{min}}=2\log\kappa$ and
$e^{w_{\textup{min}}}\le e^{w_n}\le e^{w_{\textup{max}}}$.

\ref{coa:avg}~Taking logarithms in~\eqref{eq:coa_gain},
$\log\rho_0(n)=\log\rho+\tfrac12(w_{n-1}-w_n)$, so the average over $n=1,\dots,m$
telescopes:
\[
\frac1m\sum_{n=1}^{m}\log\rho_0(n)
=\log\rho+\frac{1}{2m}\sum_{n=1}^{m}(w_{n-1}-w_n)
=\log\rho+\frac{w_0-w_m}{2m},
\]
which exponentiates to~\eqref{eq:coa_geomean}. Since $w_0-w_m\le
w_{\textup{max}}-w_{\textup{min}}=2\log\kappa$, the correction $(w_0-w_m)/(2m)$
is at most $(\log\kappa)/m\to0$ as $m\to\infty$, which
gives~\eqref{eq:coa_limsup}; boundedness of $\{w_n\}_{n\ge0}$ is precisely what forces
this correction to vanish.

\ref{coa:flow}~The flow map $\Psi_{\ell,n}=g_{\ell+n}\circ\cdots\circ g_{\ell+1}$
composes $n$ maps, the $j$-th of which is $\rho_0(\ell+j)$-Lipschitz in
$\norm{\cdot}_{P_0}$ by part~\ref{coa:lip}. Since the Lipschitz constant of a
composition is the product of the factors, and the product telescopes as in
part~\ref{coa:avg},
\[
\norm{\Psi_{\ell,n}(x)-\Psi_{\ell,n}(y)}_{P_0}
\le\Bigl(\prod_{j=\ell+1}^{\ell+n}\rho_0(j)\Bigr)\norm{x-y}_{P_0}
=\rho^n\,e^{(w_\ell-w_{\ell+n})/2}\,\norm{x-y}_{P_0}.
\]
As $w_\ell-w_{\ell+n}\le w_{\textup{max}}-w_{\textup{min}}=2\log\kappa$, the
exponential factor is at most $\kappa$, which gives~\eqref{eq:coa_ies}. This is
precisely the incremental exponential stability bound assumed in
\cref{thm:nonlinear_jacobi}, with norm $\norm{\cdot}_{P_0}$, overshoot $\kappa$,
and rate $\rho$.

\ref{coa:jacobi}~By part~\ref{coa:flow} the hypotheses of
\cref{thm:nonlinear_jacobi} hold with $\norm{\cdot}=\norm{\cdot}_{P_0}$ and
overshoot $\kappa$; its bound~\eqref{eq:jacobi_error} is then exactly
\eqref{eq:coa_jacobi_rate}, because the block maximum norm built from
$\norm{\cdot}_{P_0}$ is $\norm{\cdot}_{\infty,P_0}$. The iteration count is
\eqref{eq:steps_needed_for_jacobi}. Finally, the iterate
formula~\eqref{eq:jacobi-iterate-formula} of \cref{app:proof_nonlinear_jacobi}
gives $s_n^{(i)}=x_n$ for all $n\le i$, so $\mathbf{s}^{(i)}=\mathbf{s}^\ast$
once $i\ge N$.
\end{proof}

\begin{remark}
Two limiting cases recover familiar settings. If the weights are constant,
$w_n\equiv\bar w$, then $w_{\textup{min}}=w_{\textup{max}}$, $\kappa=1$, and
$\rho_0(n)\equiv\rho$: the metric is time-invariant (up to the fixed scale
$e^{\bar w}$), every $g_n$ is a genuine contraction, and \eqref{eq:coa_ies}
reduces to the pointwise-contractive hypothesis of \cref{thm:nonlinear_jacobi}.
For a linear time-varying system $g_n(x)=A_n x+b_n$ the Jacobians are constant,
$J_n(x)\equiv A_n$, condition~\eqref{eq:coa_lmi} becomes the finite family of
LMIs $A_n^\top P_n A_n\preceq\rho^2 P_{n-1}$, and the Lipschitz bounds of
parts~\ref{coa:lip} and~\ref{coa:flow} hold with equality up to the metric, so
the block error propagates exactly through the products $A_{\ell+n}\cdots
A_{\ell+1}$.
\end{remark}

\end{document}